\documentclass[11pt, a4paper]{article}

\usepackage{jheppub}
\usepackage{relsize}
\usepackage{subcaption}
\usepackage{youngtab}
\Yboxdim{8pt} 
\usepackage{amsthm}
\usepackage{mathrsfs}
\usepackage{xcolor}

\newcommand{\Tr}{\mathop{\mathrm{Tr}}\nolimits}

\let\nc\newcommand

\nc{\wbar}{\overline}

\newcommand{\be}{\begin{eqnarray}}
\newcommand{\ee}{\end{eqnarray}}
\newcommand{\bea}{\begin{eqnarray}}
\newcommand{\eea}{\end{eqnarray}}

\newcommand{\nn}{\nonumber}
\newcommand{\bn}{\begin{enumerate}}
\newcommand{\en}{\end{enumerate}}

\title{Topological duality defect indices and modular units}

\author[]{Kazunobu Maruyoshi}

\emailAdd{maruyoshi@st.seikei.ac.jp}

\affiliation[]{Faculty of Science and Technology, Seikei University\\
  3--3--1 Kichijoji-Kitamachi, Musashino-shi, Tokyo 180--8633 Japan}
\affiliation[]{Nambu Yoichiro Institute of Theoretical and Experimental Physics\\ Osaka Metropolitan University, 3-3-138, Sugimoto, Sumiyoshi-ku, Osaka, 558-8585, Japan}

\abstract{
We study the modular properties of Schur indices with insertions of supersymmetry preserving topological duality defects in four-dimensional $\mathcal N=4$ $SU(N)$ super Yang–Mills theory and $\mathcal N=2$ superconformal field theories with $D_4$ flavor symmetry. Via the SCFT/VOA correspondence, these indices are identified with outer-automorphism-twined characters of vertex operator algebras. We derive modular linear differential equations, obtain  closed-form expressions, and analyze their high-temperature asymptotics. We find that twining simplifies the modular structure, sometimes to the extent that the twined characters become modular units. These results lead us to conjecture a relation between the modular-unit property and the action of duality on the Coulomb branch. For certain duality defects, we further propose three-dimensional interpretations of the high-temperature limits in terms of $S^3$ partition functions associated with $U(1)$, $SO(7)$, and $G_2$ instanton moduli spaces.
}


\arxivnumber{}

\preprint{}

\begin{document}
\maketitle

\section{Introduction}
One of the most powerful features of duality in quantum field theory is the ability to relate strongly coupled physics to a weakly coupled description. Duality thus provides a valuable tool for both qualitative and quantitative investigations of nonperturbative phenomena. When a theory is mapped to itself under duality, a natural question is how duality acts on its local operators.

Four-dimensional $\mathcal N=4$ super Yang-Mills (SYM) theories with gauge algebra $\mathfrak{su}(N)$ admit an $SL(2,\mathbb Z)$ duality action \cite{Montonen:1977sn,Vafa:1994tf,Kapustin:2006pk}. In a large class of $\mathcal N=2$ superconformal field theories (SCFTs), known as theories of class $\mathcal S$, duality admits a geometric interpretation \cite{Gaiotto:2009we}. At special points in the space of couplings, a duality transformation, possibly combined with gauging of the one-form center symmetry, can become a ($0$-form) symmetry, which is implemented by a topological defect of codimension one in the sense of \cite{Gaiotto:2014kfa}. An appropriate R-symmetry rotation can cancel the phase acquired by some of the supercharges under S-duality. In $\mathcal N=4$ SYM, these defects can satisfy non-invertible fusion rules \cite{Choi:2021kmx,Kaidi:2021xfk,Kaidi:2022uux}.

Topological defects provide powerful probes of quantum field theories. Supersymmetric localization offers a systematic way to study partition functions in the presence of the defects. In four dimensions, S-duality domain walls have been studied through partition functions on $S^4$ \cite{DrukkerGaiottoGomis:2010,BullimoreFluderHollandsRichmond:2014, LeFloch:2015,Dedushenko:2018gluingII}, shedding light on the three-dimensional theories supported on the walls \cite{GaiottoWitten:2008boundary,HosomichiLeePark:2010,TerashimaYamazaki:2011,DimofteGukov:2011,DimofteGaiottoGukov:2011}. On $S^1\times S^3$, duality walls wrapping $S^1\times S^2$ have also been studied in the context of the superconformal index \cite{GangKohLee:2012}. More recently, a different configuration was considered in \cite{Maruyoshi:2026cmr}, in which the duality defect wraps the entire spatial $S^3$ and is localized at a point on $S^1$. In this configuration, the superconformal index directly probes the action of duality on local BPS operators.

In this work, we pursue this direction by focusing on the Schur index \cite{GaddeRastelliRazamatYan:2011,Gadde:2011uv}. A key advantage of the Schur index is its identification with the vacuum supercharacter of the associated vertex operator algebra (VOA) via the SCFT/VOA correspondence \cite{Beem:2013sza}. A direct computation of the duality defect index is generally challenging, since the action on the elementary fields is not explicitly known. The VOA provides a way around this difficulty. As proposed in \cite{Maruyoshi:2026cmr} for $\mathcal N=4$ SYM, the action of duality on the Schur sector can be realized as an outer automorphism of the associated VOA. The defect Schur index is then identified with the corresponding twined vacuum character.

We investigate the modular properties of twined characters of VOAs associated with $\mathcal N=4$ SYM theories and $\mathcal N=2$ SCFTs with $D_4$ flavor symmetry. See~\cite{BeemRastelli:2018,ArakawaKawasetsu:2018,BeemMeneghelliPeelaersRastelli:2020,BeemRazamatSingh:2022,Huang:2022Schur,PanYang:2024} for the modular properties of the corresponding untwined vacuum characters. A general pattern emerging from our analysis is that twining by an outer automorphism simplifies the modular structure of the vacuum character. One way to quantify this simplification is through the minimal order of the modular linear differential equation (MLDE) satisfied by the character. We conjecture that duality twining does not increase this order. In many of our examples, the order is reduced to one. For instance, in $\mathcal N=4$ $SU(2)$ SYM, the same null vector relation gives rise to second-order MLDEs for both the untwined and twined characters. In the twined case, however, the differential operator factorizes over a suitable ring of holomorphic modular forms, and the character satisfies a first order MLDE. Related factorizations of MLDEs have recently been discussed in rational~CFT~\cite{LeeSun:2026magic}.

A particularly striking manifestation of this simplification is the emergence of modular units. In many of the examples studied below, the twined characters are modular units, namely weight-zero modular functions whose zeros and poles are only at the cusps. Since the logarithmic derivative of a modular unit is a holomorphic modular form of weight two, such characters naturally satisfy first order MLDEs. Examples of twined characters that are modular units can also be found in the three-state Potts model \cite{FeingoldMilas:2012} and the Monster VOA \cite{PaquettePerssonVolpato:2016}. Our results exhibit this phenomenon in the non-unitary VOAs arising from four-dimensional SCFTs, a class of VOAs conjectured to be quasi-lisse \cite{ArakawaKawasetsu:2018,BeemRastelli:2018}.

To investigate these modular properties, we derive closed-form expressions for the twined characters in a number of examples. For $\mathcal N=4$ $SU(N)$ SYM, we employ the BRST construction developed in \cite{ArakawaKuwabaraMoller:2023} for the VOAs proposed in \cite{BonettiMeneghelliRastelli:2019}. This allows us to obtain an integral representation of the twined characters valid for arbitrary $N$, which we evaluate explicitly for $N=2,3,4$. For the rank-one and rank-two $D_4$ SCFTs, we use the class $\mathcal S$ construction of the associated VOAs~\cite{BeemPeelaersRastelliVanRees:2014,Arakawa:2018classS}.

Remarkably, our results suggest a connection between the modular-unit property of twined characters and the geometry of the Coulomb branch. We conjecture that if the twined character is a modular unit, then the duality-invariant part of the Coulomb branch is zero-dimensional. For duality defects preserving $\mathcal N=3$ supersymmetry in $\mathcal N=4$ $SU(N)$ SYM, we establish this implication at arbitrary rank by analyzing the high-temperature asymptotics of the twined characters. 

The high-temperature limit of the four-dimensional superconformal index can yield the $S^3$ partition function of the dimensionally reduced theory after divergent prefactors are removed~\cite{DolanSpiridonovVartanov:2011,GaddeYan:2011,Imamura:2011reduction,BuicanNishinaka:2015reduction}. A duality defect wrapping $S^3$ implements a duality twist around the compactification circle~\cite{GanorHong:2008,GanorHongTan:2010,Kaidi:2022uux}. For defects preserving four-dimensional $\mathcal N=2$ supersymmetry, we find that the finite coefficients admit natural interpretations in terms of $S^3$ partition functions of three-dimensional $\mathcal N=4$ theories. A common feature of these descriptions is their connection to three-dimensional quiver constructions of instanton moduli spaces~\cite{CrewDoreyZhang:2020,DeyHananyKoroteevMekareeya:2016typeB,CremonesiFerlitoHananyMekareeya:2014instantons}. For $\mathcal N=4$ $SU(N)$ SYM, we obtain a ratio of sphere partition functions associated with the centered moduli space of $N$ $U(1)$ instantons. For the rank-one and rank-two $D_4$ SCFTs, we propose analogous interpretations in terms of the centered moduli spaces of $SO(7)$ and $G_2$ instantons for the order-two and order-three twists, respectively, with the instanton number given by the rank of the four-dimensional SCFT.

The paper is organized as follows. In section~\ref{sec:general}, we review the SCFT/VOA correspondence, explain how duality acts on the Schur sector, and formulate our conjectures concerning the modular properties of twined characters. In section~\ref{N=4}, we study duality defects in $\mathcal N=4$ $SU(N)$ SYM, with particular emphasis on $N=2,3,4$. In section~\ref{N=2}, we turn to the rank-one and rank-two $D_4$ SCFTs, where duality acts through the triality group $S_3$ of $\mathfrak{so}(8)$. Section~\ref{sec:general-rank-reduction} is devoted to the high-temperature asymptotics of the twined characters and their three-dimensional interpretations. We conclude in section~\ref{sec:conclusions} with a discussion of open questions and future directions.
Appendix~\ref{sec:definition} collects our conventions and useful identities for modular forms. Appendix~\ref{app:BRST} presents the explicit evaluation of the twined characters obtained from the BRST construction. Appendix~\ref{app:twined-zhu} derives MLDEs from null vector relations using twined Zhu recursion. Finally, appendix~\ref{app:D4} discusses the assumptions underlying our twined character formulas for the $D_4$ theories and provides details of their evaluation and three-dimensional limits.

\section{Modular properties of topological defect Schur indices}
\label{sec:general}

\subsection{SCFT/VOA correspondence with duality symmetry}
\label{sec:SCFTVOA}
A four-dimensional $\mathcal{N}=2$ SCFT has a special sector consisting of the so-called Schur operators. In a unitary theory, a Schur operator inserted at the origin is annihilated by the supercharges $\mathcal{Q}^1_-$, $\tilde{\mathcal{Q}}_{2 \dot{-}}$, $\mathcal{S}_1^-$, and $\tilde{\mathcal{S}}^{2 \dot{-}}$, or equivalently, it (anti-)commutes with these supercharges. This condition is equivalent to the BPS conditions $\delta_1 = \delta_2=0$, with 
  \begin{align}
  \begin{split}
  \delta_1
   &=     \frac{1}{2} \{ \mathcal{Q}^1_-, \mathcal{S}_1^- \}
   =     E - 2j_1 -2 R - r, \\
   \delta_2
   &=     \frac{1}{2} \{ \tilde{\mathcal{Q}}_{2 \dot{-}}, \tilde{\mathcal{S}}^{2 \dot{-}} \}
   =     E - 2j_2 -2 R + r,
   \label{delta12}
   \end{split}
  \end{align}
where $E$ is the conformal dimension, $j_1,j_2$ are eigenvalues of the Cartan generators of $\mathfrak{su}(2)_1 \times \mathfrak{su}(2)_2$, $R$ is an eigenvalue of the Cartan of $\mathfrak{su}(2)_R$, and $r$ is the $\mathfrak{u}(1)_r$ eigenvalue. To construct the corresponding two-dimensional operators, we restrict the Schur operator to a two-dimensional plane, say, the $\mathbb{R}_{3,4}^2$ plane, identified with the complex plane $\mathbb{C}_{z,\bar{z}}$, and perform a twisted translation,
  \bea
  \mathcal{O}(z, \bar{z}) = e^{z L_{-1} +\bar{z} \hat{L}_{-1}} \mathcal{O}(0) e^{-z L_{-1} -\bar{z} \hat{L}_{-1}} ,
  \eea
where $L_{-1}=\mathcal{P}_{+\dot{+}}$, $\hat{L}_{-1}=\mathcal{P}_{- \dot{-}} + R^-$, and $R^-$ is the lowering operator of $\mathfrak{su}(2)_R$. In terms of the nilpotent supercharges $\mathsf{Q}_1 = \mathcal{Q}^1_-+ \tilde{\mathcal{S}}^{2 \dot{-}}$ and $\mathsf{Q}_2 = \tilde{\mathcal{Q}}_{2 \dot{-}}-\mathcal{S}_1^-$, the twisted-translated Schur operators are closed, while their anti-holomorphic dependence is exact. Therefore, upon passing to the cohomology of either $\mathsf{Q}_1$ or $\mathsf{Q}_2$, the operators depend only on the holomorphic coordinate $z$ and define a two-dimensional chiral algebra, or equivalently a VOA, on the complex $z$-plane \cite{Beem:2013sza}. 

The stress tensor of the VOA, which will be denoted by $T(z) = \sum_{n\in\mathbb{Z}} L_n z^{-n-2}$, arises from the four-dimensional $SU(2)_R$ current operator. This gives the relation between the $4d$ and $2d$ central charges 
  \bea
  c_{2d} = - 12 c_{4d}.
  \eea
This means that a unitary four-dimensional SCFT leads to a non-unitary VOA. 

If the SCFT has a continuous flavor symmetry, the corresponding conserved current multiplet contains the moment map operators as its lowest component. The $SU(2)_R$ highest-weight component is a Schur operator, whose cohomology class gives a current with conformal weight $1$ in the two-dimensional VOA. The $4d$ and $2d$ flavor central charges are related by $k_{2d} = - k_{4d}/2$. The zero modes of these currents generate the action of the connected flavor group on the VOA. Thus, the connected continuous flavor symmetry acts by inner automorphisms of the VOA. If the flavor symmetry contains a disconnected component acting by a Dynkin diagram automorphism, the corresponding action can be outer.

In contrast to continuous flavor symmetries, a duality symmetry is not generated by a local conserved current. At a self-dual point in the space of couplings, a duality transformation that preserves the Schur cohomology acts on the cohomology classes and therefore induces an automorphism of the VOA. The absence of a four-dimensional conserved current does not by itself imply that this automorphism is outer. Since the VOA captures only the Schur sector, the action of a duality could in principle coincide, within this protected sector, with an action generated by existing affine currents. Whether the induced automorphism is inner or outer must therefore be determined theory by theory. In the examples considered in subsequent sections, the duality action is genuinely outer. 

The Schur index captures the Schur sector of an $\mathcal{N}=2$ SCFT. It is also defined as the trace over the Hilbert space on $S^3$ as \cite{GaddeRastelliRazamatYan:2011,Gadde:2011uv}
  \bea
  \mathcal{I}(q,{\bf a}) = {\rm Tr}_{\mathcal{H}(S^3)} (-1)^F q^{E-R} \prod_i a_i^{f_i},
  \eea
where $a_i$ are the fugacities of the continuous flavor symmetry. The Schur index is identified with the vacuum supercharacter of the associated VOA $V$
  \bea
  \chi_V(q,{\bf a}) = {\rm STr}_V q^{L_0} \prod_i a_i^{f_i},
  \eea
where $q=e^{2\pi i\tau}$ is the nome of the modular parameter $\tau$ of the torus. Also, $a_i$ are the fugacities associated with the flavor currents. For the later modular considerations, it is convenient to introduce the normalized character
  \bea
  \hat\chi_V(\tau,{\bf a}) = {\rm STr}_V q^{L_0-\frac{c_{2d}}{24}} \prod_i a_i^{f_i}
  = q^{-\frac{c_{2d}}{24}} \chi_V(q,{\bf a}).
  \eea

Suppose an SCFT has a duality symmetry whose action on the Hilbert space is $\mathcal{G}$. We then consider the twisted trace by this action 
  \bea
  \mathcal{I}_{\mathcal{G}}(q,{\bf a}) = {\rm Tr}_{\mathcal{H}(S^3)} (-1)^F q^{E-R} \prod_i a_i^{f_i} \mathcal{G},
  \label{SchurG}
  \eea
which can be viewed as inserting a codimension-one topological defect wrapping $S^3$ and localized at a point on $S^1$. Although one can formally define the defect Schur index in \eqref{SchurG}, it is in general difficult to compute directly, since the duality symmetry acts on the elementary fields quite non-trivially. However, by passing through the cohomology, the action $\mathcal G$ descends to an automorphism $g$ of the VOA. As discussed above, let us assume that $g$ is an outer automorphism of finite order $k$. The corresponding normalized character is the $g$-twined one:
  \bea
  \hat\chi_{V,g}(\tau, {\bf a}) = {\rm STr}_V q^{L_0-\frac{c_{2d}}{24}} \prod_{i} a_i^{f_i} g
  = q^{-\frac{c_{2d}}{24}}\chi_{V,g}(q,{\bf a}).
  \label{twined}
  \eea
Note that we refer to this as the twined character. This should be distinguished from the character of a $g$-twisted module. This correspondence was proposed in $\mathcal N=4$ $SU(N)$ SYM in \cite{Maruyoshi:2026cmr} with non-trivial checks based on the fusion rules and supergravity index at large $N$. We take this to be a working assumption for a wider class of theories throughout this paper. 

In the following, we will mainly consider this character with all flavor fugacities set to one $\hat\chi_{V,g}(\tau)=\hat\chi_{V,g}(\tau, {\bf 1 })$. But, the flavored characters will also be considered at some stage. 

\subsection{Modular properties and modular units}
\label{sec:MLDEgeneral}
Our aim is to understand how the insertion of a duality defect simplifies the modular structure of the vacuum character, with particular emphasis on the emergence of modular units. We use modular linear differential equations (MLDEs), modular transformations, explicit character formulas, and cusp asymptotics as complementary tools.

The VOAs associated with four-dimensional $\mathcal N=2$ SCFTs are conjectured to be quasi-lisse \cite{BeemRastelli:2018,ArakawaKawasetsu:2018}. (See also \cite{SongXieYan:2017, XieYan:2019Schur, XieYan:2019Lisse}.) For a quasi-lisse VOA, the normalized characters of ordinary modules are known to satisfy MLDEs \cite{ArakawaKawasetsu:2018}. This result has been extended to the supercharacters of simple ordinary twisted modules of quasi-lisse vertex superalgebras \cite{Li:2023Quasilisse,LiLiYan:2026}. These results concern twisted modules and do not directly establish the analogous statement for the $g$-twined vacuum character for an arbitrary finite order automorphism $g$. For $C_2$-cofinite VOAs satisfying appropriate rationality conditions, the modular covariance of twisted--twining trace functions was established by \cite{DongLiMason:2000}. It is natural to ask whether an analogous modular property holds for quasi-lisse VOAs. This motivates the following conjecture:\\
\\
\noindent {\bf Conjecture 1 (MLDEs for twined characters)} 
{\it Let $V$ be a quasi-lisse VOA associated with a four-dimensional $\mathcal N=2$ SCFT, and let $g$ be a finite order automorphism preserving the stress tensor. We conjecture that the normalized $g$-twined vacuum character $\hat\chi_{V,g}(\tau)$ in \eqref{twined}, with flavor fugacities set to one, satisfies a finite-order MLDE with  coefficients which are holomorphic modular forms for a suitable congruence subgroup of $SL(2,\mathbb Z)$.}
\\
\\
\noindent An extension of this conjecture to flavored twined characters would involve flavored modular differential equations and Jacobi-type modular properties.

For a subgroup $\Gamma\subset SL(2,\mathbb Z)$, an MLDE is a linear equation expressed in terms of modular-covariant derivatives with coefficients in the graded ring $M_*(\Gamma)=\bigoplus_{k\geq0}M_k(\Gamma)$ of holomorphic modular forms for $\Gamma$, where $M_k(\Gamma)$ denotes the vector space of weight-$k$ modular forms. We use
  \bea
  \mathcal D_w = D_q - \frac{w}{12}E_2(\tau),
  \eea
where $D_q=q\frac{d}{dq}$ and $E_2$ is normalized Eisenstein series \eqref{E2}, and
  \bea
  D_q^{(j)} = \mathcal D_{2j-2}\mathcal D_{2j-4}\cdots \mathcal D_2\mathcal D_0, ~~~~
  D_q^{(0)} = 1.
  \eea
A monic order-$s$ MLDE for a weight-zero twined character takes the form
  \bea
  \mathcal L_s \equiv D_q^{(s)} + \sum_{j=0}^{s-1} \Phi^{(g)}_{2(s-j)}(\tau)\, D_q^{(j)} , ~~~~
  \mathcal L_s\hat\chi_{V,g}(\tau)=0,
  \eea
with $\Phi^{(g)}_{2\ell}\in M_{2\ell}(\Gamma)$. 

One way to derive an MLDE is to apply the Zhu recursion to a null vector relation in the vacuum module, as emphasized in \cite{BeemRastelli:2018}. For the ordinary (untwined) character $\hat\chi_V(\tau)$, the construction goes as follows. One starts with a null relation in the vacuum module. After converting to the square-bracket modes suitable for the torus coordinate, such a relation may contain a leading Virasoro descendant $L_{[-2]}^s|0\rangle$, together with other descendants. Since it is a null vector, the corresponding torus one-point function vanishes. The Zhu recursion \cite{Zhu:1996} relates stress tensor insertions to modular derivatives such that the leading descendant produces $D_q^{(s)}\hat\chi_V$, while the remaining terms give lower derivatives and, potentially, other torus one-point functions. The Eisenstein series in this recursion arise from the mode sums. Indeed, since $[L_0,\mathcal O_n]=-n\mathcal O_n$ for a mode of an operator $\mathcal O$, $\mathcal O_n q^{L_0}=q^nq^{L_0}\mathcal O_n$, so trace cyclicity leads to geometric factors of the form $q^n/(1-q^n)$. (Here we use ordinary modes because the trace involves the ordinary Virasoro generator $L_0$, rather than $L_{[0]}$.) When the other one-point functions vanish or close on derivatives of $\hat\chi_V$, the null relation gives an MLDE of the form written above, with $g=1$. Such differential constraints are related to quasi-lisse finiteness \cite{ArakawaKawasetsu:2018}.

We turn to the twined character $\hat\chi_{V,g}(\tau)=\hat\chi_{V,g}(\tau,{\bf 1})$ in \eqref{twined} for a finite-order automorphism $g^k=1$ preserving the stress tensor $[g,L_n]=0$. The discussion does not require $g$ to be outer. Since $g$ has finite order, any operator $\mathcal{O}(z)$ can be decomposed into components with definite eigenvalues under $g$: $\mathcal{O}(z) = \sum_\lambda \mathcal{O}_\lambda(z)$, where $g \mathcal{O}_\lambda(z) g^{-1} = \lambda \mathcal{O}_\lambda(z)$ satisfying $\lambda^k=1$. In the twined case, the same null relation can be inserted into the trace, while the recursion is modified by the action of $g$ and depends on the eigenvalues $\lambda$ in the decomposition of $\mathcal O(z)$. By moving a mode of $\mathcal O_\lambda(z)$ around the trace it passes through $g$, modifying the geometric factor schematically as
  \bea
  \frac{q^n}{1-q^n} \quad\longrightarrow\quad \frac{\lambda^\pm q^n}{1-\lambda^\pm q^n}.
  \eea
Consequently, the ordinary Eisenstein series are replaced by twisted Eisenstein series with characteristics fixed by $\lambda$ \cite{DongLiMason:2000}. Inserting the same null relation into the $g$-twined trace can thus give a different MLDE. 

An alternative way to derive MLDEs is based on the modular properties of the character itself. When a closed form expression of the character in terms of theta functions, the Dedekind eta function, and Eisenstein series is available, its modular transformation properties and differential equations can be studied directly. These also help identify a suitable congruence subgroup.

The examples studied below suggest that duality twining simplifies the modular structure relative to the untwined character. One way to quantify this simplification is to compare the minimal orders of their MLDEs. To make this comparison meaningful, we use a common congruence
subgroup $\Gamma$ and the same ring $M_*(\Gamma)$ of holomorphic modular coefficients. Denote these minimal orders by $s_g(\Gamma)$ and $s_0(\Gamma)$, respectively, whenever
both exist.\\
\\
\noindent {\bf Conjecture 2 (Simplification of modular structure by duality twining).}
{\it Consider a four-dimensional $\mathcal N=2$ SCFT with a nontrivial conformal manifold and a finite-order duality symmetry giving rise to a supersymmetric topological duality defect. We conjecture that the corresponding normalized twined vacuum character has a simpler modular structure than the untwined character. More concretely, on a suitable common congruence subgroup $\Gamma$, we expect $s_g(\Gamma)\leq s_0(\Gamma)$, with strict inequality in many of the examples studied below.}\\
\\
\noindent  The strongest examples of this phenomenon are those in which the twined character is a modular unit, while the untwined character is not.

A modular unit for a congruence subgroup $\Gamma$ is a (weight-zero) modular function whose zeros and poles are only at the cusps. In particular, as a function of the modular parameter, it is holomorphic and nowhere vanishing on the upper half-plane. As a modular function we also allow modular transformations with a finite-order multiplier:
  \bea
  F(\gamma\tau)=\nu(\gamma)F(\tau), ~~~~
  \nu(\gamma)^m=1,
  \label{finitemul}
  \eea
for all $\gamma\in\Gamma$ and some positive integer $m$. In this case, $F^m$ is a modular unit in the strict sense, provided that the zeros and poles of $F$ are confined to the cusps.

Explicit character formulas can establish this property directly. For example, let us consider the quotient of the Dedekind eta function \eqref{eq:app-eta-definition}
  \bea
  F(\tau)=\prod_{p\mid M}\eta(p\tau)^{r_p},
  \eea
which is weight-zero with integral $r_p$ satisfying 
  \bea
  \sum_{p\mid M}r_p=0.
  \label{modularweightzero}
  \eea
By the modular transformation of the eta function, $F$ transforms as a modular function for $\Gamma_0(M)$ with a finite-order multiplier\footnote{For $\gamma\in SL(2,\mathbb Z)$ with $c\equiv0\pmod p$, we have $\eta(p\gamma\tau)=\epsilon(\gamma_p)(c\tau+d)^{1/2}\eta(p\tau)$, where $\gamma_p=\left(\begin{smallmatrix} a & pb \\ c/p & d \end{smallmatrix}\right)\in SL(2,\mathbb Z)$ and $\epsilon(\gamma_p)$ is a 24th root of unity. Since $p\mid M$, this transformation law applies to all the eta factors for $\gamma\in\Gamma_0(M)$.}. Since the eta function is holomorphic and nowhere vanishing in the upper half-plane and eta quotients are meromorphic at the cusps, $F$ is a modular unit in the above sense. Its logarithmic derivative gives
  \bea
  \left[D_q-\frac1{24}\sum_{p\mid M} p\,r_p E_2(p\tau)\right] F(\tau) = 0.
  \eea
More generally, the logarithmic derivative of a modular unit belongs to $M_2(\Gamma)$, including holomorphicity at the cusps. Conversely, a nonzero solution of a monic first order MLDE with holomorphic coefficients has no zeros or poles in the upper half-plane. If the character transforms as a modular function with a finite order multiplier and is meromorphic at the cusps, this proves the modular-unit property without a closed product formula. Thus, modular units realize the simplest possible MLDE structure.

The modular-unit property can also be investigated through asymptotics, without a closed form. Let $F$ be a nonzero modular function for $\Gamma$ with a finite-order multiplier, holomorphic in the upper half-plane and meromorphic at all cusps. For a finite cusp at $\mathfrak a=h/s$ with coprime $h,s$ and $s>0$, choose $\gamma_{\mathfrak a}\in SL(2,\mathbb Z)$ with $\gamma_{\mathfrak a}\infty=\mathfrak a$, and denote the cusp width by $w_{\mathfrak a}$. The cusp width $w_{\mathfrak a}$ is the smallest positive
integer for which
$\gamma_{\mathfrak a}T^{w_{\mathfrak a}}
\gamma_{\mathfrak a}^{-1}\in\pm\Gamma$,
where $T:\tau\mapsto\tau+1$. In the local coordinate around $\mathfrak a$
  \bea
  q_{\mathfrak a}
  &=&\exp\left(\frac{2\pi i}{w_{\mathfrak a}} \gamma_{\mathfrak a}^{-1}\tau\right),
  \eea
$F$ has the expansion $F(\tau)=q_{\mathfrak a}^{\nu_{\mathfrak a}} \sum_{n=0}^{\infty} A_{\mathfrak a,n}q_{\mathfrak a}^n$, where $A_{\mathfrak a,0}\ne0$ and $\nu_{\mathfrak a}=\operatorname{ord}_{\mathfrak a}F$ is the order of the zero (positive) or pole (negative) at the cusp. To study the asymptotic behavior near the cusp $\mathfrak a$, we approach it vertically from the upper half-plane by setting $\tau=\mathfrak{a}+\frac{i\beta}{2\pi}$ with $\beta>0$. In this parametrization, the local coordinate behaves as $|q_{\mathfrak a}|=\exp(-4\pi^2/(s^2w_{\mathfrak a}\beta))$.
Consequently, as $\beta\to0^+$,
  \bea
  F\left(\mathfrak{a}+\frac{i\beta}{2\pi}\right)
  &=& \widetilde A_{\mathfrak a} \exp\left(-\frac{4\pi^2\nu_{\mathfrak a}} {s^2w_{\mathfrak a}\beta}\right) \left[1+\mathcal O(e^{-\delta_{\mathfrak a}/\beta})\right],
  \label{eq:unit-cusp-asymptotic}
  \eea
where $\delta_{\mathfrak a}>0$ and the constant phase has been absorbed into $\widetilde A_{\mathfrak a}$. Note that the corrections to the leading exponential behavior are exponentially suppressed, without power-law corrections in $\beta$. For a finite order multiplier case \eqref{finitemul} the cusp orders could be rational, since an appropriate positive integral power of the function has a trivial multiplier and integral cusp orders.

By the valence formula, $F$ is a modular unit if and only if
  \bea
  \sum_{\mathfrak a\ {\rm cusp}}\operatorname{ord}_{\mathfrak a}F = 0.
  \label{eq:unit-cusp-criterion}
  \eea
Thus, once scalar modularity is known, the leading exponential coefficients at all cusps, together with the order at infinity, suffice to diagnose the modular-unit property. At a finite cusp $\mathfrak a=h/s$, the coefficient $C_{\mathfrak a}$ of $1/\beta$ in $\log|F|$ determines the order through $\nu_{\mathfrak a}=-s^2w_{\mathfrak a}C_{\mathfrak a}/(4\pi^2)$.

Let us specialize to the normalized twined character $\hat{\chi}_{V,g}$. Approaching the cusp at $\tau=0$ along the imaginary axis is actually the high-temperature limit $q=e^{-\beta}$ with $\beta\to 0^+$, which corresponds, in the Schur index viewpoint, to the duality- and R-symmetry-twisted circle reduction. If the normalized character behaves as
  \bea
  \hat\chi_{V,g}\left(\frac{i\beta}{2\pi}\right)
  &\sim&A_g\beta^{-p_g}\exp(C_g/\beta),
  \label{eq:unit-cardy-obstruction}
  \eea
with $p_g\ne0$, it cannot be a weight-zero modular function meromorphic at the cusps, and thus cannot be a modular unit. Even for $p_g=0$, corrections proportional to powers of $\beta$ after factoring out the leading exponential factor are incompatible with \eqref{eq:unit-cusp-asymptotic}. The converse does not hold: a finite exponential-normalized limit at one cusp does not exclude zeros in the upper half-plane. For the relation between high-temperature asymptotics and modular properties of Schur indices, see \cite{ArabiArdehaliMartoneRossello:2023}.

The obstruction in \eqref{eq:unit-cardy-obstruction} suggests a relation between the modular-unit property and the duality action on the Coulomb branch of the four-dimensional SCFT. Let $\mathcal M_{\rm C}$ be the Coulomb branch and the supersymmetry-preserving duality action $\mathcal G$ induces the automorphism $g$ of the VOA. We assume that $\mathcal G$ induces a finite-order action on $\mathcal M_{\rm C}$. We denote the $\mathcal G$-invariant part of the Coulomb branch and its complex dimension by
  \bea
  \mathcal M_{{\rm C}}^{\mathcal G}
  =\{u\in\mathcal M_{{\rm C}} \mid \mathcal G(u)=u\}, ~~~~
  r_{\mathcal G}=\dim_{\mathbb C}\mathcal M_{{\rm C}}^{\mathcal G}.
  \label{eq:duality-CB-fixed-locus}
  \eea
If the Coulomb branch chiral ring is freely generated by Coulomb branch operators $u_i$, we can choose generators with definite eigenvalues $\mathcal G(u_i)=\lambda_i u_i$. In terms of $\lambda_i$,
$r_{\mathcal G}=\sum_i\delta_{\lambda_i,1}$.\\
\\
\noindent {\bf Conjecture 3 (Modular units and the duality action on the Coulomb branch).}
{\it Consider a four-dimensional $\mathcal N=2$ SCFT with a finite-order supersymmetry-preserving duality action $\mathcal G$ giving rise to a topological duality defect. If the corresponding normalized twined vacuum character $\hat\chi_{V,g}$ is a modular unit for a congruence subgroup, then the $\mathcal G$-invariant  Coulomb branch is zero-dimensional:
  \bea
  \hat\chi_{V,g}\ \text{is a modular unit}
  \quad\Longrightarrow\quad r_{\mathcal G}=0.
  \label{eq:conj-CB-modular-unit}
  \eea}
\\
\noindent The physical motivation for this conjecture comes from the $\mathcal G$-twisted circle reduction. A constant Coulomb branch expectation value can survive the twist only if it is invariant under $\mathcal G$. The surviving noncompact directions may give rise to polynomial factors in the high-temperature asymptotics of the twined character, thereby obstructing the modular-unit property. The conjecture itself, however, is formulated entirely in terms of four-dimensional Coulomb branch data and the associated VOA character, without referring to the reduced effective theory. 

Evidence for this relation will be seen in the case-by-case studies in sections \ref{N=4} and \ref{N=2}, and be provided by the general-rank analysis of $\mathcal N=4$ $SU(N)$ SYM in section~\ref{subsec:3dN=4}. 

\section{Non-invertible duality defects in $\mathcal{N}=4$ SYM}
\label{N=4}
As the first example, we consider the defect Schur index of four-dimensional $\mathcal{N}=4$ $SU(N)$ super Yang-Mills theory studied in \cite{Maruyoshi:2026cmr}. The $SL(2,\mathbb{Z})$ duality transformation acts on this theory. The gauge coupling constant is transformed by
  \bea
  \tau_{\rm YM}  \rightarrow \frac{a \tau_{\rm YM} + b}{c \tau_{\rm YM} + d}, ~~~~
  \left( \begin{matrix} a & b \\ c & d \end{matrix} \right) \in SL(2, \mathbb{Z}).
  \eea
The fundamental elements in $SL(2, \mathbb{Z})$ are $S: \left( \begin{smallmatrix} 0 & -1 \\ 1 & 0 \end{smallmatrix} \right)$ and $T: \left( \begin{smallmatrix} 1 & 1 \\ 0 & 1 \end{smallmatrix} \right)$. The duality transformation also acts on the supercharges $\mathcal Q^I$ ($I=1,2,3,4$) as \cite{Intriligator:1998ig,Kapustin:2006pk}  
  \bea
  \mathcal{Q}^I  \rightarrow \left( \frac{|c \tau_{\rm YM} + d|}{c \tau_{\rm YM} + d} \right)^{\frac{1}{2}} \mathcal{Q}^I 
  \label{eq:N4-SYM-supercharge}
  \eea
leaving the scalars invariant.

Even at the self-dual point where the phase in \eqref{eq:N4-SYM-supercharge} is $\omega^{-1/2}$, with $\omega=i$ for $S$ and $\omega=e^{\pi i/3}$ for $ST$ ($\tau_{{\rm YM}}=i$ and $e^{2\pi i/3}$ respectively), the duality transformation by $S$ or $ST$ does not induce a symmetry since it also transforms the global forms. However, by combining it with the gauging the $\mathbb{Z}_N$ one-form symmetry which also acts on the global form (and stacking with the counterterm when required), this becomes a genuine symmetry. The resulting duality symmetry defect satisfies non-invertible fusion rules \cite{Choi:2021kmx,Kaidi:2021xfk,Kaidi:2022uux, Heckman:2022xgu, Lawrie:2023tdz}. 

To preserve the supersymmetries compatible with the Schur index we further combine the duality transformation with the R-symmetry rotation $\omega^{R_\zeta}$ generated by
  \bea
  R_\zeta = r + \zeta F,
  \eea
where $r$ and $F$ are the generators of the $U(1)_r$ and the Cartan of $SU(2)$ flavor symmetries respectively, when we choose the particular $\mathfrak{su}(2,2|2) \subset \mathfrak{psu}(2,2|4)$. We normalize $F$ to have eigenvalues $\pm 1$ on a doublet. The four chiral supercharges have $(r, F)$ charges $(\frac12 , 0)$, $(\frac12, 0)$, $(-\frac12 , 1)$ and $(-\frac12, -1)$. The rotation therefore cancels the phase in \eqref{eq:N4-SYM-supercharge} for the first two supercharges for any $\zeta$. When $\zeta=1$ the preserved supersymmetry is $\mathcal{N}=3$.

The VOA associated to the $\mathcal N=4$ $SU(N)$ SYM is $\mathcal V(A_{N-1})$ \cite{Beem:2013sza,Bonetti:2025kan} with central charge $c_{2d} = - 3 (N^2-1)$. This VOA is strongly generated by the operators $(J, G, \tilde{G}, T)$ and $(W_p, G_{W_p},\tilde G_{W_p}, T_{W_p})$ with $p=3,4,\ldots N$, forming the $\mathfrak{psl}(2|2)$ multiplets. This includes the small $\mathcal N=4$ superconformal algebra which is generated by the former set of operators, where $J=(J^3,J^\pm)$ are $\mathfrak{sl}(2)_j$ affine current generators. The charges and weights are listed in table \ref{tab:Wgenerator}.
\begin{table}[t]
    \centering
    \begin{tabular}{|c||c|c|c|c|c|c|c|c|}
        \hline
        $\mathfrak{psl}(2|2)$ multiplet & \multicolumn{4}{|c|}{$\mathbb{J}$} & \multicolumn{4}{|c|}{$\mathbb{W}_{p>2}$} \\\hline
        Operators & $J$ & $G$ & $\tilde{G}$ & $T$ & $W_{p}$ & $G_{W_{p}}$ & $\tilde{G}_{W_{p}}$ & $T_{W_{p}}$ \\\hline
        Conformal weight & $1$ & $\frac{3}{2}$ & $\frac{3}{2}$ & $2$ & $\frac{p}{2}$ & $\frac{p+1}{2}$ & $\frac{p+1}{2}$ & $\frac{p+2}{2}$ \\\hline
        $\mathfrak{sl}(2)_{j}$ spin & $1$ & $\frac{1}{2}$ & $\frac{1}{2}$ & $0$ & $\frac{p}{2}$ & $\frac{p-1}{2}$ & $\frac{p-1}{2}$ & $\frac{p-2}{2}$\\\hline
    \end{tabular}
    \caption{Strong generators of $\mathcal V(A_{N-1})$ and their charges.}
    \label{tab:Wgenerator}
\end{table}
Furthermore, there is an outer automorphism $\mathfrak{sl}(2)_{\rm out}$ under which $(G, \tilde{G})$ and $(G_{W_p}, \tilde G_{W_p})$ transform as doublets. Let us normalize the Cartan $\mathfrak{gl}(1)_r$ of $\mathfrak{sl}(2)_{\rm out}$ such that each doublet has charge $(\frac12, -\frac12)$.

It is straightforward to see how the action of the duality symmetry transformation on the Schur operators descends to the VOA action on the generators. It turns out that it is the combination of $\mathfrak{sl}(2)_{\rm out}$ and $\mathfrak{sl}(2)_j$. Then, the non-invertible defect Schur index is identified with the following twined  character \cite{Maruyoshi:2026cmr}
  \bea
  \chi_{N,k}^{(\zeta)}(q,1) = \operatorname{STr}_{\mathcal{V}(A_{N-1})} q^{L_{0}} \omega^{2r+\zeta j},
  \label{VtwinedN}
  \eea
where $k={\rm d}$ and ${\rm tr}$ (with $\omega=i$ and $e^{\pi i/3}$) for the duality and triality defects respectively. The flavor fugacity is set to one. We use $j=  2 J^3$ as the Cartan generator of $\mathfrak{sl}(2)_j$. 

For a component of a $\mathbb W_p$ multiplet, let the superscript $(j)$ denote its eigenvalue under the Cartan generator $j=2J^3$. The action of $g_\zeta=\omega^{2r+\zeta j}$ on the strong generators ($p=3,\ldots,N$) is
  \bea
  g_\zeta:~~~ W_p^{(j)} &\mapsto& \omega^{\zeta j}W_p^{(j)}, ~~~~
  T_{W_p}^{(j)} \mapsto \omega^{\zeta j}T_{W_p}^{(j)}, \nonumber \\
  G_{W_p}^{(j)} &\mapsto& \omega^{1+\zeta j}G_{W_p}^{(j)}, ~~~~
  \widetilde G_{W_p}^{(j)} \mapsto \omega^{-1+\zeta j}\widetilde G_{W_p}^{(j)}. 
  \label{eq:N4-general-multiplet-action}
  \eea
The allowed values of $j$ follow from the $\mathfrak{sl}(2)_j$ spins listed in table~\ref{tab:Wgenerator}. For example, $j=-p,-p+2,\ldots,p$ for the components of $W_p$. The same formula applies to the $\mathbb J$ multiplet of the small $\mathcal N=4$ superconformal algebra upon setting $p=2$ and identifying $(W_2,G_{W_2},\widetilde G_{W_2},T_{W_2})=(J,G,\widetilde G,T)$. For reference, we make explicit the action on the $\mathbb J$ multiplet generators. The stress tensor $T$ is invariant for any $\zeta$. Then, for the duality defect, with $g_\zeta^{\rm d}=i^{2r+\zeta j}$, the actions for $\zeta=1$ and $\zeta=0$ are
  \bea
  g_1^d:\quad
  &(J^3,J^\pm)& \mapsto ~~~(J^3,-J^\pm), \nonumber\\
  &(G^+,G^-,\widetilde G^+,\widetilde G^-)& \mapsto ~~~(-G^+,G^-,\widetilde G^+,-\widetilde G^-), \nonumber\\
  g_0^d:\quad
  &(J^3,J^\pm)& \mapsto ~~~(J^3,J^\pm), \nonumber\\
  &(G^\pm,\widetilde G^\pm)& \mapsto ~~~ (iG^\pm,-i\widetilde G^\pm).
  \label{eq:N4-duality-generator-action}
  \eea
For the triality defect, we put $g_\zeta^{\rm tr}=\omega^{2r+\zeta j}$, $\omega=e^{\pi i/3}$, and $\xi=\omega^2=e^{2\pi i/3}$. Then
  \bea
  g^{\rm tr}_1:\quad
  &(J^3,J^+,J^-)&\mapsto ~~~(J^3,\xi J^+,\xi^{-1}J^-), \nonumber\\
  &(G^+,G^-,\widetilde G^+,\widetilde G^-)& 
  \mapsto ~~~(\xi G^+,G^-,\widetilde G^+,\xi^{-1}\widetilde G^-). \nonumber \\
  g^{\rm tr}_0:\quad
  &(J^3,J^\pm)& \mapsto ~~~(J^3,J^\pm), \nonumber\\
  &(G^\pm,\widetilde G^\pm)& \mapsto ~~~(\omega G^\pm,\omega^{-1}\widetilde G^\pm).
  \label{eq:N4-triality-generator-action}
  \eea
These actions enter the twined Zhu recursion used to derive the MLDEs in appendix~\ref{app:twined-zhu}. The parameter $\zeta$ can be chosen freely, but we focus on $\zeta=1$ and $\zeta=0$ cases in the following.

\subsection{BRST construction of VOA characters}
\label{subsec:BRST}
The VOA $\mathcal V(A_{N-1})$ belongs to the family of VOAs labelled by complex reflection groups introduced in \cite{BonettiMeneghelliRastelli:2019}, with the reflection group being the Weyl group of $A_{N-1}$. To evaluate the twined character of this VOA, we employ the free-field BRST construction developed in \cite{ArakawaKuwabaraMoller:2023}. In this subsection we express the twined character as the Euler--Poincar\'e trace with the $g_\zeta$ insertion at general $N$, which will also be used in section~\ref{sec:general-rank-reduction}. 

The BRST construction associated with $\mathcal N=4$ $U(N)$ SYM starts with a free-field vertex superalgebra carrying a $\mathfrak{gl}(N)$ action. The matter fields comprise adjoint bosons $(X,Y)$, auxiliary bosons $(\gamma,\beta)$ and fermions $(\psi,\phi)$, each auxiliary pair transforming in the fundamental and antifundamental representations, respectively. All matter fields have conformal weight $1/2$ and canonical free-field OPEs. The $\mathfrak{gl}(N)$ chiral moment map is denoted by
  \bea
  \mu_{ij}
  &=&\sum_{l=1}^{N}\bigl( X_{il}Y_{lj} - X_{lj}Y_{il} \bigr) + \gamma_i\beta_j + \psi_i\phi_j,
  \nonumber
  \eea
where the products are normal ordered. By introducing adjoint fermionic ghosts $(\Psi,\Phi)$ of conformal weights $(0,1)$ and ghost degrees $(1,-1)$, one defines the nilpotent BRST differential $Q_{\rm BRST}$ as the zero mode of the BRST current $J_{\rm BRST}=\sum_a \mu_a\Psi^a-\frac12\sum_{a,b,c}f_{ab}{}^c\Psi^a\Psi^b\Phi_c$, where $f_{ab}{}^c$ are the $\mathfrak{gl}(N)$ structure constants and $\Psi^a(z)\Phi_b(w)\sim\delta^a_b/(z-w)$.

The relative BRST complex $\mathcal C$ is defined by the antighost zero-mode constraints and $\mathfrak{gl}(N)$ invariance, implementing the moment-map constraints and gauge quotient. Its cohomology is concentrated in degree zero, and $\mathsf V_{S_N}=H^0(\mathcal C,Q_{\rm BRST})$ is the resulting vertex superalgebra \cite{ArakawaKuwabaraMoller:2023}. The sector associated with the free center-of-mass $U(1)$ part consists of a symplectic boson pair represented by $\Tr X,\Tr Y$ and a symplectic fermion pair represented by $\phi\gamma/\sqrt N,\beta\psi/\sqrt N$. Removing this factor gives $\mathcal V(A_{N-1})$. 

The free-field system admits two commuting $\mathfrak{gl}(1)_{j_f}$ and $\mathfrak{gl}(1)_{F_f}$ actions whose generators are $j_f$ and $F_f$ respectively. Let $s$ and $\omega$ be their fugacities, then the actions on the free fields are
  \bea
  (X,Y)&\mapsto&(sX,s^{-1}Y),~~~~~
  (\psi,\phi)\mapsto(\omega\psi,\omega^{-1}\phi),
  \eea
and the remaining fields invariant. Both actions preserve the free-field OPEs, the moment map and the BRST differential, and thus descend to the relative BRST cohomology. They also preserve the decomposition into the free $U(1)$ sector and its commutant. To identify these actions on $\mathcal V(A_{N-1})$, let $X'$ and $Y'$ be the traceless parts of $X$ and $Y$ respectively. The small $\mathcal N=4$ generators are represented by the following BRST cocycles\footnote{We have interchanged the names of the two supercurrent doublets relative to those of \cite{ArakawaKuwabaraMoller:2023} to match our $r$-charge convention.}:
  \bea
  J^+
  &=&\frac12\Tr(X'^2),~~~
  J^-=-\frac12\Tr(Y'^2),~~~
  J^3=\frac12\Tr(X'Y'),~~~
  T = \widetilde G^+_{(0)}G^--\partial J^3, \nonumber\\
  G^+
  &=&-\beta X'\psi,~~~ G^-=-\beta Y'\psi, ~~~ \widetilde G^+=\phi X'\gamma,~~~ \widetilde G^-=\phi Y'\gamma, 
  \eea
where $(0)$ denotes the VOA product giving the simple pole of the OPE. These representatives immediately identify $j_{\rm f}$ with $j=2J^3_0$ and $F_f$ with $2r$ on the small $\mathcal N=4$ generators. The same identification holds for the $\mathbb W_p$ multiplets, as can be seen from their highest-weight components $\Tr(X'^p)$ and the action of the small $\mathcal N=4$ supercurrent modes, and thus extends to the entire $\mathcal V(A_{N-1})$. By setting $s=a\omega^\zeta$ we get the factor (with the flavor fugacity) $s^{j_{\rm f}}\omega^{F_f}=a^j\omega^{2r+\zeta j}$. Note that this argument identifies the Cartan action needed here, without requiring a lift of the full outer $SL(2,\mathbb C)$ to the free-field system.

Now we turn to evaluate the twined character. The vanishing of higher and lower cohomology allows the supercharacter to be obtained from the Euler--Poincar\'e trace. The insertion is allowed if it commutes with the BRST differential. The relative complex excludes the undifferentiated $\Psi$ fields, so both ghost towers start at weight one. The gauge-invariant projection is implemented by the Haar integral. With the two Cartan fugacities $s$ and $\omega$, we obtain the free-field Euler trace projected to gauge invariants
  \bea
  \mathcal B_N
  &=&\int_{U(N)}d\mu(z)\, \operatorname{PE} \Bigg[ \frac{\sqrt{q}}{1-q}\bigl((s+s^{-1})\chi_{\rm {\bf adj}} + (1-\omega)\chi_{\bf N} +(1-\omega^{-1})\chi_{\overline{\bf N}}\bigr) -\frac{2q}{1-q}\chi_{\rm {\bf adj}} \Bigg], \nonumber \\ & &
  \label{eq:N4-general-BRST}
  \eea
where $\chi_{\rm {\bf adj}}=\sum_{i,j=1}^N z_i/z_j$, $\chi_{\bf N}=\sum_{i=1}^N z_i$ and $\chi_{\overline{\bf N}}=\sum_{i=1}^N z_i^{-1}$. Then, by using the tensor-product decomposition \cite{ArakawaKuwabaraMoller:2023}, we divide out the $U(1)$ contribution
  \bea
  C(q;s,\omega)&=&
  \frac{(\omega q;q)_\infty(q/\omega;q)_\infty}
  {(s\sqrt{q};q)_\infty(\sqrt{q}/s;q)_\infty},
  \label{Cfree}
  \eea
where $(x;q)_{\infty} = \prod_{n=0}^{\infty}(1-xq^{n})$ is the $q$-Pochhammer symbol. The auxiliary two-fugacity character $\chi_N(q;s,\omega)=\mathcal B_N/C(q;s,\omega)$ by setting the fugacity $s=a\omega^\zeta$ is the twined character of $\mathcal V(A_{N-1})$ with the flavor fugacity
  \bea
  \chi_{N,k}^{(\zeta)}(q,a)=\chi_N(q;a \omega^\zeta,\omega),~~~~\hat\chi_{N,k}^{(\zeta)}(\tau,a)= q^{\frac{N^2-1}{8}} \chi_{N,k}^{(\zeta)}(q,a),
  \eea
where $k={\rm d},{\rm tr}$ as above. We also use the labels $k=4,6$ for the duality and triality defects, respectively. A change of $\zeta$ can be absorbed into the flavor fugacity in this representation. By defining the multiplicative theta function $\theta(x;q)=(x;q)_\infty(q/x;q)_\infty$ and setting $A=a \omega^\zeta \sqrt{q}$, \eqref{eq:N4-general-BRST} and \eqref{Cfree} give
  \bea
  \chi_{N,k}^{(\zeta)}(q,a)
  &=&\frac{(q;q)_\infty^{2N}} {N!\,\theta(A;q)^{N-1}(\omega q;q)_\infty(q/\omega;q)_\infty} \nonumber\\
  & & \times\int_{[0,1]^N}d^Nx\ \prod_{i=1}^N\frac{\theta(\omega \sqrt{q} z_i;q)}{\theta(\sqrt{q}z_i;q)} \prod_{i\ne j} \frac{\theta(z_i/z_j;q)}{\theta(Az_i/z_j;q)},
  \label{eq:general-rank-CT}
  \eea
where $z_i=e^{2\pi i x_i}$. We will use this integral representation to evaluate the twined characters in the following subsections and to study their high-temperature limits in section~\ref{sec:general-rank-reduction}.

Before proceeding to the closed forms of the twined characters, we record the normalized ordinary (untwined) characters derived in \cite{BourdierDrukkerFelix:2015,BeemRazamatSingh:2022}:
  \bea
  \hat\chi_{2,{\rm id}}(\tau,1)
  &=&-\frac{D_q\theta_4(\tau)}{\eta(\tau)^3},\nonumber\\
  \hat\chi_{3,{\rm id}}(\tau,1)
  &=&\frac{1-E_2(\tau)}{24},\nonumber\\
  \hat\chi_{4,{\rm id}}(\tau,1)
  &=&\frac{(2D_q^2-D_q)\theta_4(\tau)}{12\eta(\tau)^3},
  \label{eq:N4-untwined-characters}
  \eea
where $D_q^2$ denotes the ordinary second derivative $(q\partial_q)^2$, rather than the modular-covariant derivative $D_q^{(2)}$. These can also be obtained by setting $s=\omega=1$ in \eqref{eq:general-rank-CT} and multiplying $q^{(N^2-1)/8}$. By using the modular $S$ transformations of the theta and eta functions and $E_2$, we find $\hat\chi_{N,{\rm id}}(i\beta/(2\pi),1)\sim \frac{\pi^{N-1}}{N!\beta^{N-1}}$ as $\beta\to0^+$ for $N=2,3,4$. Thus, by the cusp-asymptotic criterion discussed in section~\ref{sec:MLDEgeneral}, none of these untwined characters is a modular unit.

\subsection{$SU(2)$ SYM}
\label{subsec:N4_SU2_duality_closed}
We consider the modular properties of the twined character. For $N=2$, the integral in \eqref{eq:general-rank-CT} is performed to get the following form (see appendix \ref{app:BRST} for the detailed computation)
  \bea
  \chi_{2,k}^{(\zeta)}(q,a) =  \frac{\theta(s\sqrt{q}/\omega)-\theta(\omega s\sqrt{q})}{s\sqrt{q}(\omega-\omega^{-1})\theta(s^2 q)},
  \label{eq:newA1twined}
  \eea
where $s=a\omega^\zeta$. At $s=1$, both the numerator and the denominator vanish. The ratio is understood by continuity.

\subsubsection{Duality defect}
Let us now focus on the duality defect case $\omega = i$. By using the Jacobi triple product identity twice, we obtain the closed form:
  \bea
  \chi_{2,{\rm d}}^{(\zeta)}(q,a)  = \frac{ (q^{4};q^{4})_{\infty}(s^{2}q^{4};q^{4})_{\infty}(s^{-2}q^{4};q^{4})_{\infty} }{ (q;q)_{\infty}(s^{2}q;q)_{\infty}(s^{-2}q;q)_{\infty} }.
  \label{A1dualitytwine}
  \eea
To obtain the unflavored character we set $s=i^{\zeta}$. We will consider in detail the $\zeta=1$ and $\zeta=0$ cases which correspond to the $\mathcal{N}=3$ preserving and $U(1)_r$-twisted defects respectively. These twined characters are
  \bea
  \chi_{2,{\rm d}}^{(1)}(q,1) 
  &=& \prod_{n=1}^{\infty} \frac{ (1-q^{4n})(1+q^{4n})^{2}}{(1-q^{n})(1+q^{n})^{2}} \nonumber \\
  &=& 1-q+q^{2}-2q^{3}+4q^{4}-5q^{5}+6q^6-9q^7+13q^8 + \cdots, \\
  \chi_{2,{\rm d}}^{(0)}(q,1) 
  &=& \frac{(q^4;q^4)_\infty^3}{(q;q)_\infty^3} \nonumber \\
  &=& 1+3q+9q^2 + 22q^3 + 48 q^4 + 99 q^5 + 194 q^6 + 363 q^7 + 657 q^8 + \ldots.
  \label{eq:N4-duality-unrefined-product}
  \eea
The twined character with the flavor fugacity can be obtained by setting $s=a\omega^\zeta$ in \eqref{A1dualitytwine}:
  \bea
  \chi_{2,{\rm d}}^{(\zeta)}(q,a) = \prod_{n=1}^\infty \frac{(1-q^{4n})(1-e^{i\pi\zeta}a^2q^{4n}) (1-e^{-i\pi\zeta}a^{-2}q^{4n})}{(1-q^n)(1-e^{i\pi\zeta}a^2q^n) (1-e^{-i\pi\zeta}a^{-2}q^n)}.
  \label{eq:N4-duality-product-expanded}
  \eea
For integer $\zeta$, the phases $e^{\pm i\pi\zeta}$ equal $(-1)^\zeta$. This proves the product formula proposed in \cite{Maruyoshi:2026cmr}.

\paragraph{$\mathcal N=3$ preserving case ($\zeta=1$).}
We set $\zeta=1$. It is remarkable that the normalized twined character can be rewritten as the eta quotient
  \bea
  \hat\chi_{2,{\rm d}}^{(1)}(\tau,1) =q^{3/8} \chi_{2,{\rm d}}^{(1)}(q,1) = \frac{\eta(\tau)\eta(8\tau)^{2}}{\eta(2\tau)^{2}\eta(4\tau)},
  \label{eq:N4-duality-eta}
  \eea
where $q=e^{2 \pi i \tau}$. In this form, the modular structure is manifest: it is a weight-zero eta quotient satisfying \eqref{modularweightzero}, thus is a modular unit for $\Gamma_0(8)$. 

Connection with an MLDE is easily seen from the eta quotient form. By taking a logarithmic derivative of \eqref{eq:N4-duality-eta} and using the identity \eqref{eq:eta-derivative}, we immediately obtain that the twined character satisfies the first order modular differential equation
  \bea
  \left[ D_{q} - \frac{1}{24} 
  \left( E_{2}(\tau) - 4E_{2}(2\tau) - 4E_{2}(4\tau) + 16E_{2}(8\tau) \right) \right] \hat\chi_{2,{\rm d}}^{(1)}(\tau,1)
   = 0.
  \label{eq:N4-duality-first-order-MLDE}
  \eea
The coefficient in \eqref{eq:N4-duality-first-order-MLDE} is a weight-two modular combination. Notice that the individual $E_{2}$ functions are quasi-modular, while the anomalous terms cancel in the above linear combination, as is clear from the fact that it is the logarithmic derivative of the weight-zero eta quotient \eqref{eq:N4-duality-eta}.

At this stage one may wonder if this is compatible with the MLDE which is obtained from the null vector relation of $\mathcal V(A_1)$. As stated in section \ref{sec:MLDEgeneral}, the MLDE can be obtained starting from the null state in this case at level $4$:\footnote{The coefficients $1/2$ of the supercurrent bilinear and $-1$ of $L_{-4}$ differ from those in Eq.~(6.21) of \cite{BeemRastelli:2018}. We have checked these coefficients against the small $\mathcal N=4$ OPEs in our convention and verified that they reproduce the untwined MLDE in Eq.~(6.23) of the same reference.}
  \bea
  \mathcal N_T = \biggl[ L_{-2}^2 + \frac12\varepsilon_{\alpha\beta} \bigl(
  \widetilde G^\alpha_{-5/2}G^\beta_{-3/2} -G^\alpha_{-5/2}\widetilde G^\beta_{-3/2} \bigr)
   - \kappa_{AB}J^A_{-2}J^B_{-2} -L_{-4} \biggr]|0\rangle.
  \label{eq:nullvectorVA1}
  \eea
For $\zeta=1$ the insertion $g_1^{\rm d}=i^{2r+j}$ fixes $T,J^3,G^-,\widetilde G^+$ and changes the signs of $J^\pm,G^+,\widetilde G^-$. Applying the $g_1^{\mathrm d}$-twined Zhu recursion to \eqref{eq:nullvectorVA1} yields the second order MLDE acting on the normalized character:
  \bea
  \left[ D_q^{(2)} + A_1 D_q + B_1 \right] \hat\chi_{2,{\rm d}}^{(1)}(\tau,1) = 0,
  \label{eq:N4-duality-null-recursion}
  \eea
with
  \bea
  A_1
  &=& -\mathbb E_2 \left[\begin{smallmatrix}-1\\+1\end{smallmatrix}\right] -\mathbb E_2 \left[\begin{smallmatrix}-1\\-1\end{smallmatrix}\right] = \frac1{24}\widetilde\Theta_{(0,1)}, \nonumber\\
  B_1
  &=& 9\biggl( \mathbb E_4 \left[\begin{smallmatrix}-1\\+1\end{smallmatrix}\right] +\mathbb E_4 \left[\begin{smallmatrix}-1\\-1\end{smallmatrix}\right] -\mathbb E_4 -\mathbb E_4 \left[\begin{smallmatrix}+1\\-1\end{smallmatrix}\right] \biggr) = -\frac3{128}\widetilde\Theta_{(1,1)}.
  \label{eq:N4-duality-null-coefficients}
  \eea
The twisted Eisenstein series are defined in \eqref{eq:app-twisted-Eisenstein}. For the detailed derivation, see appendix~\ref{app:SYMtriality}. Actually, this is the same as the equation proposed in \cite{Maruyoshi:2026cmr}.

To see that the first order MLDE \eqref{eq:N4-duality-first-order-MLDE} is compatible with the second order one \eqref{eq:N4-duality-null-recursion}, we define
  \bea
  f(\tau) = \frac{1}{24}\left( E_2(\tau)-4E_2(2\tau)-4E_2(4\tau)+16E_2(8\tau) \right),
  \label{eq:N4-duality-f-factor}
  \eea
so that the first order operator is $\mathcal L_1 = D_q - f$. Then, the following weight-four modular form identity holds:
  \bea 
  \mathcal D_2 f+f^2 + \frac{1}{24}\widetilde{\Theta}_{(0,1)}f = \frac{3}{128}\widetilde{\Theta}_{(1,1)}.
  \label{eq:N4-duality-factorization-identity}
  \eea
This identity can be verified as an equality of weight-four modular forms for $\Gamma_0(8)$. It follows that the second order differential operator factorizes exactly as
  \bea
  \mathcal L_2
  \equiv D_q^{(2)} + \frac{1}{24} \widetilde{\Theta}_{(0,1)} D_q^{(1)} - \frac{3}{128}\widetilde{\Theta}_{(1,1)} 
  = \left( \mathcal D_2+f+\frac{1}{24} \widetilde{\Theta}_{(0,1)} \right) \left(D_q-f\right).
  \label{eq:N4-duality-factorization}
  \eea
Thus, every solution of the first order MLDE also solves the second order MLDE.

The factorization \eqref{eq:N4-duality-factorization} is possible because we allow a larger ring of modular-form coefficients. The second order MLDE derived from the null vector relation has coefficients in $M_*(\Gamma_0(2))$. By contrast, the coefficient $f$ of the first order MLDE is a weight-two modular form for the subgroup $\Gamma_0(8)\subset\Gamma_0(2)$, but not for $\Gamma_0(2)$ itself. Thus, there is no first order MLDE for this character with a holomorphic weight-two coefficient in $M_2(\Gamma_0(2))$. The minimal order is therefore two when coefficients are restricted to $M_*(\Gamma_0(2))$, whereas it is one when coefficients in $M_*(\Gamma_0(8))$ are admitted.

\paragraph{$\mathcal N=2$ defect case ($\zeta=0$).}
Let us shortly see the $\zeta=0$ case. From \eqref{eq:N4-duality-unrefined-product} it is obvious that the normalized character is 
  \bea
  \hat\chi_{2,{\rm d}}^{(0)}(\tau,1)
  &\equiv& q^{3/8}\chi_{2,{\rm d}}^{(0)}(q,1)
   = \frac{\eta(4\tau)^3}{\eta(\tau)^3}.
  \label{eq:N4-duality-zeta0-eta}
  \eea
This is a weight-zero eta quotient, thus is a modular unit for $\Gamma_0(4)$. By taking the logarithmic derivative, we get
  \bea
  \left[ D_q-\frac{1}{8}\left(4E_2(4\tau)-E_2(\tau)\right) \right]\hat\chi_{2,{\rm d}}^{(0)}(\tau,1) = 0.
  \label{eq:N4-duality-zeta0-MLDE}
  \eea
The coefficient is a weight-two modular form for $\Gamma_0(4)$. 

The null vector relation \eqref{eq:nullvectorVA1} yields a second order MLDE for $\zeta=0$. The resulting equation is
  \bea
  \left[ D_q^{(2)} + A_0 D_q + B_0  \right] \hat\chi_{2,{\rm d}}^{(0)}(\tau,1) = 0,
  \label{eq:N4-duality-zeta0-second-order-MLDE}
  \eea
where
  \bea
  A_0
  &=&-\mathbb E_2 \left[\begin{smallmatrix}-1\\i\end{smallmatrix}\right] -\mathbb E_2 \left[\begin{smallmatrix}-1\\-i\end{smallmatrix}\right]
   = \frac{-E_2(\tau)+4E_2(2\tau)-4E_2(4\tau)}{12}, \nonumber\\
  B_0
  &=& 9\biggl( \mathbb E_4 \left[\begin{smallmatrix}-1\\i\end{smallmatrix}\right] +\mathbb E_4 \left[\begin{smallmatrix}-1\\-i\end{smallmatrix}\right] -2\mathbb E_4 \biggr) 
   = \frac{-9E_4(\tau)+10E_4(2\tau)-16E_4(4\tau)}{320}.
  \label{eq:N4-duality-zeta0-second-order-coefficients}
  \eea
The coefficients $A_0$ and $B_0$ are of weights two and four for $\Gamma_0(4)$, respectively. As in the $\zeta=1$ case, the second order MLDE factorizes into the first order one \eqref{eq:N4-duality-zeta0-MLDE}.

\subsubsection{Triality defect }
\label{subsubsec:N4_SU2_triality_closed}
Let us turn to the triality defect. In this case, the formula \eqref{eq:newA1twined} with $\omega=e^{\pi i/3}$ leads by using the Jacobi theta product identity and the quintuple product identity to the closed form
  \bea
  \chi_{2,{\rm tr}}^{(\zeta)}(q,a) = \frac{(q^3;q^3)_\infty(sq^{3/2};q^3)_\infty(s^{-1}q^{3/2};q^3)_\infty (s^2q^6;q^6)_\infty(s^{-2}q^6;q^6)_\infty}{(q;q)_\infty(s^2q;q)_\infty(s^{-2}q;q)_\infty},
  \label{eq:N4-triality-unrefined-closed}
  \eea
where $s=a\omega^{\zeta}$. See appendix \ref{app:BRST} for the detailed evaluation. For the $\zeta=1$ and $\zeta=0$ cases, let $Q=q^{3/2}$. The twined characters where the flavor fugacity is set to $1$ simplify to
  \bea
  \chi_{2,{\rm tr}}^{(1)}(q,1)
  &=& \frac{(Q;Q)_\infty (Q^6;Q^6)_\infty^2}{ (Q^2;Q^2)_\infty^2(Q^3;Q^3)_\infty} 
  \label{eq:N4-triality-unrefined-sum}\\
  &=& 1-q^{3/2}+q^{3}-q^{9/2}+2q^{6}-3q^{15/2}+3q^{9}+\cdots. 
  \nonumber \\
  \chi_{2,{\rm tr}}^{(0)}(q,1)
  &=& \frac{(Q;Q)_\infty^2(Q^4;Q^4)_\infty^2}{(q;q)_\infty^3(Q^2;Q^2)_\infty} \label{eq:N4trialityzeta0} \\
  &=& 1+3q-2q^{3/2}+9q^2-6q^{5/2}+22q^3-18q^{7/2}+51q^4-44q^{9/2}+108q^5 \nonumber\\
  &&-102q^{11/2}+221q^6-216q^{13/2} +429q^7-438q^{15/2}+810q^8-846q^{17/2} + \ldots 
  \nonumber 
  \eea

\paragraph{$\mathcal N=3$ preserving case ($\zeta=1$).}
As in the duality defect case, we consider the normalized character with $\zeta=1$, which is evaluated to be
  \bea
  \hat\chi_{2,{\rm tr}}^{(1)}(\tau,1) = q^{3/8} \chi_{2,{\rm tr}}^{(1)}(q,1) = \frac{\eta(\sigma)\eta(6\sigma)^{2}}{\eta(2\sigma)^{2}\eta(3\sigma)},
  \label{eq:N4-triality-theta-closed}
  \eea
where we introduced $\sigma = \frac{3\tau}{2}$. Thus, the triality defect index is a weight-zero eta quotient, thus is a modular unit for $\Gamma_0(6)$.

This eta quotient yields a first order modular differential equation. By defining
$D_{Q} = Q\frac{d}{dQ} = \frac{1}{2\pi i}\frac{d}{d\sigma}$ and using \eqref{eq:eta-derivative}, we obtain
  \bea
  \left[ D_{Q} - \frac{1}{24} \left( E_{2}(\sigma)-4E_{2}(2\sigma)-3E_{2}(3\sigma)+12E_{2}(6\sigma)\right)\right]
  \hat\chi_{2,{\rm tr}}^{(1)}(\tau,1) =0.
  \label{eq:N4-triality-first-order-MLDE}
  \eea
The coefficient of the differential equation is indeed a weight-$2$ modular form for $\Gamma_{0}(6)$. In terms of the original modular parameter $\tau$, one may equivalently write
  \bea
  \left[ D_{q} - \frac{1}{16} \left(E_{2}\left(\frac{3\tau}{2}\right)-4E_{2}(3\tau)-3E_{2}\left(\frac{9\tau}{2}\right)+12E_{2}(9\tau) \right) \right] \hat\chi_{2,{\rm tr}}^{(1)}(\tau,1)  = 0,
  \label{eq:N4-triality-first-order-MLDE-tau}
  \eea
where the coefficient is a weight-$2$ modular form for $\Gamma^0(2)\cap\Gamma_0(9)$.

As for the duality case, one can obtain the second order MLDE from the null vector relation \eqref{eq:nullvectorVA1} and the twined Zhu recursion (see appendix~\ref{app:SYMtriality})
  \bea
  \left[D_q^{(2)}+A^{\rm tr}_1D_q+B^{\rm tr}_1\right] \hat\chi_{2,{\rm tr}}^{(1)}(\tau,1)=0.
  \label{eq:N4-triality-zeta1-second-order}
  \eea
The coefficients are
  \bea
  A^{\rm tr}_1
  &=& - \mathbb E_2\left[\begin{smallmatrix}-1\\+1\end{smallmatrix}\right] - \mathbb E_2\left[\begin{smallmatrix}-1\\\xi\end{smallmatrix}\right], \nonumber\\
  B^{\rm tr}_1
  &=& 9 \left( \mathbb E_4\left[\begin{smallmatrix}-1\\+1\end{smallmatrix}\right] + \mathbb E_4\left[\begin{smallmatrix}-1\\\xi\end{smallmatrix}\right] - \mathbb E_4 - \mathbb E_4\left[\begin{smallmatrix}+1\\\xi\end{smallmatrix}\right] \right)
  + 4\left( \mathbb E_3\left[\begin{smallmatrix}1\\\xi\end{smallmatrix}\right] - \mathbb E_3\left[\begin{smallmatrix}-1\\\xi\end{smallmatrix}\right]\right) R_1(\tau).
  \label{eq:N4-triality-zeta1-second-order-coefficients}
  \eea
In contrast to the duality case, the odd-weight Eisenstein series and the nonzero current one-point function contribute to the second order MLDE. The latter $R_1$ is defined by 
  \bea
  R_1(\tau)
  &=&\left.\frac12a\frac{\partial}{\partial a} \log\chi_{2,{\rm tr}}^{(1)}(q,a)\right|_{a=1}.
  \label{eq:N4-triality-current-ratio}
  \eea
A modular expression for $R_1$ is given in \eqref{eq:app-triality-R1-lambert}. By defining $B^{\rm tr}_1=B^{\rm tr}_{1,\mathrm{even}} + 4(\mathbb E_3\left[\begin{smallmatrix}1\\\xi\end{smallmatrix}\right]-\mathbb E_3\left[\begin{smallmatrix}-1\\\xi\end{smallmatrix}\right])R_1$, the coefficients are, in terms of $t=\tau/2$,
  \bea
  A^{\rm tr}_1
  &=&\frac{E_2(t)-2E_2(2t)+3E_2(3t)-6E_2(6t)}{48}, \nonumber\\
  B^{\rm tr}_{1,\mathrm{even}}
  &=&\frac{E_4(t)-16E_4(2t)+3E_4(3t)-48E_4(6t)}{1280}.
  \label{eq:N4-triality-zeta1-second-order-standard}
  \eea
In terms of the modular variable $t$, the coefficients of this second order MLDE belong to $M_2(\Gamma_0(6))$ and $M_4(\Gamma_0(18))$, respectively. The even-weight parts in \eqref{eq:N4-triality-zeta1-second-order-standard} are modular on $\Gamma_0(6)$ in $t$. For the remaining contribution, \eqref{eq:app-triality-R1-lambert} and \eqref{eq:app-triality-E3-Lambert} express $R_1$ and the weight-$3$ Eisenstein series in terms of modular forms of weight-$1$ and -$3$ with the same multiplier, thus their product is a weight-four modular form on $\Gamma_0(18)$. 

Let us see that this is indeed factorized into the first order MLDE \eqref{eq:N4-triality-first-order-MLDE}.
By writing $f^{\rm tr}_1=D_q\log\hat\chi_{2,{\rm tr}}^{(1)}(\tau,1)$ for the coefficient in the first order MLDE, the weight-$4$ identity
  \bea
  B^{\rm tr}_1
  &=&-\mathcal D_2f^{\rm tr}_1-(f^{\rm tr}_1)^2-A^{\rm tr}_1f^{\rm tr}_1
  \label{eq:N4-triality-zeta1-factorization-identity}
  \eea
implies
  \bea
  D_q^{(2)}+A^{\rm tr}_1D_q+B^{\rm tr}_1
  &=&\left(\mathcal D_2+A^{\rm tr}_1+f^{\rm tr}_1\right) \left(D_q-f^{\rm tr}_1\right).
  \label{eq:N4-triality-zeta1-factorization}
  \eea
The odd-weight contribution is essential for this factorization.

\paragraph{$\mathcal N=2$ defect ($\zeta=0$).}
From \eqref{eq:N4trialityzeta0}, the normalized character becomes
  \bea
  \hat\chi_{2,{\rm tr}}^{(0)}(\tau,1) = \frac{\eta(3\tau/2)^2\eta(6\tau)^2} {\eta(3\tau)\eta(\tau)^3}
  = \frac{\eta(3t)^2\eta(12t)^2}{\eta(6t)\eta(2t)^3}.
  \label{eq:N4-triality-zeta0-eta}
  \eea
which is a modular unit for $\Gamma_0(12)$ in terms of the variable $t=\tau/2$.
Its logarithmic derivative gives the first order MLDE
  \bea
  \left[ D_q-\frac{1}{8}\left( E_2\left(\frac{3\tau}{2}\right)-E_2(3\tau) -E_2(\tau)+4E_2(6\tau) \right)\right] \hat\chi_{2,{\rm tr}}^{(0)}(\tau,1)  = 0.
  \label{eq:N4-triality-zeta0-MLDE}
  \eea
By writing in terms of $\tau$, the modular subgroup is $\Gamma^0(2)\cap\Gamma_0(6)$.

In this case, the null relation gives
  \bea
  \left[D_q^{(2)}+A^{\rm tr}_0D_q+B^{\rm tr}_0\right] \hat\chi_{2,{\rm tr}}^{(0)}(\tau,1)=0,
  \label{eq:N4-triality-zeta0-second-order}
  \eea
where
  \bea
  A^{\rm tr}_0
  &=& - \mathbb E_2\left[\begin{smallmatrix}-1\\\omega\end{smallmatrix}\right] - \mathbb E_2\left[\begin{smallmatrix}-1\\\omega^{-1}\end{smallmatrix}\right], \nonumber\\
  B^{\rm tr}_0
  &=& 9 \left( \mathbb E_4\left[\begin{smallmatrix}-1\\\omega\end{smallmatrix}\right] + \mathbb E_4\left[\begin{smallmatrix}-1\\\omega^{-1}\end{smallmatrix}\right] - 2 \mathbb E_4\left[\begin{smallmatrix}+1\\+1\end{smallmatrix}\right] \right).
  \label{eq:N4-triality-zeta0-second-order-twisted}
  \eea
See appendix~\ref{app:SYMtriality} for the derivation. Equivalently, in terms of $t=\tau/2$,
  \bea
  A^{\rm tr}_0
  &=& \frac{E_2(t)-4E_2(2t)-3E_2(3t) + 4E_2(4t)+12E_2(6t)-12E_2(12t)}{24}, \nonumber\\
  B^{\rm tr}_0
  &=& \frac{E_4(t)-26E_4(2t)-3E_4(3t) + 16E_4(4t)+30E_4(6t)-48E_4(12t)}{640}.
  \label{eq:N4-triality-zeta0-second-order-standard}
  \eea
In the variable $t$, these coefficients lie in $M_2(\Gamma_0(12))$ and $M_4(\Gamma_0(12))$, respectively. In particular, the inhomogeneous modular-transformation terms in the displayed combination of $E_2$ functions cancel. As in the $\zeta=1$ case, the second order MLDE factorizes into the first order one \eqref{eq:N4-triality-zeta0-MLDE}.

Together with the duality defect result, this example shows that the finite order outer automorphisms associated with the $S$ and $ST$ transformations lead to exceptionally simple twined characters. They are all modular units for suitable modular groups and obey first order modular differential equations. The modular properties of the four twined characters are summarized in table~\ref{tab:N4-SU2-modular-summary}. In each case the weight-four null relation gives a second order MLDE, whereas the exact eta quotient character obeys a first order MLDE. The listed subgroups refer to the modular forms appearing as coefficients of MLDEs.
\begin{table}[t]
\centering
\small
\setlength{\tabcolsep}{4pt}
\begin{tabular}{|l|c|c|c|}
\hline
Defect insertion & MLDE order & Second-order subgroup & First-order subgroup \\
\hline
Duality, $\zeta=1$ & $2\to1$ & $\Gamma_0(2)$ & $\Gamma_0(8)$ \\
Duality, $\zeta=0$ & $2\to1$ & $\Gamma_0(4)$ & $\Gamma_0(4)$ \\
Triality, $\zeta=1$ & $2\to1$ & $\Gamma^0(2)\cap\Gamma_0(9)$ & $\Gamma^0(2)\cap\Gamma_0(9)$  \\
Triality, $\zeta=0$ & $2\to1$ & $\Gamma^0(2)\cap\Gamma_0(6)$ & $\Gamma^0(2)\cap\Gamma_0(6)$  \\
\hline
\end{tabular}
\caption{Modular properties of the normalized twined characters of the small $\mathcal N=4$ VOA associated with $\mathcal N=4$ $SU(2)$ SYM. All subgroups are expressed in the original torus modulus $\tau$, where $q=e^{2\pi i\tau}$. The entry $2\to1$ denotes a second-order MLDE from the null relation factorizes into a first-order MLDE. The groups characterize modular forms occurring as MLDE coefficients, rather than necessarily the full invariance groups of the characters.}
\label{tab:N4-SU2-modular-summary}
\end{table}

\subsection{$SU(3)$ SYM}
\label{subsec:N4-SU3}
In this section we consider the case associated with $\mathcal N=4$ $SU(3)$ SYM theory. The integral \eqref{eq:general-rank-CT} can be evaluated recursively, and we obtain the following closed forms with the flavor fugacity turned on (the derivation is given in appendix~\ref{app:BRST})
  \bea
  \chi_{3,{\rm d}}^{(\zeta)}(q,a)
  &=&
  \frac{\theta(-1;q^2)}{2\theta(q;q^4)\theta(qA;q^4)\theta(q^2A;q^4) \theta(A^2;q^2)\theta(qA^2;q^4) \theta(A^3;q^4)\theta(qA^3;q^4)},
  \label{eq:N4-SU3-flavored-d}\\
  \chi_{3,{\rm tr}}^{(\zeta)}(q,a)
  &=&
  \frac{\theta(-1;q^3)}{2\theta(q;q^6)\theta(q^2;q^6)\theta(A^2;q^2)\theta(A^3;q^3)\theta(qA^3;q^6)\theta(q^2A^3;q^6)},
  \label{eq:N4-SU3-flavored-tr}
  \eea
where $A=ai^\zeta \sqrt{q}$ and $A=ae^{\pi i\zeta/3}\sqrt{q}$ for duality and triality defects, respectively. 

By setting the flavor fugacity to one, we obtain
  \bea
  \chi_{3,{\rm d}}^{(1)}(q,1)
  &=& \frac{\theta(q;q^{16})\theta(q^{3};q^{16})^3\theta(q^{5};q^{16})^3\theta(q^{7};q^{16})}{\theta(q^{2};q^{16})^2\theta(q^{4};q^{16})^2\theta(q^{6};q^{16})^4}, \nonumber\\
  \chi_{3,{\rm d}}^{(0)}(q,1)
  &=& \frac{1}{\theta(t^{2};t^{8})^3\theta(t^{3};t^{8})^4\theta(t^{4};t^{8})^2}, \nonumber\\
  \chi_{3,{\rm tr}}^{(1)}(q,1)
  &=&\frac{\theta(t^{3};t^{12})^2\theta(t^{5};t^{12})^2}{\theta(t^{4};t^{12})\theta(t^{6};t^{12})\theta(t^{6};t^{24})^2\theta(t^{10};t^{24})^2}, \nonumber\\
  \chi_{3,{\rm tr}}^{(0)}(q,1)
  &=& \frac{1}{\theta(t^{2};t^{12})^3\theta(t^{3};t^{12})^2\theta(t^{4};t^{12})\theta(t^{5};t^{12})^2\theta(t^{6};t^{12})^2}.
  \label{eq:N4-SU3-conjectural-products}
  \eea
where in the last three cases, we introduced $t=\sqrt{q}$. These products follow from the theta function identities $(x;q)_\infty=\prod_{r=0}^{M-1}(xq^r;q^M)_\infty$. The expansions of the unnormalized characters begin as
  \bea
  \chi_{3,{\rm d}}^{(1)}(q,1)&=&1-q+2q^2-5q^3+8q^4-14q^5+24q^6-37q^7+59q^8+\cdots,\nonumber\\
  \chi_{3,{\rm d}}^{(0)}(q,1)&=&1+3q+4q^{3/2}+10q^2+16q^{5/2}+35q^3+52q^{7/2}+104q^4+\cdots,\nonumber\\
  \chi_{3,{\rm tr}}^{(1)}(q,1)&=&1-2q^{3/2}+q^2-2q^{5/2}+5q^3-4q^{7/2}+6q^4-12q^{9/2}+\cdots,\nonumber\\
  \chi_{3,{\rm tr}}^{(0)}(q,1)&=&1+3q+2q^{3/2}+7q^2+8q^{5/2}+20q^3+22q^{7/2}+48q^4+\cdots.
  \label{eq:N4-SU3-expansion}
  \eea

Let us consider the modular properties of the normalized characters $\hat\chi_{3,k}^{(\zeta)}(\tau,1)=q\chi_{3,k}^{(\zeta)}(q,1)$. We introduce the generalizations of the eta function as follows:
  \bea
  \mathcal E_{M,r}(\sigma)
  &=& x^{\frac M2 B_2(r/M)}\theta(x^r;x^M),
  \label{eq:N4-SU3-generalized-eta}
  \eea
where $x=e^{2\pi i \sigma}$ and $B_2(v) = v^2-v+\frac16$. Indeed, these are specializations of Siegel functions. It follows from the modular transformation law of Siegel functions that, for $\gamma_0=\left(\begin{smallmatrix}a&b\\c&d\end{smallmatrix}\right) \in \Gamma_0(M)$ the generalized eta function transforms\footnote{$\mathcal E_{M,r}(\sigma)=-g_{(r/M,0)}(M\sigma)$ for $0<r<M$, where $g_{(a_1,a_2)}(\sigma)$ is a Siegel function. Under $\gamma\in SL(2,\mathbb Z)$, the Siegel function $g_{\boldsymbol u}$ transforms into $g_{\boldsymbol u\gamma}$ up to a root of unity, where $\boldsymbol u$ is regarded as a row vector. For $\gamma_0=\left(\begin{smallmatrix}a&b\\c&d\end{smallmatrix}\right) \in\Gamma_0(M)$, we have $M\gamma_0\sigma=\gamma_M(M\sigma)$ with $\gamma_M=\left(\begin{smallmatrix}a&Mb\\c/M&d\end{smallmatrix}\right) \in SL(2,\mathbb Z)$. Since $(r/M,0)\gamma_M=(ar/M,rb)$ and integer shifts of the Siegel characteristic only change a root-of-unity factor, the stated transformation law follows \cite{Yang:2004generalizedeta}.} as $\mathcal E_{M,r}(\gamma_0\sigma)=\nu_{M,r}(\gamma_0)\mathcal E_{M,ar}(\sigma)$, with a finite-order multiplier $\nu_{M,r}(\gamma_0)$. Here the index $ar$ is understood modulo $M$, with $\mathcal E_{M,r}=\mathcal E_{M,M-r}$. The normalized characters $\hat\chi_{3,k}^{(\zeta)}(\tau,1)$ are obtained simply by replacing each $\theta(x^r;x^M)$ (with $x=q$ or $t$) in \eqref{eq:N4-SU3-conjectural-products} with the corresponding generalized eta function $\mathcal E_{M,r}$, since the Bernoulli-polynomial prefactors combine to give $q$. The generalized eta functions are holomorphic and nowhere vanishing in the upper half-plane and are meromorphic at the cusps in the sense of finite-order multipliers. Therefore, each normalized character is a modular unit on a congruence subgroup.

Let $\gamma \in SL(2,\mathbb Z)$, the convenient subgroups in the original variable $\tau$ are
  \bea
  G_{{\rm d},1}
  &=&\{\gamma: c\equiv0\ ({\rm mod}\ 16),\quad a\equiv\pm1\ ({\rm mod}\ 8)\},\nonumber\\
  G_{{\rm d},0}
  &=&\{\gamma: b\equiv0\ ({\rm mod}\ 2),\quad c\equiv0\ ({\rm mod}\ 4),\quad a\equiv\pm1\ ({\rm mod}\ 8)\},\nonumber\\
  G_{{\rm tr},1}
  &=&\{\gamma: b\equiv0\ ({\rm mod}\ 2),\quad c\equiv0\ ({\rm mod}\ 12),\quad a\equiv\pm1\ ({\rm mod}\ 12)\},\nonumber\\
  G_{{\rm tr},0}
  &=&\{\gamma: b\equiv0\ ({\rm mod}\ 2),\quad c\equiv0\ ({\rm mod}\ 6),\quad a\equiv\pm1\ ({\rm mod}\ 12)\}.
  \label{eq:N4-SU3-modular-groups}
  \eea
For products in $\sqrt{q}=e^{2\pi i(\tau/2)}$, the conditions $b\equiv0\pmod2$ and those on $c$ arise by conjugating the modular action back to $\tau$. These groups establish modularity but are not claimed to be the maximal groups of the four functions.

The logarithmic derivatives are holomorphic weight-two modular forms on the respective groups, $f_{k,\zeta}=D_q\log\hat\chi_{3,k}^{(\zeta)}(\tau,1)\in M_2(G_{k,\zeta})$. Thus each closed form satisfies a first order MLDE,
  \bea
  \left[D_q-f_{k,\zeta}(\tau)\right] \hat\chi_{3,k}^{(\zeta)}(\tau,1)&=&0.
  \label{eq:N4-SU3-first-order-MLDE}
  \eea
Unlike the $SU(2)$ examples, we have not derived a higher order MLDE from the null vector relation. The derivation of such MLDEs and their factorization, remain open problems. 

\subsection{$SU(4)$ SYM}
\label{subsec:N4-SU4}
We finally consider the duality and triality defect insertions in $\mathcal N=4$ $SU(4)$ SYM. We evaluate the general-rank BRST representation \eqref{eq:general-rank-CT} at $N=4$ in appendix~\ref{app:BRST}. Since $c_{2d}=-45$, let $\hat\chi_{4,k}^{(\zeta)}(\tau,1)=q^{15/8}\chi_{4,k}^{(\zeta)}(q,1)$. By defining the theta functions
  \bea
  H_3=\theta_3(2\tau)^2,\qquad
  H_2=\theta_2(2\tau)^2,\qquad
  H_4=\theta_4(2\tau)^2,
  \eea
we obtain
  \bea
  \hat\chi_{4,{\rm d}}^{(0)}(\tau,1)
  &=& \frac{\theta_4(4\tau)}{8\eta(\tau)^3\theta_4(\tau)\theta_4(2\tau)}\left[ \frac{H_3+3H_2}{3}D_q\log\!\left(H_3(H_3+3H_2)^2\right) -\frac{H_2(4H_3+H_2)}4 \right],\nonumber\\
  \hat\chi_{4,{\rm d}}^{(1)}(\tau,1)
  &=& - \frac{D_q H_4+H_4(H_3-H_4)/2}{8\eta(\tau)^3\theta_3(2\tau)},
  \label{eq:N4-SU4-duality}
  \eea
for the duality defect. On the other hand, for the triality defect the closed forms are eta quotients:
  \bea
  \hat\chi_{4,{\rm tr}}^{(0)}(\tau,1)
  &=& \frac{\eta(6\tau)^{11}}{\eta(\tau)^3\eta(3\tau/2)^2\eta(2\tau)^3\eta(3\tau)^3},\nonumber\\
  \hat\chi_{4,{\rm tr}}^{(1)}(\tau,1)
  &=& \frac{\eta(3\tau/2)^2\eta(18\tau)^4}{\eta(3\tau)^4\eta(9\tau)^2}.
  \label{eq:N4-SU4-triality}
  \eea
The triality eta quotients are modular units on suitable congruence subgroups and hence satisfy first-order MLDEs. Each duality character in \eqref{eq:N4-SU4-duality} is a sum of a weight-zero modular function and a weight-one quasimodular form of depth one. The latter obstructs scalar modularity, so neither duality character is a modular unit. The modular transforms of each duality character span a three-dimensional space on $\Gamma(4)$ for $\zeta=0$ and on $\Gamma_0(8)$ for $\zeta=1$ (see \cite{PanYang:2024} for the relation between modular orbits and MLDEs for ordinary characters). We find that these two duality characters satisfy the third-order MLDEs
  \bea
  \left[D_q^{(3)}+\Phi_{2,\zeta}D_q^{(2)}+\Phi_{4,\zeta}D_q+\Phi_{6,\zeta}\right] \hat\chi_{4,{\rm d}}^{(\zeta)}(\tau,1)=0,
  \eea
where $\Phi_{j,0}\in M_j(\Gamma(4))$ and $\Phi_{j,1}\in M_j(\Gamma_0(8))$ are given by
  \bea
  8\Phi_{2,0}
  &=& -13H_3^2+2H_3H_2,\nn \\
  576\Phi_{4,0}
  &=& 55H_3^4-444H_3^3H_2-640H_3^2H_2^2-192H_3H_2^3-32H_2^4, \nn \\
  512\Phi_{6,0}
  &=& 15H_3^2(H_3+2H_2)(3H_3^3+16H_3^2H_2-16H_2^3),\nn \\
  8\Phi_{2,1}
  &=& -12H_3^2-4H_3H_4-H_4^2, \nn \\
  576\Phi_{4,1}
  &=& 64H_3^4+192H_3^3H_4+416H_3^2H_4^2-24H_3H_4^3-137H_4^4,\nn \\
  512\Phi_{6,1}
  &=&-H_4^2(32H_3^4+32H_3^3H_4-124H_3^2H_4^2-60H_3H_4^3+15H_4^4).
  \eea
These equations can be verified directly by substituting \eqref{eq:N4-SU4-duality}. We obtained these MLDEs without using any null vector relations in the VOA.
 
The expansions of the unnormalized characters begin as
  \bea
  \chi_{4,{\rm d}}^{(0)}(q,1)&=&1+3q+4q^{3/2}+15q^2+18q^{5/2}+58q^3+78q^{7/2}+201q^4+\cdots,\nonumber\\
  \chi_{4,{\rm d}}^{(1)}(q,1)&=&1-q+3q^2-6q^3+13q^4-24q^5+45q^6-79q^7+\cdots, \nonumber\\
  \chi_{4,{\rm tr}}^{(0)}(q,1)&=&1+3q+2q^{3/2}+12q^2+6q^{5/2}+39q^3+24q^{7/2}+\cdots,\nonumber\\
  \chi_{4,{\rm tr}}^{(1)}(q,1)&=&1-2q^{3/2}+3q^3-6q^{9/2}+11q^6-18q^{15/2}+\cdots.
  \label{eq:N4-SU4-expansion}
  \eea

\begin{table}[t]
\centering
\begin{tabular}{|c|c|cc|cc|}
\hline
 & Untwined & \multicolumn{2}{c|}{Duality} & \multicolumn{2}{c|}{Triality} \\
Gauge group & & $\zeta=1$ & $\zeta=0$ & $\zeta=1$ & $\zeta=0$ \\
\hline
$SU(2)$ & No & Yes & Yes & Yes & Yes \\
$SU(3)$ & No & Yes & Yes & Yes & Yes \\
$SU(4)$ & No & No & No & Yes & Yes \\
\hline
\end{tabular}
\caption{Modular-unit properties of the normalized untwined and twined characters
associated with $\mathcal N=4$ $SU(N)$ SYM theory.}
\label{tab:N4-modular-units}
\end{table}

The modular-unit properties of the untwined and twined characters for $SU(2)$, $SU(3)$ and $SU(4)$ are summarized in table~\ref{tab:N4-modular-units}. In section~\ref{subsec:3dN=4}, we provide a complementary perspective on these results through the high-temperature asymptotics and their relation to the three-dimensional reduction.

Let us compare the results in table~\ref{tab:N4-modular-units} with conjecture 3, \eqref{eq:conj-CB-modular-unit}. The Coulomb branch of $SU(N)$ SYM is parametrized by $u_p=\Tr\varphi^p$ with $p=2,\ldots,N$, where $\varphi$ is the complex scalar of the $\mathcal N=2$ vector multiplet. In the convention in which S-duality leaves the scalars invariant, the compensating $U(1)_r$ rotation acts as $\varphi\mapsto\omega\varphi$. Since the additional flavor rotation acts trivially on $\varphi$, the phases of $u_p$ are $\omega^p$ independently of $\zeta$. For $SU(2)$ and $SU(3)$, none of the generators is invariant under either the duality ($k=4$) or triality ($k=6$) action, so $r_{\mathcal G}=0$. For $SU(4)$, the duality action leaves $u_4$ invariant and hence $r_{\mathcal G}=1$, whereas the triality action gives $r_{\mathcal G}=0$. These dimensions are consistent with the modular-unit properties in table~\ref{tab:N4-modular-units} and support conjecture 3.

\section{Duality defects in $\mathcal N=2$ $D_4$ SCFTs}
\label{N=2}
In this section, we study topological duality defects in two $\mathcal N=2$ SCFTs: $SU(2)$ gauge theory with four fundamental hypermultiplets and $USp(4)$ gauge theory with four fundamental hypermultiplets and one traceless antisymmetric hypermultiplet. These are the rank-one and rank-two $D_4$ SCFTs, realized as the worldvolume theories of one and two D3-branes probing a $7$-brane singularity of type $D_4$ in F-theory \cite{Sen:1996vd,BanksDouglasSeiberg:1996,AharonySonnenscheinYankielowiczTheisen:1996,DouglasLoweSchwarz:1996}, after removing the decoupled free hypermultiplet. 

Both theories possess S-duality. For the rank-one theory, this was established in \cite{Seiberg:1994aj}. For the general $USp(2n)$ theory with this matter content, S-duality was proposed and tested through a semiclassical analysis of the BPS spectrum \cite{LeeYi:1997}. When the flavor labeling is fixed the duality group is $\Gamma(2)$. The quotient $SL(2,\mathbb Z)/\Gamma(2)\simeq S_3$ acts by triality on the flavor algebra $\mathfrak{so}(8)$. In contrast to the $\mathcal N=4$ SYM case, the electric one-form symmetry is trivial due to the presence of fundamental hypermultiplets. Thus, no additional gauging operation is required to construct the duality defects, and the S-duality transformations at the self-dual points give rise to invertible topological defects.

In both theories, S-duality acts on the gauge coupling in the same way as in $\mathcal{N}=4$ SYM
  \bea
  \tau_{\rm YM}  \rightarrow \frac{a \tau_{\rm YM} + b}{c \tau_{\rm YM} + d}, ~~~~
  \left( \begin{matrix} a & b \\ c & d \end{matrix} \right) \in SL(2, \mathbb{Z}).
  \eea
As in $\mathcal N=4$ SYM, we adopt the convention in which the duality transformation leaves the scalars invariant and acts on the supercharges as in \eqref{eq:N4-SYM-supercharge} with $I=1,2$\footnote{This is a convention. Indeed one would consider the other convention that leaves the supercharges invariant and the scalar component of $\mathcal{N}=2$ vector multiplet changes $\phi \rightarrow e^{i \theta} \phi$. These are related by an additional $U(1)_r$ discrete action.}. At $\tau_{\rm YM}=i$ and $\tau_{\rm YM}=e^{2\pi i /3}$, the $S$ and $ST$ transformations are symmetries. However, as we saw above, the transformation gives a phase $\mathcal{Q}^I \rightarrow \omega^{-\frac{1}{2}} \mathcal{Q}^I$, where $\omega = e^{\frac{2 \pi i}{k}}$ with $k=4$ for $S$ and $k=6$ for $ST$. For the purpose of computing the superconformal index, we combine the discrete $U(1)_r$ action $\mathfrak{r}_*$ by $\omega^r$ so that both supercharges remain invariant. 

In the following, we study the induced actions on the associated VOAs and compute the corresponding twined characters.

\subsection{Rank-one $D_4$ theory}
\label{Nf4}
The VOA associated with the $SU(2)$ $N_f = 4$ is the affine $\widehat{\mathfrak{so}}(8)$ Kac-Moody VOA $L_{-2}(D_4)$ \cite{Beem:2013sza,Arakawa:2018classS}, where the subscript $-2$ denotes the level $k=-2$ of the affine current with $h^\vee=6$, and $c_{2d}=k\dim D_4/(k+h^\vee)=-14$. We will denote the irreducible module whose weight is given by $\omega_*$ of level $-2$ affine Kac-Moody algebra of Dynkin type $X$ as $L_{-2}(X, \omega_*)$. In this notation, the vacuum module is abbreviated as  $L_{-2}(X,0) = L_{-2}(X)$.

The currents arise from the four-dimensional flavor moment-map operators. Let $Q_a^A$ denote the hypermultiplet scalars, where $a=1,2$ is an $SU(2)$ gauge index and $A=1,\ldots,8$ is an $SO(8)$ flavor index. The gauge-invariant bilinears $\mu^{AB} = \epsilon^{ab} Q_a^A Q_b^B$ transform in the adjoint representation $\mathbf{28} = \wedge^2 \mathbf{8}_v$ of $SO(8)$. Their quantum numbers are $(E,R,r)=(2,1,0)$. These operators give the weight-$1$ currents $J^{AB}(z)$ generating $L_{-2}(D_4)$.

The outer automorphism group of $\mathfrak{so}(8)$ is $S_3$, acting by permutations of the three outer nodes of the Dynkin diagram, which correspond to the vector and the two spinor representations $\mathbf{8}_v$, $\mathbf{8}_s$ and $\mathbf{8}_c$. In the standard labeling, with the central node numbered $2$, we choose $\sigma=(34)$ and $\theta=(134)$, corresponding to the order-two and order-three diagram automorphisms, respectively. They obey $\sigma^2=\theta^3=1$ and $\sigma\theta\sigma=\theta^{-1}$.

As in the $\mathcal N=4$ case, the action of the S-duality combined with the $U(1)_r$ transformation is quite non-trivial. However once this is lifted to the VOA $L_{-2}(D_4)$ it is simply the action of $\sigma$ or $\theta$ \cite{BeemPeelaersRastelliVanRees:2014}. The $U(1)_r$ part does not contribute because the moment-map operators have $r=0$ and thus $\mathfrak{r}_*$ acts trivially on the VOA generators. Therefore as the S-duality defect indices we consider the twined characters as follows:
  \bea
  \chi_{1,g}(q)
  = {\rm Tr}_{V}(gq^{L_0}),~~~~~
  \hat\chi_{1,g}(\tau)
  = {\rm Tr}_{V}\left(gq^{L_0-\frac{c_{2d}}{24}}\right)=q^{\frac{7}{12}}\chi_{1,g}(q),\label{eq:Nf4-twined-characters}
\eea
where $q=e^{2\pi i\tau}$ and $g=\sigma,\theta$ (with $g=\mathrm{id}$ for the untwined character). The trace is an ordinary trace, since this affine VOA is bosonic.

\subsubsection{Branching formulas and twined characters}
\label{subsubsec:Nf4-branching}
The induced diagram automorphisms can be treated directly at the level of the simple affine VOA. At level $-2$, there are conformal embeddings \cite{adamovic2011}
  \bea
  L_{-2}(G_2)\subset L_{-2}(B_3)\subset L_{-2}(D_4).
  \label{eq:Nf4-conformal-embeddings}
  \eea
Under these conformal embeddings, the Sugawara stress tensors coincide, and the central charge is $c_{2d}=-14$. Thus, their module characters use the same conformal grading. The fixed Lie algebras of $\sigma$ and $\theta$ are $B_3$ and $G_2$, respectively. The decompositions of the affine currents are
  \bea
  \mathbf{28}\big|_\sigma&=&\mathbf{21}_{+}\oplus\mathbf{7}_{-},
  \label{eq:Nf4-sigma-adjoint}\\
  \mathbf{28}\big|_\theta&=&\mathbf{14}_{1}\oplus\mathbf{7}_{\xi}
  \oplus\mathbf{7}_{\xi^2},\qquad \xi=e^{2\pi i/3}.
  \label{eq:Nf4-theta-adjoint}
  \eea
The subscripts denote the eigenvalues of the corresponding automorphism actions.

For the order-two automorphism $\sigma$, one has the decomposition of the $D_4$ vacuum module into the direct sum of the $B_3$ modules \cite{adamovic2011}
  \bea
  L_{-2}(D_4)=L_{-2}(B_3,0)_{+}
    \oplus L_{-2}(B_3,\omega_1)_{-}.
  \label{eq:Nf4-B3-branching}
  \eea
The second summand is generated by the weight-one currents in the vector representation of $B_3$, which is odd under $\sigma$. Since $\sigma$ commutes with all $B_3$ current modes, all descendants inherit the eigenvalue $-1$ of the highest weight state.

For the order-three automorphism $\theta$, the corresponding branching
rule is \cite{adamovic2011}
  \bea
  L_{-2}(D_4) = L_{-2}(G_2,0)_{1} \oplus L_{-2}(G_2,\omega_2)_{1} \oplus L_{-2}(G_2,\omega_1)_{\xi} \oplus L_{-2}(G_2,\omega_1)_{\xi^2},
  \label{eq:Nf4-G2-branching}
  \eea
where $\omega_1$ and $\omega_2$ of $G_2$ label the seven-dimensional and adjoint representations, respectively. The two copies of the $\omega_1$ module are generated by the two $\theta$-non-invariant sets of weight-one currents. The additional $\omega_2$ module is generated by an affine highest-weight state at conformal weight two, invariant under $\theta$ \cite{adamovic2011}.

Let $\hat\chi_\lambda^X(\tau,\boldsymbol a)$ denote the normalized character of $L_{-2}(X,\lambda)$, with $\boldsymbol a$ in the Cartan torus of the invariant Lie algebra. By taking the twined traces in \eqref{eq:Nf4-B3-branching} and \eqref{eq:Nf4-G2-branching}, and using $\xi+\xi^2=-1$, we obtain
  \bea
  \hat\chi_{1,\sigma}(\tau,\boldsymbol a)
  &=&\hat\chi_0^{B_3}(\tau,\boldsymbol a)-\hat\chi_{\omega_1}^{B_3}(\tau,\boldsymbol a),
  \label{eq:Nf41} \\
  \hat\chi_{1,\theta}(\tau,\boldsymbol a)
  &=&\hat\chi_0^{G_2}(\tau,\boldsymbol a) -\hat\chi_{\omega_1}^{G_2}(\tau,\boldsymbol a)+\hat\chi_{\omega_2}^{G_2}(\tau,\boldsymbol a).
  \label{eq:Nf42}
  \eea
In the unflavored limit, these combinations can be evaluated directly by using the character formulas of \cite{AdamovicDaiSun:2026}. The normalized untwined vacuum character of $L_{-2}(D_4)$ is given by \cite{ArakawaKawasetsu:2018}
  \bea
  \hat\chi_{1,\mathrm{id}}(\tau)&=&\frac{D_q E_4(\tau)}{240\eta(\tau)^{10}}.
  \label{rank1D4chi}
  \eea
Let us also introduce
  \bea
  T_1(\tau)=\left(\frac{\eta(2\tau)}{\eta(\tau)}\right)^{14}, \qquad
  T_2(\tau)=\left(\frac{\eta(3\tau)}{\eta(\tau)}\right)^7 .
  \eea
In our normalization, the $B_3$ characters are
  \bea
  \hat\chi_0^{B_3}=\frac{\hat\chi_{1,\mathrm{id}}+T_1}{2},\qquad
  \hat\chi_{\omega_1}^{B_3}=\frac{\hat\chi_{1,\mathrm{id}}-T_1}{2},
  \eea
while the $G_2$ characters are
  \bea
  \hat\chi_0^{G_2}=\frac{\hat\chi_{1,\mathrm{id}}+3T_1+2T_2}{6},\qquad
  \hat\chi_{\omega_1}^{G_2}=\frac{\hat\chi_{1,\mathrm{id}}-T_2}{3},\qquad
  \hat\chi_{\omega_2}^{G_2}=\frac{\hat\chi_{1,\mathrm{id}}-3T_1+2T_2}{6}.
  \eea
By substituting into \eqref{eq:Nf41} and \eqref{eq:Nf42}, we obtain
  \bea
  \hat\chi_{1,\sigma}(\tau)=T_1(\tau),\qquad
  \hat\chi_{1,\theta}(\tau)=T_2(\tau).
  \label{chisigmatheta}
  \eea

\subsubsection{Modular properties}
It is obvious that both twined characters in the eta quotient form are modular unit, up to finite-order multipliers, on $\Gamma_0(2)$ and $\Gamma_0(3)$, respectively. The twining simplified the modular structure: the ordinary character \eqref{rank1D4chi} is not a modular unit. It is straightforward to see that they satisfy the first order MLDE:
  \bea
  (D_q-f_\sigma)\hat\chi_{1,\sigma}
  = 0,~~~~~
  (D_q-f_\theta)\hat\chi_{1,\theta}
  = 0,
  \eea
where 
  \bea
  f_\sigma(\tau)
   = \frac{7}{12} (2E_2(2\tau)-E_2(\tau)), ~~~
  f_\theta(\tau)
  =\frac7{24}\left(3E_2(3\tau)-E_2(\tau)\right).
  \eea
These are weight-two modular forms for $\Gamma_0(2)$ and $\Gamma_0(3)$. 

We now derive the second-order MLDEs from the null vector relation. A weight-four singlet null state in $L_{-2}(D_4)$ is \cite{DebMeneghelliRastelli:2025,PanWang:2023}
  \bea
  |\mathcal N_4\rangle
  &=& \biggl[ L_{-2}^2-\frac35L_{-4} +\frac25\kappa_{ab}J^a_{-3}J^b_{-1} -\frac3{10}\kappa_{ab}J^a_{-2}J^b_{-2} \biggr]|0\rangle=0,
  \label{eq:Nf4-null-weight4}
  \eea
where the currents obey $[J^a_m,J^b_n]=f^{ab}{}_{c}J^c_{m+n}+km\kappa^{ab}\delta_{m+n,0}$. The null relation is invariant under both diagram automorphisms. Its $g$-twined torus one-point function by using the twined Zhu recursion gives
  \bea
  \left[ D_q^{(2)}-7\mathbb E_4 -6\sum_{a=1}^{28}\mathbb E_4\left[\begin{smallmatrix}1\\\lambda_a\end{smallmatrix}\right] \right]\hat\chi_{1,g}(\tau)=0,
  \label{eq:Nf4-common-second-order}
  \eea
where $\lambda_a$ are the eigenvalues of $g$ on the 28 affine currents. We give the derivation using the twined Zhu recursion in appendix~\ref{app:Nf4-twined-zhu}. By setting all $\lambda_a=1$ one reproduces the MLDE for the ordinary character $g={\rm id}$: $(D_q^{(2)}-\frac{35}{144}E_4(\tau))\hat\chi_{1,\mathrm{id}}=0$.

For the order-two automorphism $\sigma$, by using the multiplicities $(21,7)$ under the eigenvalues $(1,-1)$ in \eqref{eq:Nf4-common-second-order}, we obtain
  \bea
  \left[D_q^{(2)} -\frac{91E_4(\tau)+84E_4(2\tau)}{720}\right]\hat\chi_{1,\sigma}(\tau) = 0.
  \label{eq:Nf4-sigma-second-order}
  \eea
In particular, the coefficients belong to $M_*(\Gamma_0(2))$.

The second order MLDE is consistent with the first order one above.
The coefficient of the first order MLDE $f_\sigma$ is the weight-two modular form. Then by using $D_q f_\sigma-E_2f_\sigma/6+f_\sigma^2=(91E_4+84E_4(2\tau))/720$, the second-order operator factorizes as
  \bea
  \mathcal L_\sigma
  &=& \left(D_q-\frac16E_2(\tau)+f_\sigma\right) \left(D_q-f_\sigma\right).
  \label{eq:Nf4-sigma-factorization}
  \eea
Thus, the eta quotient indeed satisfies \eqref{eq:Nf4-sigma-second-order}. The $q$-expansion of the unnormalized character is
  \bea
  \chi_{1,\sigma}(q)
  &=&\prod_{n\ge1}(1+q^n)^{14}=1+14q+105q^2+574q^3+2576q^4+10052q^5
  +\ldots.~~
  \label{eq:Nf4-sigma-product}
  \eea

For the order-three automorphism $\theta$, by using the eigenvalue multiplicities $(14,7,7)$ in \eqref{eq:Nf4-common-second-order} we obtain
  \bea
  \left[D_q^{(2)} -\frac{49E_4(\tau)+126E_4(3\tau)}{720}\right] \hat\chi_{1,\theta}(\tau)=0.
  \label{eq:Nf4-theta-second-order}
  \eea
Its coefficients belong to $M_*(\Gamma_0(3))$.

To see the factorization of this second order MLDE, let us observe $D_qf_\theta-E_2f_\theta/6+f_\theta^2=(49E_4+126E_4(3\tau))/720$. This implies that the second order operator is written as
  \bea
  \mathcal L_\theta
  &=&
  \left(D_q-\frac16E_2(\tau)+f_\theta\right)\left(D_q-f_\theta\right).
  \label{eq:Nf4-theta-factorization}
  \eea
The $q$-expansion of the unnormalized character is
  \bea
  \chi_{1,\theta}(q)
  &=& \prod_{n\ge1}(1+q^n+q^{2n})^{7} 
  =1+7q+35q^2+133q^3+441q^4+1302q^5
  +\ldots.~~
  \label{eq:Nf4-theta-product}
  \eea

Let us argue conjecture 3 in section \ref{sec:MLDEgeneral} for this theory. The Coulomb branch is parametrized by the dimension-two operator $u_2=\Tr\varphi^2$. The defect action is combined with the $U(1)_r$ rotation, and its phase is $\omega^2$, where $\omega=i$ or $e^{\pi i/3}$ for $\sigma$ or $\theta$, respectively. Thus $r_{\mathcal G}=0$ for both actions, consistently with both twined characters being modular units.

\subsection{Rank-two $D_4$ theory}
\label{subsec:rank2-D4-duality}
We next consider the rank-two $D_4$ SCFT with the $SO(8) \times SU(2)$ flavor symmetry. The associated VOA $\mathcal V_{D_4}^{(2)}$ was constructed in \cite{BeemMeneghelliPeelaersRastelli:2020}. It has $c_{2d}=-41$ and commuting affine subalgebras $\widehat{\mathfrak{so}}(8)_{-4}$ and $\widehat{\mathfrak{su}}(2)_{-5/2}$ whose weight-$1$ currents are $J^A$ and $j^i$ respectively. In addition, the VOA is strongly generated by fields $W_\alpha^A$ of weight $3/2$ in the $(\mathbf{28},\mathbf2)$ representation of $\mathfrak{so}(8)\times \mathfrak{su}(2)$. The OPEs admit the $S_3$ action on the $\mathfrak{so}(8)$ indices of $J^A$ and $W_\alpha^A$, leaving $j^i$ invariant.

We consider another construction of the VOA making use of the class $\mathcal S$ viewpoint \cite{Gaiotto:2009we}, to get the closed form expression of the characters. Indeed, the class $\mathcal S$ theory of type $A_3$ with a sphere with four punctures where three punctures are of type $[2,2]$ and one puncture is of type $[2,1,1]$ produces the rank-two $D_4$ SCFT and a free hypermultiplet \cite{GaiottoRazamat:2012, BeemMeneghelliPeelaersRastelli:2020}. The suitable VOA construction for such class $\mathcal S$ theories by using their TQFT structure \cite{GaddeRastelliRazamatYan:2011} was found in \cite{BeemPeelaersRastelliVanRees:2014} and developed in \cite{Arakawa:2018classS}. 

Let us first consider the class $\mathcal S$ theory of type $A_{2n-1}$ and the associated VOA with $n$ generic, and later specify $n=2$. A regular puncture is labeled by a partition $f$ of $2n$, which specifies an embedding $\rho_f:SU(2)\to SU(2n)$. Under this embedding, the adjoint representation of $SU(2n)$ decomposes as $\bigoplus_j V_j\otimes R_j$, where $V_j$ is the spin-$j$ irreducible representation of $SU(2)$ and $R_j$ is a representation of the puncture flavor symmetry. The maximal puncture with the partition $[1,1,\ldots,1]$ corresponds to the trivial embedding and thus preserves the $SU(2n)$ flavor symmetry. The flavor symmetry of this puncture is broken for the other types of puncture: for example for $n=2$, it is $SU(2)$ for $[2,2]$ and $S[U(1)\times U(2)]$ for $[2,1,1]$. 

For a four-punctured sphere, we rewrite the standard TQFT expression for the vacuum character of the VOA $\mathcal V$ in a form convenient for the insertion of duality defects
  \bea
  \widetilde{\chi}(q;{\bf a})
  &=& \sum_{\Lambda\in P_+}B_\Lambda(q)\prod_{i=1}^4 L_{\Lambda,f_i}(q,{\bf a}_i),
  \label{classSVOAchi}
  \eea
where ${\bf a}_i$ are the flavor fugacities associated with the puncture $f_i$ and $P_+$ denotes the set of dominant integral weights. Explicitly, $B_\Lambda$ and $L_{\Lambda, f}$ are given by 
  \bea
  B_\Lambda(q) = q^{2\langle\Lambda,\rho^\vee\rangle}C_\Lambda(q)^2, ~~~
  L_{\Lambda,f}(q,{\bf a}) = \frac{K_f(q,{\bf a})\chi_\Lambda(q^{-x_f}{\bf a})}{C_\Lambda(q)},
  \label{eq:Nf4-FF-common-L}
  \eea
where $\rho$ and $\rho^\vee$ are the Weyl vector and Weyl covector, respectively, $\alpha^\vee$ denotes the coroot associated with a positive root $\alpha$, $\chi_\Lambda$ denotes the finite-dimensional character with highest weight $\Lambda$ and
  \bea
  K_f(q,{\bf a}) = \operatorname{PE}\left[ \sum_j\frac{q^{j+1}}{1-q}\chi_{R_j}({\bf a})\right], ~~~
  C_\Lambda(q) = \frac{\prod_{\alpha>0}(1-q^{\langle\Lambda+\rho,\alpha^\vee\rangle})}{(q;q)_\infty^{2n-1}}.
  \eea
Also, $x_f$ is the Cartan generator of the embedded $SU(2)$, normalized to have eigenvalues $-j,-j+1,\ldots,j$ in $V_j$. For example, for $[2,1,1]$, $q^{-x_f}{\bf a} = \{ q^{\frac{1}{2}} a_0, q^{-\frac{1}{2}} a_0, a_1, a_2 \}|_{a_0^2 a_1 a_2 =1}$, and for $[2,2]$, $q^{-x_f}{\bf a} = \{ q^{\frac12} a_1, q^{-\frac12} a_1, q^{\frac12} a_2, q^{-\frac12} a_2 \}|_{a_1 a_2 =1}$. In our notation, the standard TQFT wave function \cite{GaddeRastelliRazamatYan:2011} is given by $C_\Lambda(q)L_{\Lambda,f}(q,\mathbf a)$.

Following the construction of \cite{Arakawa:2018classS}, we can schematically describe the state-space structure underlying \eqref{classSVOAchi} as
  \bea
  \mathcal V &\sim& \bigoplus_{\Lambda\in P_+}
  \mathcal M_\Lambda\otimes\bigotimes_{i=1}^4\mathcal H_{\Lambda,f_i},
  \label{statespace}
  \eea
where $\mathcal M_\Lambda$ is the graded multiplicity space of the representation channel $\Lambda$ and $\mathcal H_{\Lambda, f}$ is obtained by the Drinfeld–Sokolov (DS) reduction associated with $f$ of the irreducible affine module of highest weight $\Lambda$ at the critical level. The notation in \eqref{statespace} refers to the graded subquotients of the affine-module filtration, rather than a direct-sum decomposition of the VOA itself. In terms of the VOA, the functions in \eqref{classSVOAchi} are as follows: $L_{\Lambda,f}$ is the character of the state space $L_{\Lambda,f}(q,{\bf a})=\operatorname{Tr}_{\mathcal H_{\Lambda,f}}(q^{L_0}{\bf a}^F)$, and $B_\Lambda$ is the character of the graded multiplicity space, $B_\Lambda(q)=\operatorname{Tr}_{\mathcal M_\Lambda}q^{L_0}$.

We use this construction to introduce the insertions of S-duality defects in the rank-two SCFTs. As in the rank-one case, the defect is associated with the duality or triality action with the discrete $U(1)_r$ action. The $S$-duality group of a class $\mathcal S$ theory acts through the mapping class group of the punctured surface. In our four-punctured sphere examples, the two duality transformations under consideration induce the permutations $\sigma=(12)$ and $\theta=(123)$ of the punctures, where the numbers are the labels of the punctures. Before DS reduction, the affine currents associated with each puncture act only on the corresponding puncture module. For $g=\sigma,\theta$, let $P_g$ permute these modules according to $g$ and act trivially on $\mathcal M_\Lambda$. Suppose that $g$ preserves the filtration underlying \eqref{statespace}. Since $g$ and $P_g$ act identically on the currents, $P_g^{-1}g$ commutes with all four affine algebras on each graded subquotient. By Schur's lemma, it acts only on $\mathcal M_\Lambda$. Applying identical DS reductions at the permuted punctures preserves this factorization. 

Let $P_\ell$ denote the cyclic permutation of $\ell$ identical puncture modules $\mathcal H_{\Lambda,f}$. For the same flavor fugacities ${\bf a}$ at each of these punctures, the tensor permutation identity gives
  \bea
  \operatorname{Tr}_{\mathcal H_{\Lambda,f}^{\otimes\ell}}
  \left[P_\ell\left(q^{L_0}{\bf a}^F\right)^{\otimes\ell}\right]
  &=&\operatorname{Tr}_{\mathcal H_{\Lambda,f}}
  \left(q^{\ell L_0}{\bf a}^{\ell F}\right)
  =L_{\Lambda,f}(q^\ell,{\bf a}^\ell).
  \eea
Thus, for a permutation acting in this way on the puncture modules, a cycle of length $\ell$ contributes $L_{\Lambda,f}(q^\ell,{\bf a}^\ell)$. In general, a puncture permutation $g$ may also act nontrivially on $\mathcal M_\Lambda$, in which case $B_\Lambda(q)$ is replaced by $\operatorname{Tr}_{\mathcal M_\Lambda}(gq^{L_0})$. We take the lift for which the action on $\mathcal M_\Lambda$ is trivial, so that $B_\Lambda(q)$ remains unchanged. The justification and assumptions of this choice are summarized in appendix~\ref{app:D4}. We denote the type of the first three punctures by $f$ and that of the fourth puncture by $f'$. The resulting formulas are
  \bea
  \widetilde{\chi}_{n,\sigma}(q;{\bf a},{\bf b},{\bf c})
  &=&\sum_{\Lambda\in P_+}B_\Lambda(q) L_{\Lambda,f}(q^2,{\bf a}^2)L_{\Lambda,f}(q,{\bf b})L_{\Lambda,f'}(q,{\bf c}),\label{twin2D4sum} \\
  \widetilde{\chi}_{n,\theta}(q;{\bf a},{\bf b})
  &=& \sum_{\Lambda\in P_+}B_\Lambda(q)L_{\Lambda,f}(q^3,{\bf a}^3)L_{\Lambda,f'}(q,{\bf b}).
  \label{eq:Nf4-FF-common-sums}
  \eea
The tilde indicates that a decoupled factor, if present, has not yet been removed.

Now we set $n=2$ and all flavor fugacities to one, and $f=[2,2]$ and $f'=[2,1,1]$. The corresponding VOA contains $\mathcal V_{D_4}^{(2)}$ tensored with a free symplectic boson VOA. One can see that $\sigma$ and $\theta$ trivially act on the latter VOA. (This can be seen simply by checking the $q^{1/2}$ coefficient of $\widetilde{\chi}$.) Thus, we define the twined characters of the rank-two $D_4$ VOA by removing the free hypermultiplet contribution:
  \bea
  \chi_{2,g}(q)&=&(\sqrt{q};q)_\infty^2\,\widetilde{\chi}_{2,g}(q),~~~~
  \hat\chi_{2,g}(\tau)=q^{41/24}\chi_{2,g}(q),
  \label{eq:rank2-D4-character-def}
  \eea 
where $g=\sigma,\theta$.

The explicit evaluations of \eqref{twin2D4sum} and \eqref{eq:Nf4-FF-common-sums} are given in appendix~\ref{app:D4chi} and leads to closed forms in both cases. For $g=\sigma$, we obtain $\hat\chi_{2,\sigma}=\mathcal A_\sigma(\tau)\mathcal B(\tau)$ where 
  \bea
  \mathcal A_\sigma(\tau)
  &=& \frac{\eta(\tau)^5\theta_3(\tau)^2}{\theta_4(\tau)^7},
  \label{eq:rank2-D4-elliptic-def} \\
  \mathcal B(\tau)
  &=& \frac{(\lambda^2+49\lambda+6)E_2(\tau)}{180\lambda\theta_3(\tau)^2}-\frac{\lambda^3-19\lambda^2-44\lambda+6}{180\lambda}\theta_3(\tau)^2-\frac{16+3\lambda}{32},
  \label{eq:rank2-D4-sigma-elliptic}
  \eea
and $\lambda=\theta_2(\tau)^4/\theta_3(\tau)^4$ is the modular lambda function. The prefactor $\mathcal A_\sigma$ is a modular unit, whereas $\mathcal B$ is a sum of a weight-one meromorphic quasimodular form and a weight-zero modular function. Thus, $\hat\chi_{2,\sigma}$ is not a modular unit. In section~\ref{sec:general-rank-reduction}, we will see this fact from the high-temperature behavior. The $q$ expansion of $\chi_{2,\sigma}$ is
  \bea
  \chi_{2,\sigma}
  &=&1+17q+28q^{3/2}+177q^2+434q^{5/2}+1664q^3+4242q^{7/2} \nonumber\\
  & &+13132q^4+32998q^{9/2}+89681q^5+217376q^{11/2}+\ldots.
  \label{eq:rank2-D4-sigma-higher-series}
  \eea
The lower-order coefficients agree with those obtained directly from the generators and relations of the VOA given in \cite{BeemMeneghelliPeelaersRastelli:2020}.

For $g=\theta$, we obtain $\hat\chi_{2,\theta} = q^{41/24}\chi_{2,\theta}$ with 
  \bea
  \hat\chi_{2,\theta} = \frac{\eta(3\tau)^{24}}{\eta(\tau)^{10}\eta(3\tau/2)^{14}}, ~~~
  \chi_{2,\theta} = \frac{(q^3;q^3)_\infty^{24}}{(q;q)_\infty^{10}(q^{3/2};q^{3/2})_\infty^{14}}.
  \label{eq:rank2-D4-theta-conjecture}
  \eea
The normalized character is a weight-zero eta quotient, a modular unit up to a finite-order multiplier on a suitable congruence subgroup. It satisfies the first-order equation
  \bea
  (D_q-f_\theta^{(2)})\hat\chi_{2,\theta} = 0,
  \eea
where 
  \bea
  f_\theta^{(2)}(\tau)&=&3E_2(3\tau)-\frac5{12}E_2(\tau)-\frac78E_2(3\tau/2),
  \label{eq:rank2-D4-theta-first-order}
  \eea
One can check that it also satisfies the factorized second-order equation
  \bea
  \left(D_q-\frac16E_2(\tau)+f_\theta^{(2)}\right) \left(D_q-f_\theta^{(2)}\right)\hat\chi_{2,\theta}
  &=& 0.
  \label{eq:rank2-D4-theta-second-order}
  \eea
These equations follow from the eta quotient expression. We have not independently derived them from VOA null relations.

The $q$ expansion is given by
  \bea
  \chi_{2,\theta}
  &=&1+10q+14q^{3/2}+65q^2+140q^{5/2}+425q^3+910q^{7/2}\nonumber \\
  & & ~~+2380q^4+5054q^{9/2}+11687q^5+24360q^{11/2}+52326q^6+\cdots.
  \label{eq:rank2-D4-theta-predictions}
  \eea
Again the lower-order coefficients agree with those obtained directly from the generators and relations of the VOA given in \cite{BeemMeneghelliPeelaersRastelli:2020}.

For the rank-two $D_4$ theory, the Coulomb branch generators have dimensions two and four and can be taken to be $u_2=\Tr\varphi^2$ and $u_4=\Tr\varphi^4$. Taking the convention that $\varphi$ is invariant under the S-duality transformation as in the rank-one theory, the combined $U(1)_r$ rotation gives phases $\omega^2$ and $\omega^4$. For the duality action inducing $\sigma$ ($\omega=i$), $u_4$ is invariant and $r_{\mathcal G}=1$, whereas for the triality action inducing $\theta$ ($\omega=e^{\pi i/3}$), neither generator is invariant and $r_{\mathcal G}=0$. These results are consistent with conjecture 3: the $\sigma$-twined character is not a modular unit, whereas the $\theta$-twined character is.

\section{Duality-twisted compactification and modular units}
\label{sec:general-rank-reduction}
In this section, we study the high-temperature limits of the twined characters as a probe of the duality-twisted circle reduction and as a test of their modular properties. We take $q=e^{-\beta}$ and scale flavor fugacities as $a=e^{i\beta \alpha}$, with real mass $\alpha$ fixed as $\beta\to 0^+$. When the asymptotics have the form
  \bea
  \chi_{V,g}(e^{-\beta},e^{i\beta \alpha}) \sim e^{\pi^2\kappa_g/\beta}\beta^{-p_g}\mathcal Z_g(\alpha),
  \label{eq:reduction-general-asymptotics}
  \eea
we refer to $\kappa_g$ and $p_g$ as the asymptotic characteristics of the twined character, and to $\mathcal Z_g$ as the finite coefficient of the reduction. Whenever possible, we relate $\mathcal Z_g$ to the $S^3$ partition functions of three-dimensional $\mathcal N=4$ theories. As discussed in section~\ref{sec:MLDEgeneral}, a nonzero $p_g$ or polynomial factors in $\beta^{-1}$ multiplying subleading exponentials obstruct the modular-unit property of the unflavored normalized character.

In section \ref{subsec:3dN=4}, we consider the twisted compactification of $\mathcal N=4$ $SU(N)$ SYM. We use the general-rank BRST integral for the twined character directly. In section \ref{subsec:reduction-D4}, we analyze the rank-one and rank-two \(D_4\) SCFTs using the class \(\mathcal S\) expressions discussed in section~\ref{N=2} and appendix \ref{app:D4}.

\subsection{$\mathcal N=4$ $SU(N)$ SYM}
\label{subsec:3dN=4}
We begin with the general-rank BRST integral \eqref{eq:general-rank-CT} for the twined characters, which we reproduce here for convenience
  \bea
  \chi_{N,k}^{(\zeta)}(q,a)
  &=& C_N \int_{[0,1]^N}d^Nx\ \prod_{i=1}^N\frac{\theta(\omega \sqrt{q} z_i;q)}{\theta(\sqrt{q}z_i;q)} \prod_{i\ne j} \frac{\theta(z_i/z_j;q)}{\theta(Az_i/z_j;q)}.
  \label{eq:generalBRST}
  \eea
where the prefactor is
  \bea
  C_N = \frac{(q;q)_\infty^{2N}} {N!\,\theta(A;q)^{N-1}(\omega q;q)_\infty(q/\omega;q)_\infty}.
  \label{CN}
  \eea
As in \eqref{eq:general-rank-CT}, $s=a\omega^\zeta$, $A=s\sqrt{q}$, where $\omega=e^{2\pi i b}$ with $b=1/k$ ($k=4,6$). As above, let $q=e^{-\beta}$ and $a=e^{i\beta\alpha}$ with $\alpha$ real and fixed. For the gauge fugacities, $z_i = e^{2 \pi i x_i}$ with ${\boldsymbol x} \in [0,1]^N$. Note that the integrand is nonnegative for real $\alpha$.

Let us first collect the relevant asymptotic formulas for the theta function. By using the Jacobi triple-product identity and Poisson resummation, one has for $x$ away from the integers
  \bea
  \theta(q^{1/2}e^{2\pi i x};q)
  &\sim& \exp\left[-\frac{2\pi^2}{\beta}\overline B_2(x)\right],~~~~
  |\theta(e^{2\pi i x};q)|^2  
  \sim \exp\left[-\frac{4\pi^2}{\beta} \overline B_2(x)\right],
  \eea
where $\overline B_2(x)=B_2(\{x\})$, $B_2(x)=x^2-x+1/6$, and $\{x\}=x-\lfloor x\rfloor$ denotes the fractional part of $x$. $\overline{B}_2$ appeared because $x$ is periodic in the left hand side. (The periodic Bernoulli polynomial $\overline B_2(x)$ reflects the periodicity in $x$. The first asymptotic formula holds uniformly in $x$, including the integer points.) To see its behavior in $x$ in a neighborhood of integers, introduce $x=\beta y/(2\pi)$ with $y$ fixed. The corresponding limits are
  \bea
  \theta(q^{1/2}e^{i\beta y};q)
  \sim e^{-\pi^2/(3\beta)}\,2\cosh(\pi y), ~~~~
  |\theta(e^{i\beta y};q)|^2
  \sim e^{-2\pi^2/(3\beta)}\,4\sinh^2(\pi y).
  \label{eq:general-rank-hyperbolic}
  \eea
For $0<u<1$ and fixed $y$, expanding the Bernoulli polynomial gives
  \bea
  \theta(q^{1/2}e^{2\pi i u+i\beta y};q)
  &\sim& e^{-2\pi^2 B_2(u)/\beta}e^{\pi(1-2u)y}.
  \label{asymomega}
  \eea
The linear term in the expansion of the Bernoulli polynomial thus contributes to the finite coefficient in the high-temperature limit.

In the following we employ the effective potential method developed
for the high-temperature analysis of supersymmetric partition functions and Schur indices \cite{ArabiArdehali:2015,ArabiArdehaliMartoneRossello:2023}.

\paragraph{The $\zeta=0$ limit.}
\label{subsec:general-rank-ADHM}
Let us first examine the integrand of \eqref{eq:generalBRST} for $\zeta=0$. For the adjoint part (the product over $i\neq j$), the leading exponential factors cancel away from the integer differences $x_i-x_j$. Moreover, the adjoint part remains uniformly bounded throughout the integration domain as $\beta\to0^+$. For the fundamental part, the leading asymptotic behavior is 
  \bea
  \log\prod_{i=1}^N \frac{\theta(\omega\sqrt q z_i;q)}{\theta(\sqrt q z_i;q)}
  \sim  - \frac{2\pi^2}{\beta} V({\boldsymbol x}) + \mathcal O(1),
  \eea
where $V({\boldsymbol x})=\sum_i h_b(x_i)$ with the one-body potential $h_b(x)=\overline B_2(x+b)-\overline B_2(x)$. The unique minimum of the potential on the circle is at $x=0$, with $h_b(0)=-b(1-b)$. All $N$ holonomy variables $x_i$ thus localize near zero. Since the potential increases linearly away from its minimum, we set $x_i=\beta\sigma_i/(2\pi)$, with $\sigma_i$ fixed in the limit. By using \eqref{eq:general-rank-hyperbolic} and \eqref{asymomega}, we find that each fundamental factor behaves as
  \bea
  \frac{\theta(\omega \sqrt{q} e^{i\beta\sigma_i};q)}{\theta(\sqrt{q} e^{i\beta\sigma_i};q)}
  &\sim& e^{2\pi^2 b(1-b)/\beta}\frac{e^{\pi(1-2b)\sigma_i}}{2\cosh(\pi\sigma_i)}.
  \eea
In the same scaling limit, the adjoint part is evaluated by using \eqref{eq:general-rank-hyperbolic}. The prefactor \eqref{CN} behaves as
  \bea
  C_N
  &\sim& \frac{1}{N!}\left(\frac{2\pi}{\beta}\right)^N
  \frac{2\sin(\pi b)}{(2\cosh(\pi\alpha))^{N-1}}
  e^{-2\pi^2 b(1-b)/\beta}.
  \label{eq:general-rank-zeta0-prefactor}
  \eea
The exponential from the $N$ fundamental factors combines with that of the prefactor, while the factor $(2\pi/\beta)^N$ is canceled by the integration measure $d^Nx=(\beta/(2\pi))^N d^N\sigma$. Combining these contributions, we obtain
  \bea
  \chi_{N,k}^{(0)}(e^{-\beta},e^{i\beta\alpha}) \sim e^{2\pi^2(N-1)b(1-b)/\beta}\, \mathcal Z_{N,k}^{(0)}(\alpha),
  \label{eq:general-rank-zeta0}
  \eea
where
  \bea
  \mathcal Z_{N,k}^{(0)}(\alpha)
  &=& \frac{4\sin(\pi b)\cosh(\pi\alpha)}{N!}\int_{\mathbb R^N}d^N\sigma \prod_{i=1}^N\frac{e^{\pi(1-2b)\sigma_i}}{2\cosh(\pi\sigma_i)}
  \frac{\prod_{i<j}4\sinh^2\!\left(\pi(\sigma_i-\sigma_j)\right)}{\prod_{i,j}2\cosh\!\left(\pi(\sigma_i-\sigma_j+\alpha)\right)}.~~~~~
  \label{eq:general-rank-ADHM-integral}
  \eea
Thus the asymptotic characteristics are $\kappa_g = 2(N-1)b(1-b)$ and $p_g=0$ in the convention of \eqref{eq:reduction-general-asymptotics}. For real $\alpha$, each pairwise factor is bounded by one, while the fundamental factors decay exponentially as $\sigma_i\to\pm\infty$ for $0<b<1$. Thus the resulting integral is convergent.

Remarkably, \eqref{eq:general-rank-ADHM-integral} is the ratio of the $S^3$ partition functions of three-dimensional $\mathcal N=4$ $U(N)$ and $U(1)$ gauge theories, each with one adjoint and one fundamental hypermultiplet, evaluated at adjoint mass $\alpha$, zero fundamental mass and imaginary FI parameter $\eta_k=i(b-1/2)$ in the convention with FI terms $e^{2\pi i\eta_k\sum_i\sigma_i}$:
  \bea
  \mathcal Z_{N,k}^{(0)}(\alpha)
  &=& \frac{Z_{U(N)}(\alpha,\eta_k)}{Z_{U(1)}(\alpha,\eta_k)}, ~~~~
  Z_{U(1)}(\alpha,\eta_k)=\frac{1}{4\cosh(\pi\alpha)\cosh(\pi\eta_k)}.
  \label{eq:general-rank-ADHM-ratio}
  \eea
where $Z_{U(N)}$ is the $S^3$ partition function of the $U(N)$ gauge theory considered in \cite{KapustinWillettYaakov:2010Dualities}, with our normalization of the one-loop determinants in terms of $2\sinh$ and $2\cosh$. For $U(1)$, the adjoint hypermultiplet is neutral and contributes the factor $1/(2\cosh(\pi\alpha))$. For example, for $N=2$, we explicitly get 
  \bea 
  \mathcal Z_{2,{\rm d}}^{(0)}(\alpha)=\frac{1}{8\cosh(\pi\alpha)\cosh(\pi\alpha/2)}, ~~~~
  \mathcal Z_{2,{\rm tr}}^{(0)}(\alpha)=\frac{1}{\sqrt{3}\,[1+2\cosh(4\pi\alpha/3)]}.
  \eea
The division by the $U(1)$ partition function removes the decoupled center-of-mass sector. At zero mass and nonzero real FI parameter, the Higgs branch of the $U(N)$ theory is the moduli space of $N$ $U(1)$ instantons on noncommutative $\mathbb R^4$ \cite{CrewDoreyZhang:2020}. Although the FI parameter is imaginary in our case, the appearance of instanton moduli spaces may be a common feature of duality-twisted compactifications preserving four-dimensional $\mathcal N=2$ supersymmetry.

\paragraph{The $\zeta=1$ limit.}
For $\zeta=1$, the leading potential of the integrand in \eqref{eq:general-rank-CT} is
  \bea
  V(\boldsymbol x)&=&
  \sum_{i<j}W_b(x_i-x_j)+\sum_i h_b(x_i),
  \eea
where
  \bea
  W_b(x)&=&2\overline B_2(x)-\overline B_2(x+b) -\overline B_2(x-b).
  \label{eq:general-rank-potential}
  \eea
Note that the real mass $\alpha$ does not enter the leading potential. Since $b<1/2$, the pair interaction has the simple expression
  \bea
  W_b(x)=-2b^2+2(b-d(x))_+,\qquad
  d(x)=\min_{n\in\mathbb Z}|x-n|,
  \eea
where $(v)_+=\max(v,0)$. The last term is twice the overlap length of two intervals of length $b$ on the circle.

We define the interval $I_i=[x_i,x_i+b)$ on the unit circle associated to each $x_i$, and let $n(y)$ be the number of intervals covering $y$. Then $\int_0^1 n(y)dy=Nb$, and the potential is 
  \bea
  V(\boldsymbol x)
  &=&\int_0^1dy\,\left[n(y)^2+(2y-1)n(y)\right]-Nb-N(N-1)b^2.
  \label{eq:general-rank-coverage}
  \eea
Let $m = \lfloor N b\rfloor = \lfloor N/k \rfloor$, then $N = mk+r$ where $0\leq r<k$. By minimizing the integrand of \eqref{eq:general-rank-coverage} with the Lagrange multiplier $\lambda$ to implement the constraint $\int_0^1 n(y)dy=Nb$ over nonnegative integers $n$ we find
  \bea
  n_{\min}(y)
  &=& \begin{cases}
  m+1,&0<y<rb,\\
  m,&rb<y<1.
  \end{cases}
  \eea
where $\lambda = 2(m+ rb)$. It satisfies the constraint and is realized by $m$ complete sets of $k$ consecutive intervals covering the circle, together with $r$ consecutive intervals starting at zero. The most general minimizing configuration, up to permutations, is given by
  \bea
  \{x_i\}
  &=&\bigcup_{\ell=1}^{m}
\{\xi_\ell,\xi_\ell+b,\ldots,\xi_\ell+(k-1)b\}
\ \cup\ \{0,b,\ldots,(r-1)b\}.\label{eq:general-rank-minima}
  \eea
We call each set of $k$ equally spaced points a cycle, and the remaining $r$ points a chain. The positions $\xi_\ell$ are arbitrary modulo $b$, and multiplicities are retained. Thus, the dimension of the minimum locus is precisely $m=\lfloor N/k\rfloor$. The minimum value is $V_{\min}=-Nb(1-b)$.

The prefactor $C_N$ behaves as $\beta^{-N}\exp[-2\pi^2 Nb(1-b)/\beta]$ up to a finite multiplicative factor. The exponential factor cancels that of the integrand at the minimum. Since the potential increases linearly away from the minimum locus, we rescale the $N-m$ transverse coordinates by $\beta$, while keeping the $m$ coordinates along the minimum locus unscaled. The integration measure thus contributes a factor of $\beta^{N-m}$, which, combined with the prefactor proportional to $\beta^{-N}$, gives the leading behavior $\beta^{-m}$.

Let us evaluate the integral near the minimum by setting $x_i=x_i^{(0)}+\beta y_i/(2\pi)$. For the chain, label the fluctuations of the points $0,b,\ldots,(r-1)b$ by $y_0,\ldots,y_{r-1}$ and use $y_0$ and the differences $u_j=y_j-y_{j-1}$ ($j=1,\ldots,r-1$) as integration variables. By using the asymptotic formulas \eqref{eq:general-rank-hyperbolic} and \eqref{asymomega}, we obtain the following integral for the chain with $r>0$:
  \bea
  I_r(\alpha)
  &=& \int_{\mathbb R}dy_0\,\frac{e^{\pi(1-2r/k)y_0}}{2\cosh(\pi y_0)}
  \prod_{j=1}^{r-1}\int_{\mathbb R}du_j\,
  \frac{e^{\pi(1-2(r-j)/k)u_j}}{2\cosh(\pi(u_j-\alpha))}
  \nonumber\\
  &=& e^{\pi\alpha(r-1)(1-r/k)}
  \prod_{\ell=1}^{r}\frac{1}{2\sin(\pi\ell/k)}.
  \label{eq:general-rank-chain}
  \eea
The second equality follows by shifting the difference variables by $\alpha$. We set $I_0(\alpha)=1$. 

For a cycle, the difference variables satisfy $\sum_{j=1}^k u_j=0$. By using the asymptotic formulas \eqref{eq:general-rank-hyperbolic} and \eqref{asymomega}, the linear exponent can be written, after a cyclic relabeling, as $-2\pi\sum_{j=1}^k(1-j/k)u_j$. By using $\sum_{j=1}^k u_j=0$ and relabeling the integration variables, we can rewrite the exponent as $\pi\sum_{j=1}^k a_ju_j$, where $a_j=1-(2j-1)/k$. The transverse integral is therefore
  \bea
  J_k(\alpha)
  &=& \int_{\mathbb R^k}d^ku\ \delta\left(\sum_ju_j\right) \prod_{j=1}^k \frac{e^{\pi a_ju_j}}{2\cosh(\pi(u_j-\alpha))} \nonumber\\
  &=& \int_{\mathbb R}dp\ \frac{e^{2\pi i pk\alpha}}{2\cosh(k\pi p)} = \frac{1}{2k\cosh(\pi\alpha)}.
  \label{eq:general-rank-cycle}
  \eea
The second and the third equalities use the Fourier transform, the fact that $\sum_j a_j=0$, and the product identity $\prod_j2\cosh(\pi p+i\pi a_j/2)=2\cosh(k\pi p)$. Each cycle has one unscaled coordinate $\xi$ with $0\leq\xi<1/k$ and $k-1$ rescaled coordinates. The integral for each cycle thus contributes $(\beta/(2\pi))^{k-1}J_k(\alpha)/k$.

By combining the chain and cycle integrals \eqref{eq:general-rank-chain} and \eqref{eq:general-rank-cycle}, the remaining mass-dependent factors and including $C_N$ and the factor $1/m!$ for exchanging identical cycles, we obtain
  \bea
  \chi_{N,k}^{(1)}(e^{-\beta},e^{i\beta\alpha})
  &\sim& \frac{2\sin(\pi/k)}{m!} \left(\frac{\pi}{k^2\beta}\right)^m \frac{e^{\pi\alpha L_{r,k}}}{\cosh^m(\pi\alpha)} \prod_{\ell=1}^{r}\frac{1}{2\sin(\pi\ell/k)},
  \label{eq:general-rank-zeta1-result}
  \eea
where $L_{r,k}=(r-1)\left(\frac{r+2}{k}-1\right)$. Configurations in which two cycles coincide or a cycle meets the chain do not affect the leading coefficient, since the integrand remains uniformly bounded after extracting the exponential factor $\exp[-2\pi^2 V(\boldsymbol x)/\beta]$. The asymptotic characteristics are $\kappa_g=0$ and $p_g=m$. Unlike in the $\zeta=0$ case, we have not yet identified a three-dimensional theory whose $S^3$ partition function reproduces the finite coefficient.

In the unflavored case with $N<k$, \eqref{eq:general-rank-zeta1-result} reduces to
  \bea
  \lim_{\beta\to0}\chi_{N,k}^{(1)}(e^{-\beta},1)
  &=& \prod_{\ell=2}^N\frac{1}{2\sin(\pi\ell/k)}.
  \label{eq:general-rank-sine}
  \eea
The general result \eqref{eq:general-rank-zeta1-result} reproduces the leading unflavored asymptotics of the low-rank examples in section \ref{N=4}. In particular, at $N=k=4$, we find $\chi_{4,4}^{(1)}\sim\pi/(8\sqrt{2}\,\beta)$.

The modular normalization $q^{(N^2-1)/8}$ tends to one in the high-temperature limit and does not affect the leading power. It follows directly from \eqref{eq:general-rank-zeta1-result} with $\alpha=0$ and \eqref{eq:unit-cardy-obstruction} that, for $\zeta=1$,
  \bea
  N\geq k
  \quad\Longrightarrow\quad \hat\chi_{N,k}^{(1)}(\tau,1)\ 
  \text{is not a modular unit}.
  \label{eq:general-rank-obstruction}
  \eea
For $\zeta=1$ with $N<k$, and for $\zeta=0$ at any rank, the leading asymptotics alone do not determine whether the twined characters are modular units.

It is suggestive that the integer $m$ determining the polynomial high-temperature divergence is also the maximal number of disjoint $k$-cycles of a Weyl transformation of $SU(N)$. In the duality- and R-symmetry-twisted compactification such cycles allow nontrivial scalar zero modes by compensating the R-symmetry rotation \cite{GanorHongTan:2010,Kaidi:2022uux}. The polynomial divergence for $N\geq k$ may thus be related to the presence of scalar zero modes in the three-dimensional theory.

This result can be related to conjecture 3 in section \ref{sec:MLDEgeneral}. The action on the Coulomb branch generators $u_p$ discussed in section~\ref{subsec:N4-SU4} gives, at general rank,
  \bea
  r_{\mathcal G}=\sum_{p=2}^{N}\delta_{\omega^p,1}
  =\left\lfloor\frac{N}{k}\right\rfloor.
  \eea
Thus, for $\zeta=1$, the asymptotic characteristic $p_g=m$ coincides with $r_{\mathcal G}$. The obstruction \eqref{eq:general-rank-obstruction} therefore establishes the implication \eqref{eq:conj-CB-modular-unit} for these defects at arbitrary rank. For $\zeta=0$, on the other hand, the action on the Coulomb branch is the same, but $p_g=0$ at any rank. In this case, the leading asymptotics alone are insufficient to establish conjecture 3.

\subsection{Rank-one and rank-two $D_4$ theories}
\label{subsec:reduction-D4}
We take the high-temperature limit of the flavored twined characters associated with the rank-one and rank-two $D_4$ theories by using the class $\mathcal S$ expressions given in appendix~\ref{app:D4chi}. We scale the flavor fugacities so that the corresponding real mass parameters remain fixed as $\beta\to0^+$.

For rank one, we start from the product formula \eqref{eq:Nf4-FF-products}. Let $\ell$ be the order of $g$ and $\Delta_L^+$ the set of positive long roots of the fixed subalgebra $\mathfrak g^g$ of $\mathfrak g=\mathfrak{so}(8)$, with $(\ell,\mathfrak g^g)=(2,B_3)$ for $\sigma$ and $(3,G_2)$ for $\theta$. Let us define the real mass parameters associated with the punctures by $(a,b,c)=(e^{i\beta A},e^{i\beta B},e^{i\beta C})$ for $\sigma$, and $(a,b)=(e^{i\beta A},e^{i\beta C})$ for $\theta$. In the orthonormal basis used in appendix~\ref{app:D4chi}, the corresponding mass vector $\boldsymbol m$ in the Cartan subalgebra of $\mathfrak g^g$ is given by $\boldsymbol m=(2A,B+C,B-C)$ for $\sigma$ and $\boldsymbol m=(2A,A+C,A-C)$ for $\theta$. The positive long roots of $B_3$ are $e_i\pm e_j$ with $i<j$, and for $G_2$, $e_1+e_2$, $e_1+e_3$ and $e_2-e_3$. Thus,
  \bea
  \mathcal L_g=\left\{e^{i\beta\alpha(\boldsymbol m)}\mid\alpha\in\Delta_L^+\right\}.
  \eea
By substituting this into \eqref{eq:Nf4-FF-products}, we obtain
  \bea
  \hat\chi_{1,g}(\tau,e^{i\beta\boldsymbol m})
  &=& \left(\frac{\eta(\ell\tau)}{\eta(\tau)}\right)^{d_g}\prod_{\alpha\in\Delta_L^+}\frac{P(\ell\beta,\alpha(\boldsymbol m)/\ell)}{P(\beta,\alpha(\boldsymbol m))},
  \label{eq:reduction-D4-factorized}
  \eea
where $d_\sigma=14$, $d_\theta=7$, and
  \bea
  P(\beta,x)
  &=&\prod_{n=1}^{\infty} \frac{(1-q^ne^{i\beta x})(1-q^ne^{-i\beta x})}{(1-q^n)^2}.
  \eea
By using the limit  $\lim_{\beta\to0^+} P(\beta,x)=\sinh(\pi x)/(\pi x)$ together with the modular transformation of the eta function
  \bea
  \eta(s\tau)
  &=& \left(\frac{2\pi}{s\beta}\right)^{1/2}e^{-\pi^2/(6s\beta)} \prod_{n\geq1}(1-e^{-4\pi^2n/(s\beta)}),
  \label{eq:reduction-eta}
  \eea
where $\tau=i\beta/(2\pi)$, we obtain $\kappa_g=d_g(1-\ell^{-1})/6$, $p_g=0$ and 
  \bea
  \mathcal Z_\sigma(\boldsymbol m)
  &=&\frac12 \prod_{\alpha\in\Delta_L^+(B_3)} \frac1{2\cosh(\pi\alpha(\boldsymbol m)/2)},\nonumber\\
  \mathcal Z_\theta(\boldsymbol m)
  &=&\frac1{\sqrt3}\prod_{\alpha\in\Delta_L^+(G_2)}\frac1{1+2\cosh(2\pi\alpha(\boldsymbol m)/3)}.
\label{eq:reduction-D4-mass}
\eea

For rank two, we take the high-temperature limit directly in the class $\mathcal S$ representation sums \eqref{twin2D4sum} and \eqref{eq:Nf4-FF-common-sums}. Let $u_i$ be the four entries of $q^{-x_f}{\bf a}$ in \eqref{eq:Nf4-FF-common-L}. We also define
  \bea
  (l_1,l_2,l_3,l_4)=(n_1+n_2+n_3+3,n_2+n_3+2,n_3+1,0),
  \label{eq:rank2-D4-FF-weights}
  \eea
where $n_i$ are non-negative integers specifying $\Lambda = \sum_{i=1}^3 n_i \omega_i$. Then, the Weyl character formula gives
  \bea
  \chi_\Lambda(q^{-x_f}{\bf a})
  =\frac{\det_{1\leq i,j\leq 4}(u_i^{l_j})}{\det_{1\leq i,j\leq 4}(u_i^{4-j})}.
  \label{Weylcharacter}
  \eea
We write $u_i=e^{\beta v_i}$. For the $[2,2]$ puncture we set $a_1=a_2^{-1}=e^{i\beta A}$, while for the $[2,1,1]$ puncture we set $a_0=e^{i\beta C}$ and $a_{1,2}=e^{i\beta(-C\pm D)}$. Up to a permutation of the entries, we obtain
  \bea
  (v_1,v_2,v_3,v_4)
  &=& \begin{cases}
  (\frac12+iA,\frac12-iA,-\frac12+iA,-\frac12-iA) & \text{for } [2,2],\\[4pt]
  (\frac12+iC,-iC+iD,-iC-iD,-\frac12+iC) & \text{for } [2,1,1].
  \end{cases}
  \label{eq:reduction-D4-puncture-v}
  \eea
A permutation cycle of length $\ell$ contributes $L_{\Lambda,f}(q^\ell,{\bf a}^\ell)$, so $u_i$ in \eqref{Weylcharacter} is replaced by $u_i^\ell$. (The $[2,1,1]$ puncture is fixed under both permutations, so $\ell=1$ for this puncture.)

We take the limit $\beta\to0^+$ with $s_j=\beta l_j/(2\pi)$ fixed in the interior of $\mathcal C_4 = \{ s_1 > s_2 > s_3>s_4=0 \}$. The numerator $\det_{i,j}(u_i^{\ell l_j})=\det_{i,j}(e^{2\pi\ell v_i s_j})$ in \eqref{Weylcharacter} is fixed. Now, the limit of $L_{\Lambda,f}$ in \eqref{eq:Nf4-FF-common-L} gives
  \bea
  q^{\ell\langle\Lambda,\rho^\vee\rangle}L_{\Lambda,[2,2]}(q^\ell,{\bf a}^\ell)
  &\sim& e^{2\pi^2/(3\ell\beta)}Z_{[2,2]}(\ell s;A),\nonumber\\
  q^{\langle\Lambda,\rho^\vee\rangle}L_{\Lambda,[2,1,1]}(q,{\bf a})
  &\sim& e^{\pi^2/\beta}Z_{[2,1,1]}(s;C,D),
  \label{eq:reduction-D4-puncture-limits}
  \eea
where 
  \bea
  Z_{[2,2]}(s;A)&=&
  -\frac{\det_{i,j}(e^{2\pi v_i s_j})}{4\Delta(s)\sinh^2(2\pi A)},\nonumber\\
  Z_{[2,1,1]}(s;C,D)&=&
  \frac{\det_{i,j}(e^{2\pi v_i s_j})}
  {8i\Delta(s)\sinh(2\pi D)\prod_{\pm}\cosh(\pi(2C\pm D))},
  \label{eq:reduction-D4-tail-partition-functions}
  \eea
and $\Delta(s)=\prod_{i<j}2\sinh(\pi(s_i-s_j))$. Here we used $(q^{\ell z};q^\ell)_\infty^{-1}\sim \frac{\Gamma(z)}{\sqrt{2\pi}}(\ell\beta)^{z-1/2} e^{\pi^2/(6\ell\beta)}$. The $\sinh$ or $\cosh$ factors come from $K_f$ and $\Delta(s)$ comes from $C_\Lambda$. With the traceless $SU(4)$ masses $s_i-\frac14\sum_{j=1}^4 s_j$, these expressions agree with the $S^3$ partition functions of $T_{[2,2]}[SU(4)]$ and $T_{[2,1,1]}[SU(4)]$ computed in \cite{NishiokaTachikawaYamazaki:2011}, with the overall normalization fixed by the high-temperature limit. These are three-dimensional $\mathcal N=4$ theories \cite{GaiottoWitten:2008boundary} described by the quiver diagrams $[4]$--$(2)$ and $[4]$--$(2)$--$(1)$, respectively, where $(s)$ and $[p]$ denote $U(s)$ gauge and $SU(p)$ flavor nodes. Note that a cycle of length $\ell$ rescales the $SU(4)$ masses to $\ell s$ while leaving $A$ unchanged. 

The limit of $B_\Lambda$ is 
  \bea
  B_\Lambda(q)\sim q^{4\langle\Lambda,\rho^\vee\rangle}
  \left(\frac{\beta}{2\pi}\right)^3 e^{\pi^2/\beta}\Delta(s)^2.
  \eea
The $q^{4\langle\Lambda,\rho^\vee\rangle}$ factor is canceled by the prefactor in \eqref{eq:reduction-D4-puncture-limits} when multiplying all the puncture contributions. Since $s_4=0$, the sum $(\beta/(2\pi))^3\sum_\Lambda$ becomes the integral $\int_{\mathcal C_4}d^3s$. Removing the free hypermultiplet contribution amounts to multiplying by
\[
  \prod_{\pm}(q^{1/2}e^{\pm i\beta D};q)_\infty
  \sim 2\cosh(\pi D)e^{-\pi^2/(3\beta)}.
\]
We therefore obtain
  \bea
  \mathcal Z_{2,\sigma}(A,B,C,D)
  &=&2\cosh(\pi D)\int_{\mathcal C_4}d^3s\,\Delta(s)^2
  Z_{[2,2]}(2s;A)Z_{[2,2]}(s;B)Z_{[2,1,1]}(s;C,D),
  \nonumber\\
  \mathcal Z_{2,\theta}(A,C,D)
  &=&2\cosh(\pi D)\int_{\mathcal C_4}d^3s\,\Delta(s)^2
  Z_{[2,2]}(3s;A)Z_{[2,1,1]}(s;C,D),
  \label{eq:reduction-D4-folded}
  \eea
with $\kappa_\sigma=8/3$, $\kappa_\theta=17/9$ and $p_g=0$ in both cases. The integrals resemble diagonal $SU(4)$ gauging, except that a permutation cycle of length $\ell$ rescales the $SU(4)$ masses as $s\mapsto\ell s$ in the corresponding theory.

Although $p_g=0$ in all four cases, this alone does not guarantee that the twined character is a modular unit. Indeed, as shown in section~\ref{subsec:rank2-D4-duality}, the $\sigma$-twined character of the rank-two $D_4$ theory is not a modular unit. In this case, the obstruction appears at subleading order in the high-temperature expansion\footnote{More explicitly, expanding the closed-form expression in section~\ref{subsec:rank2-D4-duality}, we find that the coefficient of $e^{-6\pi^2/\beta}$ in $e^{-8\pi^2/(3\beta)}\hat\chi_{2,\sigma}$ takes the form $c-\pi/\beta$, with $c$ a constant.}.

\paragraph{$3d$ interpretation in terms of instanton moduli spaces.}
As in the $\mathcal N=4$ SYM case with $\zeta=0$, the three-dimensional reductions suggest an instanton interpretation. Let us first consider the order-two case $\sigma$. Consider the three-dimensional $\mathcal N=4$ $Sp(n)=USp(2n)$ gauge theory with seven fundamental half-hypermultiplets and a traceless antisymmetric hypermultiplet, the latter being absent for $n=1$. Its Higgs branch is the centered moduli space of $n$ $SO(7)$ instantons. This theory is ``formal" in the sense that an odd number of fundamental half-hypermultiplets leads to a parity anomaly. We nevertheless consider the formal $S^3$ partition function 
  \bea
  Z_{B_3,n}^{\rm ADHM}(\boldsymbol M,D)
  &=&\frac{1}{2^n n!}\int_{\mathbb R^n}d^ns\,\frac{\prod_i\operatorname{sh}(2s_i)^2\prod_{i<j,\,\epsilon=\pm1}\operatorname{sh}(s_i+\epsilon s_j)^2}{\prod_i\prod_{M\in\{0,\pm M_1,\pm M_2,\pm M_3\}}\operatorname{ch}(s_i+M)}
  \nonumber\\
  & & \times\frac{1}{\operatorname{ch}(D)^{n-1}\prod_{i<j}\prod_{\epsilon,\epsilon'=\pm1}\operatorname{ch}(D+\epsilon s_i+\epsilon's_j)},
  \label{eq:reduction-D4-ADHM}
  \eea
where $\operatorname{ch}(x)=2\cosh(\pi x)$ and $\operatorname{sh}(x)=2\sinh(\pi x)$. By comparing \eqref{eq:reduction-D4-ADHM} with \eqref{eq:reduction-D4-mass} at rank one and with \eqref{eq:reduction-D4-folded} at rank two, we propose the following equalities
  \bea
  \mathcal Z_\sigma(A,B,C)
  &=&Z_{B_3,1}^{\rm ADHM}(2A,B+C,B-C),\nonumber\\
  \mathcal Z_{2,\sigma}(A,B,C,D)
  &=&Z_{B_3,2}^{\rm ADHM}(2A,B+C,B-C,D).
  \label{eq:reduction-D4-ADHM-identity}
  \eea
The mass $D$ is absent for rank one. In appendix~\ref{app:D4-reduction-continuum} we prove the first equality for arbitrary masses. For rank two, we prove the equality for arbitrary $A$ with $B=C=D=0$ and check it numerically at 100 points with all masses nonzero.

As a consistent theory we need to cancel the anomaly. One way to do is to introduce the half-integer Chern-Simons coupling as discussed in \cite{DeyHananyKoroteevMekareeya:2016typeB}. However, such a coupling is not included in the expressions obtained from the twined characters. Thus, despite the evidence for the proposed matching, the Lagrangian description of the reduced theory remains unclear.

Let us turn to the order-three case. The moduli spaces of $G_2$ instantons are realized as Coulomb branches of non-simply-laced quivers \cite{CremonesiFerlitoHananyMekareeya:2014instantons}. Although a conventional Lagrangian description of these non-simply-laced quiver theories is not known, we propose their $S^3$ partition functions by analogy with the monopole formula\footnote{A related prescription for the $S^3$ partition function of the double arrow in type-$B$ quivers was obtained in \cite{DeyHananyKoroteevMekareeya:2016typeB}, where effective weights of the form $2s_i-u$ appear. Our prescription for the triple arrow is the analogous extension to $3s_i-u_a$.}. For two instantons, their construction glues the quiver tails of $T_{[2,2]}[SU(4)]$ and $T_{[2,1,1]}[SU(4)]$ by gauging their common flavor symmetry, with the background magnetic charges of the former multiplied by three in the monopole formula. The resulting quiver is $(1)-(2)-(4)\equiv(2)$, where $\equiv$ denotes a non-simply-laced generalization of a bifundamental hypermultiplet. This is exactly the structure appearing in \eqref{eq:reduction-D4-folded}: the mass rescaling is the formal sphere-integral analogue of this prescription. Furthermore, the quiver has a decoupled diagonal $U(1)$, corresponding to shifting the variables of the first three nodes by $c$ and those of the rightmost node by $3c$. The condition $s_4=0$ appearing in \eqref{eq:reduction-D4-folded} is the removal of this $U(1)$, in analogy with the magnetic-charge prescription in \cite{CremonesiFerlitoHananyMekareeya:2014instantons}. After removing this $U(1)$, the quiver still contains the center-of-mass sector, whose free twisted hypermultiplet contribution is removed by the factor $2\cosh(\pi D)$ in \eqref{eq:reduction-D4-folded}. Thus $\mathcal Z_{2,\theta}$ is a candidate for the $S^3$ partition function associated with the centered two-instanton moduli space.

For rank one, consider the affine $G_2$ quiver $(1)-(2)\equiv(1)$ for the centered one-instanton moduli space \cite{CremonesiFerlitoHananyMekareeya:2014instantons}. We assign the formal one-loop factor $\prod_{i=1}^2\operatorname{ch}(3s_i-u)^{-1}$ to the edge $\equiv$, where $s_i$ and $u$ are the variables of the central and the right nodes, respectively. As in rank two, the diagonal $U(1)$ is removed by fixing a central node variable, say $s_2=0$. No additional center-of-mass factor is needed. By performing the integrals over the two $U(1)$ nodes, we obtain
  \bea
  Z_{G_2,1}(A,C)
  &=&\frac{1}{\sinh(2\pi A)\sinh(2\pi C)}
  \int_0^\infty ds\,
  \frac{\sinh(\pi s)}{\sinh(3\pi s)}
  \sin(6\pi As)\sin(2\pi Cs)
  \nonumber\\
  &=&\frac{1}{\sqrt{3}}
  \prod_{x\in\{2C/3,A+C/3,A-C/3\}}
  \frac{1}{1+2\cosh(2\pi x)}.
  \label{eq:reduction-D4-G2-rank1}
  \eea
The integral is evaluated by Fourier transforming $\sinh(\pi s)/\sinh(3\pi s)$. Since the positive long roots evaluated on the invariant Cartan are $2C$ and $3A\pm C$ up to signs, this agrees precisely with $\mathcal Z_\theta$ in \eqref{eq:reduction-D4-mass}. Thus $\mathcal Z_\theta$ is a candidate for the $S^3$ partition function associated with the centered one-instanton moduli space.

\section{Conclusions and discussions}
\label{sec:conclusions}
We have studied the modular properties of duality-twisted Schur indices in four-dimensional $\mathcal N=4$ and $\mathcal N=2$ SCFTs by identifying them with the twined vacuum characters of the associated VOAs. We have found that twining often simplifies the modular structure of the vacuum characters. In several low-rank examples, the normalized twined characters are modular units and consequently satisfy first-order MLDEs. The three-dimensional limit, or high-temperature limit, provides a complementary way to investigate the modular-unit property. For $\mathcal N=4$ $SU(N)$ SYM with $\zeta=1$, we have shown that the twined characters exhibit a power-law divergence $\beta^{-\lfloor N/k\rfloor}$ for $N\geq k$, with $k=4$ and $6$ for duality and triality, respectively. This rules out the modular-unit property in this range.

We have focused on topological codimension-one defects implementing S-duality transformations combined with appropriate R-symmetry rotations. In the presence of such a defect, one may also consider inserting line or surface defects that preserve a common Schur supercharge. It would be interesting to investigate how these additional defects modify the modular properties of the Schur indices. The relation between line and surface defect Schur indices, VOA modules and modular differential equations has been explored in \cite{Cordova:2016uwk,Cordova:2017mhb,PanPeelaers:2017surface,NishinakaSasaZhu2019,DedushenkoFluder:2019surface,PanWangZheng:2022N4,ZhengPanWang:2022}. An interesting question is how to define the duality-twisted index when the line or surface defect itself transforms nontrivially under S-duality.

An intriguing feature of the three-dimensional limits is the appearance of partition functions associated with instanton moduli spaces. For defects whose compensating R-symmetry rotation lies entirely in $U(1)_r$, we have found natural candidate descriptions in terms of $U(1)$, $SO(7)$ and $G_2$ instanton moduli spaces. Since Higgs branch operators have $r=0$, the compensating twist acts trivially on the Higgs branch, leaving only the action of the duality transformation there. This may underlie the common structure observed in these examples. By contrast, the $\mathcal N=3$-preserving defects in $\mathcal N=4$ SYM involve an additional flavor rotation ($\zeta=1$), which acts nontrivially on the Higgs branch. A three-dimensional interpretation of their flavored limits remains an open problem.

For the $\mathcal N=2$ $D_4$ SCFTs, the class $\mathcal S$ construction of the associated VOAs \cite{BeemPeelaersRastelliVanRees:2014,Arakawa:2018classS} provides a natural framework for extending our analysis to higher ranks. In particular, it would be interesting to investigate whether the three-dimensional limits of the rank-$n$ theories continue to admit interpretations in terms of the moduli spaces of $n$ $SO(7)$ and $G_2$ instantons for the order-two and order-three twists, respectively. It would also be interesting to determine which of the higher-rank twined characters are modular units.

Finally, our results support the conjectures in section~\ref{sec:MLDEgeneral} that normalized twined vacuum characters satisfy finite-order MLDEs and that duality twining does not increase the minimal order when the twined and untwined characters are compared on a suitable common congruence subgroup. Of particular interest is our conjecture that the $\mathcal G$-invariant Coulomb branch is zero-dimensional whenever the corresponding normalized twined vacuum character is a modular unit. For the $\mathcal N=3$-preserving defects ($\zeta=1$) in $\mathcal N=4$ $SU(N)$ SYM, we have established this implication at arbitrary rank. In fact, we find $p_g=r_{\mathcal G}=\lfloor N/k\rfloor$, suggesting that scalar zero modes surviving the twisted compactification may account for the power-law divergence in the high-temperature limit. For the $\mathcal N=2$-preserving defects ($\zeta=0$) in the same theory, however, $p_g$ vanishes despite the identical action on the Coulomb branch. Understanding the origin of this difference may shed light on the physical mechanism underlying our conjecture. It would be particularly interesting to establish \eqref{eq:conj-CB-modular-unit} directly from four-dimensional SCFT data.

\begin{acknowledgments}
We thank Takahiro Nishinaka for useful discussions and for his hospitality at Osaka Metropolitan University, where this work was initiated. We also thank Hyejung Moon and Jaewon Song for fruitful discussions on duality-twisted Schur indices and their relation to VOAs.
We used ChatGPT (OpenAI) for discussions, assistance with calculations, simplification of expressions, and proofreading of the manuscript.
\end{acknowledgments}

\appendix
\section{Modular forms}
\label{sec:definition}
Let $\tau$ lie in the upper half-plane and set $q=e^{2\pi i\tau}$. The modular group $SL(2,\mathbb Z)$ acts on $\tau$ by
  \bea
  \tau \rightarrow \gamma \tau \equiv \frac{a \tau +b}{c\tau +d}, 
  ~~~~~~SL(2,\mathbb{Z}) = \left\{ \left( \begin{matrix} a & b \\ c & d \end{matrix} \right) \Big|~ a,b,c,d \in \mathbb{Z}, ~ ad-bc=1 \right\}
  \eea
The fundamental elements in this group are $S: \left( \begin{smallmatrix} 0 & -1 \\ 1 & 0 \end{smallmatrix} \right)$ and $T: \left( \begin{smallmatrix} 1 & 1 \\ 0 & 1 \end{smallmatrix} \right)$. These satisfy the relation $S^2 = (ST)^3 =-I$.

The principal congruence subgroup of level $M$ is defined by
  \bea
  \Gamma(M) = \left\{ \left( \begin{matrix} a & b \\ c & d \end{matrix} \right) \in SL(2,\mathbb{Z}) \Big| ~a=d=1, ~b=c=0 ~({\rm mod}~ M) \right\}.
  \eea
Other congruence subgroups used in this paper are defined by 
  \bea
  \Gamma_0(M) = \left\{ \left( \begin{matrix} a & b \\ c & d \end{matrix} \right) \in SL(2,\mathbb{Z}) \Big| ~c=0 ~({\rm mod}~ M )\right\}.
  \eea
The subgroup $\Gamma^0(M)$ is defined similarly but with $b=0$ (instead of $c=0$) and obtained by the conjugation of the element by $S$.
  
We collect the conventions of theta functions and modular forms used in the main text. Throughout, $q=e^{2\pi i\tau}$. The Jacobi theta constants are defined by
  \bea
  \theta_3(\tau)
  &=&\sum_{n\in\mathbb Z} q^{\frac12 n^2},
  \nonumber\\
  \theta_4(\tau)
  &=&\sum_{n\in\mathbb Z} (-1)^n q^{\frac12 n^2}.
  \nonumber \\
  \theta_2(\tau)
  &=&\sum_{n\in\mathbb Z} q^{\frac12 (n+1/2)^2}.
  \label{eq:app-theta-constants}
  \eea
As the multiplicative theta function we define
  \bea
  \theta(x;q)=(x;q)_\infty(q/x;q)_\infty, \qquad (x;q)_\infty=\prod_{n=0}^{\infty}(1-xq^n).
  \eea
When the nome is $q$, we sometimes abbreviate $\theta(x;q)$ as $\theta(x)$.

A modular form of weight $\ell$ for a congruence subgroup $\Gamma\subseteq SL(2,\mathbb Z)$ is a holomorphic function on the upper half-plane that is holomorphic at all cusps and satisfies
  \bea
  f(\tau)
   \rightarrow f\left( \frac{a\tau+b}{c\tau+d} \right) = (c\tau+d)^\ell f(\tau), ~~~
   \left( \begin{matrix}
    a & b\\c & d  
   \end{matrix} \right) \in \Gamma.
  \eea
We denote the space of such modular forms by $M_\ell(\Gamma)$. For the standard modular transformation law above, odd integer weights are absent if the modular group contains $-I$, since its action implies $f(\tau)=(-1)^\ell f(\tau)$. In particular, this holds for $\Gamma$ and $\Gamma_0(M)$. By contrast, twisted Eisenstein series can be nonzero at odd weights, as discussed below.

We define the Eisenstein series which are modular forms for the modular group $\Gamma$ of weight $2k$ with $k \geq 2$
  \bea
  \mathbb E_{2k}(\tau)
   = - \frac{B_{2k}}{(2k)!} + \frac{2}{(2k-1)!}\sum_{n\geq 1} \frac{n^{2k-1}q^n}{1-q^n},
  \eea
where $B_{2k}$ is the $2k$-th Bernoulli number. We use the normalized Eisenstein series 
  \bea
  E_{2k}(\tau)
   = 1 + \frac{2}{\zeta(1-2k)}\sum_{n\geq 1} \frac{n^{2k-1}q^n}{1-q^n},
  \eea
where $\zeta$ is the Riemann zeta function. 

Setting $k=1$ in the above Eisenstein series yields a quasi-modular form rather than a modular form of weight two.
  \bea
  \mathbb E_{2}(\tau)= -\frac{1}{12}+2\sum_{n\geq1}\frac{nq^n}{1-q^n}, ~~~~
  E_2(\tau)
  = 1-24\sum_{n\geq1}\frac{nq^n}{1-q^n}.
  \label{E2}
  \eea
We also use the Dedekind eta function and its logarithmic derivative which gives $E_2$:
  \bea
  \eta(\tau) 
  &=& q^{1/24}\prod_{n=1}^{\infty}(1-q^n) = q^{1/24}(q;q)_\infty,
  \label{eq:app-eta-definition} \\
  D_q\log\eta(n\tau)
  &=&
  \frac{n}{24}E_2(n\tau).
  \label{eq:eta-derivative}
  \eea
where $D_q=q\frac{d}{dq}$. 

For the twined recursion in Appendix~\ref{app:twined-zhu}, we use the (unnormalized) twisted Eisenstein series of weight $m$ \cite{BeemRastelli:2018,DongLiMason:2000}. These series depend on two characteristics $\varphi$ and $\vartheta$. The first characteristic $\varphi=e^{2\pi i\lambda}\in \{+1,-1 \}$ determines the mode shift $\lambda\in \{0,\frac12 \}$, which is associated with the boundary condition along the spatial cycle of the torus. The second characteristic $\vartheta$, which is a root of unity, encodes the phase associated with the symmetry insertion along the other cycle in the twined trace. For an integer $m\geq1$, we define
  \bea
  \mathbb E_m \left[\begin{smallmatrix}\varphi\\\vartheta\end{smallmatrix}\right](\tau)
  &=& - \frac{B_m(\lambda)}{m!}+\frac{1}{(m-1)!}\sum_{n\geq0}^{\prime}\frac{(n+\lambda)^{m-1}\vartheta^{-1}q^{n+\lambda}}{1-\vartheta^{-1}q^{n+\lambda}}  \nonumber\\
  & & +\frac{(-1)^m}{(m-1)!}\sum_{n\geq1} \frac{(n-\lambda)^{m-1}\vartheta q^{n-\lambda}}{1-\vartheta q^{n-\lambda}},
  \label{eq:app-twisted-Eisenstein}
  \eea
where $B_m(\lambda)$ is the Bernoulli polynomial. The prime omits $n=0$ when $\varphi=\vartheta=+1$. The definition applies to both even and odd weights. For $\varphi=\vartheta=+1$, the series $\mathbb E_m$ reduce to the ordinary Eisenstein series and vanish for odd $m\geq3$, whereas nontrivial twists can give nonzero odd-weight series. Explicit appearances of $\mathbb E_3$ in flavored modular differential equations can be found in \cite{ZhengPanWang:2022}. For example, with $\xi=e^{2\pi i/3}$,
  \bea
  \mathbb E_3 \left[\begin{smallmatrix}+1\\\xi\end{smallmatrix}\right](\tau)
  = \frac12\sum_{n\geq1}n^2 \left( \frac{\xi^{-1}q^n}{1-\xi^{-1}q^n} -\frac{\xi q^n}{1-\xi q^n} \right)
  = -\frac{i\sqrt3}{2}q+O(q^2).
  \eea
For the first characteristic $\varphi=-1$ (equivalently, $\lambda=\frac12$), the definition \eqref{eq:app-twisted-Eisenstein} implies the inversion identity
  \bea
  \mathbb E_m\left[\begin{smallmatrix}-1\\\vartheta^{-1}\end{smallmatrix}\right](\tau)
  &=&(-1)^m\,
  \mathbb E_m\left[\begin{smallmatrix}-1\\\vartheta\end{smallmatrix}\right](\tau).
  \label{twistedEinversion}
  \eea
Indeed, reindexing $n\mapsto n+1$ in the second sum makes the two sums exchange under $\vartheta\leftrightarrow\vartheta^{-1}$. The Bernoulli term is compatible with this identity because $B_m(\frac12)=0$ for odd $m$. This property is used in Appendix~\ref{app:SYMtriality}.

The combinations entering the second order MLDEs are
  \bea
  \Theta_{(r,s)}(\tau)
  &=& \theta_2(\tau)^{4r}\theta_3(\tau)^{4s} + \theta_3(\tau)^{4r}\theta_2(\tau)^{4s}. \nonumber \\
  \widetilde{\Theta}_{(r,s)}(\tau)
  &=& (-1)^{r+s} \left( \theta_4(\tau)^{4r}\theta_3(\tau)^{4s} + \theta_3(\tau)^{4r}\theta_4(\tau)^{4s} \right).
  \label{eq:app-theta-combination}
  \eea
The vector space of weight-$2k$ modular forms for $\Gamma_0(2)$ is spanned by these combinations
  \bea
  M_{2k}(\Gamma_0(2)) = {\rm Span}\{ \widetilde{\Theta}_{r,s}(\tau)|r+s=k \}.
  \eea

\section{\texorpdfstring{Evaluation of twined characters from the BRST construction}{Evaluation of twined characters from the BRST construction}}
\label{app:BRST}

In this appendix we evaluate the BRST representations of the twined characters \eqref{eq:general-rank-CT} at $N=2,3,4$ and obtain their closed form expressions. We use a common determinant representation and recursive Kronecker summation. We initially keep $\omega$ generic before specializing it to the roots of unity. 

Let us define $A=s\sqrt q$, $\theta(x)=\theta(x;q)$. The general-rank integral \eqref{eq:general-rank-CT} is
  \bea
  \chi_N(q;s,\omega)
  &=&\frac{(q;q)_\infty^{2N}}
  {N!\,\theta(A)^{N-1}(\omega q;q)_\infty(q/\omega;q)_\infty}
  \nonumber\\
  &&\times\oint\prod_{i=1}^N\frac{dz_i}{2\pi i z_i}
  \prod_{i=1}^N \frac{\theta(\omega \sqrt{q}z_i)}{\theta(\sqrt{q}z_i)} \prod_{i\neq j} \frac{\theta(z_i/z_j)}{\theta(A z_i/z_j)},
  \label{eq:app-general-BRST-integral}
  \eea
where each contour is the unit circle. We will first rewrite this integral formula as a sum of principal minors. Let $p$ be a generic auxiliary parameter and define
  \bea
  W(z) = \frac{\theta(\omega \sqrt{q}z)}{\theta(\sqrt{q}z)}, ~~~~
  R(z)=\frac{\theta(pAz)}{\theta(p)\theta(Az)}.
  \label{RP}
  \eea
The last factor in \eqref{eq:app-general-BRST-integral} is written by using the Frobenius elliptic Cauchy determinant identity \cite{Rosengren:2016elliptic} as
  \bea
  \prod_{i\ne j}\frac{\theta(z_i/z_j)}{\theta(Az_i/z_j)}
  &=& \frac{A^{-N(N-1)/2}\theta(p)\theta(A)^N}{\theta(pA^N)} \det_{1\leq i,j\leq N}R(z_j/z_i).
  \eea
To evaluate the integral, we introduce the Kronecker function,
  \bea
  \mathcal K(X,Y) = \frac{(q;q)_\infty^2\theta(XY)}{\theta(X)\theta(Y)} = \sum_{n\in\mathbb Z}\frac{X^n}{1-Yq^n},
  \label{eq:app-Kronecker-sum}
  \eea
where the last equality is the bilateral Kronecker summation identity for $|q|<|X|<1$. Applying this identity to $R(z)$ and $W(z)$ gives $R(z)=\sum_{n\in\mathbb Z}r_n z^n$ and $W(z)=\sum_{n\in\mathbb Z}w_n z^n$ where 
  \bea
  r_n = \frac{A^n}{(q;q)_\infty^2(1-pq^n)},~~~
  w_n=\frac{J_\omega(1-\omega)q^{n/2}}{1-\omega q^n},~~~~
  J_\omega=\frac{(\omega q;q)_\infty(q/\omega;q)_\infty}{(q;q)_\infty^2}.
  \eea
Here the fugacities are generic. By expanding the elliptic determinant by the Cauchy--Binet identity and integrating the Laurent modes on the unit circles, we obtain
  \bea
  \chi_N(q;s,\omega)
  &=& \frac{A^{-N(N-1)/2}(q;q)_\infty^{2N}\theta(p)\theta(A)}{N! \theta(pA^N)(\omega q;q)_\infty(q/\omega;q)_\infty} \sum_{n_1,\ldots,n_N\in\mathbb Z} \det_{i,j} M_{n_i n_j},
  \label{eq:app-general-principal-minors}
  \eea
and the matrix element is $M_{nm} = r_n w_{n-m}$. In the untwined limit $\omega=1$, the auxiliary bosonic and fermionic contributions in \eqref{eq:N4-general-BRST} cancel, and $w_n$ tends to $\delta_{n0}$. After division by the $U(1)$ factor, one recovers the untwined Fermi-gas formalism of \cite{BourdierDrukkerFelix:2015,HatsudaOkazaki:2022}.

Let us now reduce the number of the sums in \eqref{eq:app-general-principal-minors}. By using the ordinary Cauchy determinant identity the summand leads to  
  \bea
  \det_{i,j}M_{n_i n_j} = \frac{J_\omega^N}{(q;q)_\infty^{2N}}\prod_{i=1}^N\frac{A^{n_i}}{1-pq^{n_i}} \prod_{i<j}H(q^{n_i-n_j}).
  \eea
where
  \bea
  H(x)
  &=& \frac{(1-x)^2}{(1-\omega x)(1-\omega^{-1}x)}.
  \eea 
To evaluate the sum in \eqref{eq:app-general-principal-minors} recursively, we define
  \bea
  \mathfrak S_m[U]
  &=& \frac{1}{m!}\sum_{n_1,\ldots,n_m\in\mathbb Z} A^{\sum_i n_i}
  \prod_i U(q^{n_i})\prod_{i<j}H(q^{n_i-n_j}),
  \qquad \mathfrak S_0[U]=1,
  \eea
where $U(x)=\sum_a C_a/(1-x/a)$ is a rational function with simple poles at $a\notin q^{\mathbb Z}$. We assume that $a/b\notin q^{\mathbb Z}$ for any two distinct poles $a,b$.

Since $H(1)=0$, only distinct indices contribute. We write $n_i=n+d_i$ with $d_1=0$ and first sum over the common shift $n$. For $1\leq m\leq N$ and $|q|^{1/N}<|A|<1$, partial fraction decomposition in $q^n$ and \eqref{eq:app-Kronecker-sum} give
  \bea
  \sum_{n\in\mathbb Z} A^{mn}\prod_{i=1}^m U(q^{n+d_i})
  &=& \sum_{i=1}^m\sum_a C_a\mathcal K(A^m,q^{d_i}/a)
  \prod_{j\ne i}U(aq^{d_j-d_i}).
  \eea
By quasi-periodicity, $\mathcal K(A^m,q^{d_i}/a)=A^{-md_i}\mathcal K(A^m,a^{-1})$, so the remaining power of $A$ is $A^{\sum_j(d_j-d_i)}$. Using $d_j-d_i$ as the relative indices and relabeling $i$ as $1$ leaves the product of $H$ factors unchanged since $H(x)=H(x^{-1})$. Thus the $m$ terms contribute equally, and the factor $m$ reduces $1/m!$ to $1/(m-1)!$. We obtain
  \bea
  \mathfrak S_m[U]
  &=& \sum_a C_a\mathcal K(A^m,a^{-1})\mathfrak S_{m-1}[U_a],
  \qquad U_a(x)=U(ax)H(x).
  \label{eq:app-Kronecker-recursion}
  \eea
The double zero of $H(x)$ at $x=1$ cancels the simple pole of $U(ax)$ and leaves $U_a(1)=0$. Thus, the remaining indices can be summed over all of $\mathbb Z$. For generic $\omega$, the pole conditions hold at every step needed below.

For the sum in \eqref{eq:app-general-principal-minors}, we take $U(x)=1/(1-px)$. Its only pole is at $a=p^{-1}$ with $C_a=1$, so \eqref{eq:app-Kronecker-recursion} gives
  \bea
  \mathfrak S_N[U]
  &=& \mathcal K(A^N,p)\mathfrak S_{N-1}[F],
  \qquad F(x)=U_{p^{-1}}(x)=\frac{H(x)}{1-x}.
  \eea
By \eqref{eq:app-Kronecker-sum}, the factor $\mathcal K(A^N,p)$ cancels the $p$ dependence of the prefactor in \eqref{eq:app-general-principal-minors}. This yields
  \bea
  \chi_N(q;s,\omega)
  &=& \frac{J_\omega^{N-1}\theta(A)}{A^{N(N-1)/2}\theta(A^N)}\mathfrak S_{N-1}[F].
  \label{eq:app-general-bilateral}
  \eea
The result extends meromorphically to $|q|<|A|<1$.

\paragraph{$N=2$ case.}
The poles of $F$ are $r=\omega^{\pm1}$, with $C_r=1/(1+r)$. With $m=1$, \eqref{eq:app-Kronecker-recursion} gives $\mathfrak S_1[F]=\sum_r\mathcal K(A,r^{-1})/(1+r)$, or explicitly
  \bea
  \mathfrak S_1[F]
   =     \frac{(q;q)_\infty^2}{\theta(A)} \left( \frac{\theta(A\omega^{-1})}{(1+\omega)\theta(\omega^{-1})}+ \frac{\theta(A\omega)}{(1+\omega^{-1})\theta(\omega)}\right).
  \eea
By substituting this into \eqref{eq:app-general-bilateral}, we recover \eqref{eq:newA1twined}
  \bea
  \chi_2(q;s,\omega)
  &=& \frac{\theta(A/\omega)-\theta(\omega A)}{A(\omega-\omega^{-1})\theta(A^2)}.
  \label{eq:app-SU2-BRST-closed}
  \eea
The identity extends by analytic continuation.

For $\omega=i$, the Jacobi triple product identity leaves only odd summation indices in the difference of the two theta functions, giving
  \bea
  \frac{(q;q)_\infty}{2iA}\left[\theta(-iA;q)-\theta(iA;q)\right]
  &=&\sum_{n\in\mathbb Z}(-1)^n A^{2n}q^{2n^2+n} = (q^4;q^4)_\infty\theta(q^3 A^2;q^4),
  \eea
where the second equality follows from the Jacobi triple product with nome $q^4$. By substituting this into \eqref{eq:app-SU2-BRST-closed} and using $A=s\sqrt q$, we obtain \eqref{A1dualitytwine}.

For $\omega=e^{\pi i/3}$, again the Jacobi triple product identity leads to the summation indices congruent to $1$ and $-1$ modulo $3$:
  \bea
  \frac{(q;q)_\infty}{A(\omega-\omega^{-1})}
  \left[\theta(A/\omega;q)-\theta(\omega A;q)\right]
  &=&\sum_{n\in\mathbb Z}s^{3n}q^{\frac92 n^2+3n}(1-sq^{3n+3/2}).
  \eea
We evaluate this sum by the quintuple product identity
  \bea
  \sum_{n\in\mathbb Z}p^{n(3n-1)/2}z^{3n}(1-zp^n)
  &=&(p;p)_\infty\theta(z;p)\theta(pz^2;p^2),
  \eea
with $p=q^3$ and $z=sq^{3/2}=qA$. We thus obtain \eqref{eq:N4-triality-unrefined-closed}. The flavored twined characters for the two defects are given by setting  $s=a\omega^\zeta$. 

\paragraph{$N=3$ case.}
Let us evaluate $\mathfrak S_2[F]$. We define $K_j(y)=\mathcal K(A^j,y)$ and $\sigma=\omega+\omega^{-1}$. The sum over $r$ runs over $\omega$ and $\omega^{-1}$. The partial fraction decomposition
  \bea
  F_r(x)=F(rx)H(x)
  &=&\frac{1-x}{(1-r^2x)(1-x/r)}
  =\frac{1}{1+\sigma}\left(\frac{r^{-1}}{1-x/r}+\frac{1+r}{1-r^2x}\right)
  \label{eq:app-Kronecker-weights}
  \eea
and the recursion \eqref{eq:app-Kronecker-recursion} give
  \bea
  (1+\sigma)\mathfrak S_2[F]
  &=&\sum_r K_2(r^{-1})\left(\frac{K_1(r^{-1})}{r(1+r)}+K_1(r^2)\right).
  \eea
The Fay identity \cite{Matthes:2019Kronecker} reads
  \bea
  K_j(u)K_\ell(v)
  &=&K_{j+\ell}(u)K_\ell(v/u)+K_{j+\ell}(v)K_j(u/v).
  \label{eq:app-Kronecker-Fay}
  \eea
For $j=\ell=1$ and $(u,v)=(\omega,\omega^{-1})$, this identity evaluates the terms containing $K_1(r^2)$. We obtain
  \bea
  (1+\sigma)\mathfrak S_2[F]
  &=&K_1(\omega)K_1(\omega^{-1})+\sum_r\frac{K_1(r^{-1})K_2(r^{-1})}{r(1+r)}.
  \label{eq:N4-SU3-finite-K}
  \eea

For $\omega=e^{2\pi i/k}$ with $k=4,6$, substituting \eqref{eq:N4-SU3-finite-K} into \eqref{eq:app-general-bilateral} gives
  \bea
  \chi_3(q;s,\omega)
  &=&-\frac{\mathcal C(A,\omega)}{2(1+\omega)A^3\theta(A)\theta(A^2)\theta(A^3)},\\
  \mathcal C(A,\omega)&=&\theta(A)\theta(A/\omega)\theta(A^2/\omega)
  +\omega\theta(A)\theta(A\omega)\theta(A^2\omega)-(1+\omega)\theta(A\omega)\theta(A/\omega)\theta(A^2).
  \nonumber
  \eea
By using $\theta(q^n/x)=(-1)^{n+1}q^{-n(n-1)/2}x^{n-1}\theta(x)$, we find that $\mathcal C(A,\omega)$ vanishes at $A=q^n$, at $A^2=q^n$ with $\omega^{3(n-1)}=1$, and at $A^3=q^n$ with $n\equiv1,2\pmod k$. These points include all zeros of the corresponding product $P_\omega(A)$ given by
  \bea
  P_i(A)&=&\theta(A;q^4)\theta(q^3A;q^4)
  \theta(q^3A^2;q^4)\theta(q^2A^3;q^4)\theta(q^3A^3;q^4),
  \nonumber\\
  P_{e^{\pi i/3}}(A)&=&\theta(A)\theta(qA^2;q^2)
  \theta(q^4A^3;q^6)\theta(q^5A^3;q^6).
  \eea
All zeros of each product are simple. Under $A\mapsto q^k A$, both $\mathcal C(A,\omega)$ and $A^3P_\omega(A)$ acquire the factor $q^{2k-3k^2}A^{-6k}$. Their ratio is therefore holomorphic on the compact torus $\mathbb C^\times/q^{k\mathbb Z}$ and thus constant.

We use $\theta(x;q)=\prod_{j=0}^{k-1}\theta(q^jx;q^k)$ to cancel $P_\omega(A)$ against factors in the denominator of $\chi_3$. Evaluating at $A=\omega^{-1}$, where $\chi_3=-\omega^3/[2(1+\omega)]$, fixes the normalization and gives \eqref{eq:N4-SU3-flavored-d} and \eqref{eq:N4-SU3-flavored-tr}.

\paragraph{$N=4$ case.}
To evaluate $\mathfrak S_3[F]$, we expand $F_r(rx)H(x)$ and $F_r(r^{-2}x)H(x)$ in partial fractions and apply \eqref{eq:app-Kronecker-recursion}. We use \eqref{eq:app-Kronecker-Fay} for $j=\ell=1$ and $(u,v)=(r^2,r^{-1})$ and for $j=2, \ell=1$ and $(u,v)=(r,r^{-1})$, and then obtain
  \bea
  \sigma(1+\sigma)(2+\sigma)\mathfrak S_3[F]
  &=&\sum_r\frac{K_1(r^{-1})K_2(r^{-1})}{r}
  \left[\frac{K_3(r^{-1})}{r^2}+(1+\sigma)K_1(r)\right]\nonumber\\
  &&{}+\sigma\sum_r K_1(r^{-1})K_2(r^2)K_3(r^{-1}).
  \label{eq:app-SU4-finite-K}
  \eea
For the second sum, we factor out $K_1(\omega)K_1(\omega^{-1})$ and use
\[
 \sum_r\frac{K_2(r^2)K_3(r^{-1})}{K_1(r)}
 =\frac{A(q;q)_\infty^2\theta(A)\theta(A^4)}{\theta(A^2)^2\theta(A^3)}.
\]
Indeed, the sum is elliptic in $\omega$. The zeros of $K_1(r)$ cancel against zeros of $K_2(r^2)$, and the possible simple poles at $r^2\in q^{\mathbb Z}$ cancel between the two terms. The sum is thus constant in $\omega$, and evaluation at $\omega=A^3$ gives the right-hand side.

By substituting \eqref{eq:app-SU4-finite-K} into \eqref{eq:app-general-bilateral} with $A=s\sqrt q$ and using $\theta(\omega)=(1-\omega)(q;q)_\infty^2J_\omega$, $\theta(qx)=-x^{-1}\theta(x)$ and $\theta(\sqrt q/x)=\theta(\sqrt q\,x)$, we find
  \bea
  q^2\chi_4(q;s,\omega)=\frac{s^3(q;q)_\infty^2 J_\omega\,\theta(\omega s\sqrt q)\theta(\omega\sqrt q/s)\,\Phi(s)}{(\sigma^2-4)\sigma(1+\sigma)\,\theta(s^2)\theta(s^4)\theta(s^3\sqrt q)},
  \label{eq:app-SU4-Phi}
  \eea
where
  \bea
  \Phi(s)=\sum_{a=s,s^{-1}}\frac{\theta(\omega a^2)}{a\theta(\omega)}\left[\frac{\theta(\omega a^3\sqrt q)}{\theta(\omega\sqrt q/a)}-(1+\sigma)\frac{\theta(a^3\sqrt q)}{\theta(a\sqrt q)}\right]+\sigma\frac{\theta(s^4)}{s\theta(s^2)}.
  \eea
To get the unflavored expression, we then take $s\to\omega$ at generic $\omega$ and $s\to1$ (corresponding to $\zeta=1$ and $\zeta=0$ respectively). For generic $\omega$, we can set $s=\omega$ directly in \eqref{eq:app-SU4-Phi}, whereas the limit $s\to1$ requires a second-order expansion. To evaluate the latter, we introduce
  \bea
  b(\omega)=\omega\partial_\omega\log\theta(\omega)-\tfrac12,\qquad
  h(\omega)=\omega\partial_\omega\log\theta(\omega\sqrt q).
  \eea
We write $b'(u)=u\partial_u b(u)$ and similarly for $h$, suppressing the argument $\omega$. We use the Weierstrass addition formula
  \bea
  [b(u)+b(v)-b(uv)]^2=\frac{E_2}{4}-b'(u)-b'(v)-b'(uv).
  \label{eq:app-SU4-addition}
  \eea
Indeed, the difference of the two sides is elliptic in $u$ with no poles and vanishes at $u=1$ by $b(e^x)=x^{-1}+E_2x/12+O(x^3)$. Since $\Phi(s)=\Phi(s^{-1})$ and $\Phi(1)=0$, the double zero of the denominator in \eqref{eq:app-SU4-Phi} at $s=1$ cancels. We expand at $s=e^\epsilon$ through order $\epsilon^2$, by using $\theta(s^4)/(s\theta(s^2))=2+E_2\epsilon^2+O(\epsilon^4)$ and
$b'+h'+h'(1)=E_2/4-(b-h)^2$ from \eqref{eq:app-SU4-addition} at $(u,v)=(\omega,\sqrt q)$. Thus the two limits are
  \begin{align}
  q^2\chi_4(q;1,\omega)
  &=\frac{J_\omega\theta(\omega\sqrt q)^2}{2(4-\sigma^2)(1+\sigma)(q;q)_\infty^2\theta(\sqrt q)}
  \nonumber\\[-2pt]
  &\quad\times\left[h(h+4b)-\frac{\sigma+2}{\sigma}
  \bigl(h'+2h(h+b)-h'(1)\bigr)\right],
  \label{eq:app-SU4-both0}\\
  q^2\chi_4(q;\omega,\omega)
  &=\frac{J_\omega\theta(\sqrt q)\theta(\omega^2\sqrt q)}
  {(4-\sigma^2)^2(1+\sigma)(q;q)_\infty^2J_{\omega^2}J_{\omega^4}\theta(\omega^3\sqrt q)}
  \frac{\Phi(\omega)}{\sigma^2}.
  \label{eq:app-SU4-both1}
  \end{align}

Let us consider $\omega=i$. With $H_j$ as in section~\ref{subsec:N4-SU4}, the theta derivative identities at $\omega=i$ give $b=-iH_3/2$, $h=-iH_2/2$ and
  \bea
  b'=D_q\log H_2,\qquad h'=D_q\log H_3,\qquad
  h'(1)=D_q\log H_4-\frac{H_2H_3}{2}.
  \eea
Since the original integral \eqref{eq:app-general-BRST-integral} is regular at $\omega=i$, the apparent pole at $\sigma=0$ in \eqref{eq:app-SU4-both0} must be removable. Therefore $h'+2h(h+b)-h'(1)=0$ at $\omega=i$. Using the heat equation $h''=2D_q h-2hh'$ and $\omega\partial_\omega\sigma|_{\omega=i}=2i$, we find
  \bea
  \lim_{\omega\to i}\frac{\sigma+2}{\sigma}\bigl(h'+2h(h+b)-h'(1)\bigr) = -\frac{H_3+3H_2}{3}D_q\log\!\big[H_3(H_3+3H_2)^2\big].
  \eea
Likewise, $\Phi(\omega)$ in \eqref{eq:app-SU4-both1} vanishes to at least second order at $\omega=i$. By differentiating twice, we obtain
  \bea
  \lim_{\omega\to i}\frac{\Phi(\omega)}{\sigma^2} = -\frac18\left.\left(\omega\frac{d}{d\omega}\right)^2\Phi(\omega)\right|_{\omega=i} = H_4-H_3-2D_q\log H_4.
  \eea
By substituting these limits into \eqref{eq:app-SU4-both0} and \eqref{eq:app-SU4-both1} and restoring $q^{15/8}$ we get \eqref{eq:N4-SU4-duality}.

For $\omega=e^{\pi i/3}$, we have $\sigma=\omega+\omega^{-1}=1$. To evaluate \eqref{eq:app-SU4-both0}, we note that the bracket reduces to
  \bea
  3\bigl(h'(1)-h'\bigr)-h(5h+2b)=-\bigl[b-3b(\omega^2)\bigr]^2.
  \label{eq:app-SU4-square}
  \eea
which is obtained by using the addition formula \eqref{eq:app-SU4-addition}. Since $-\omega=\omega^{-2}$, the logarithmic derivative of $\theta(x;q)\theta(-x;q)=\theta(x^2;q^2)$ gives
  \bea
  \frac{b-3b(\omega^2)}{2i\sqrt3}
  &=& \left.\frac{1}{i\sqrt3}\,x\partial_x\log\frac{\theta(x;q^2)}{\theta(x;q)}\right|_{x=\omega^2} = \sum_{\substack{m\ge1\\m\ {\rm odd}}}\frac{q^m-q^{2m}}{1-q^{3m}} = \sum_{n\in\mathbb Z}
  \frac{q^{3n+1}}{1-q^{6n+2}} \nonumber \\
  &=&q\,\frac{(q^6;q^6)_\infty^2\theta(q^5;q^6)}{\theta(q^2;q^6)\theta(q^3;q^6)} .
  \eea
The last equality follows from the Kronecker identity.

For \eqref{eq:app-SU4-both1} the product formula gives
  \bea
  \frac{\theta(\omega\sqrt q)\theta(\omega^2\sqrt q)}{\theta(\sqrt q)\theta(-\sqrt q)}=\frac{J_{-1}}{J_\omega}, \qquad
  \Phi(\omega)=2\frac{\theta(-\sqrt q)}{\theta(\omega\sqrt q)}\left(\frac{J_{-1}}{J_\omega}-1\right)^2.
  \eea
Also, the Jacobi triple product identity gives
  \bea
  (q;q)_\infty^3(J_{-1}-J_\omega)=3q\sum_{j\ge0}q^{9j(j+1)/2}=3q\,\frac{(q^{18};q^{18})_\infty^2}{(q^9;q^9)_\infty}.
  \label{eq:app-SU4-cubic}
  \eea
By inserting these in \eqref{eq:app-SU4-both0} and \eqref{eq:app-SU4-both1} and restoring $q^{15/8}$ we obtain \eqref{eq:N4-SU4-triality}.

\section{Twined Zhu recursion and MLDEs}
\label{app:twined-zhu}
We apply the Zhu recursion with automorphism insertions to the weight-four null relations of the small $\mathcal N=4$ VOA $\mathcal V(A_1)$ and $L_{-2}(D_4)$. We here follow the conventions of appendix B of \cite{BeemRastelli:2018}, and our twisted Eisenstein series are defined in \eqref{eq:app-twisted-Eisenstein}.

Let $g$ be a finite-order automorphism of a VOA $V$ and $a \in V$ a state of conformal weight $h_a$ and parity $p(a)$, satisfying $g a=\lambda_a a$. In this paper, we deal with the VOAs where all the states have $h_a \in \frac12 \mathbb{Z}_{\geq 0}$. We assume the spin--statistics relation $(-1)^{p(a)}=e^{2\pi i h_a}$, so that states of integral (half-integral) conformal weight are bosonic (fermionic). For a state $a$ of integral conformal weight, we define the one-point $g$-twined function on a torus: 
  \bea
  \mathscr Z_g(a;\tau)
   =  {\rm STr}_{V} \bigl(o(a)gq^{L_0-\frac{c_{2d}}{24}}\bigr),
  \label{StrV}
  \eea
where $o(a)$ is a zero mode of the corresponding vertex operator $Y(a,z)$. When $a$ is the vacuum state this is the vacuum character 
  \bea
  \hat\chi_{V,g}(\tau) = \mathscr Z_g(|0\rangle;\tau).
  \label{eq:app-duality-trace}
  \eea
For a state of half-integral conformal weight, the zero mode is absent in the NS sector, and hence the corresponding one-point function vanishes.

To formulate the Zhu recursion for torus one-point functions, it is convenient to introduce the local coordinate transformation $w=f(z)=e^z-1$, where $z$ is the cylinder coordinate. For a state $a$ of conformal weight $h_a$, we define the square-bracket vertex operator by
  \bea
  Y[a,z]
  &=&(f'(z))^{h_a}Y(a,f(z)) = e^{zh_a}Y(a,e^z-1) \nonumber\\
  &=& \sum_{n\in\mathbb Z}a_{[-h_a-n]}z^n.
  \eea
These square-bracket modes are linear combinations of the ordinary modes as $a_{[n]}=\sum_{j\ge n}c(j,n,h_a)a_j$. When $a$ is a primary state, the coordinate transformation is implemented by an operator $U_f$ constructed from the positive Virasoro modes, such that $U_fY(a,z)U_f^{-1} =(f'(z))^{h_a}Y(a,f(z))$. Thus, $a_{[n]}=U_fa_nU_f^{-1}$. Since $U_f$ is independent of $a$, the commutation relations are preserved under this simultaneous change of the modes. The stress tensor is an exception because it is not Virasoro primary. Its transformation contains a Schwarzian derivative, giving the correction
  \bea
  L_{[n]} =\sum_{j\ge n}c(j,n,2)L_j -\frac{c_{2d}}{24}\delta_{n,-2}.
  \eea
With this correction, the square-bracket Virasoro generators satisfy the same Virasoro algebra as the ordinary modes. Furthermore, since $U_f|0\rangle=|0\rangle$, null relations in the vacuum module expressed in terms of primary generators and Virasoro modes remain valid upon replacing the ordinary modes by their square-bracket counterparts, with the above correction for the Virasoro generators.

We start from the $g$-twined version of the Zhu recursion for a state $A$ of conformal weight $h_A$ and $g$-eigenvalue $\lambda_A$,
  \bea
  \mathscr Z_g\bigl(A_{[-h_A]}b\bigr)
  &=&\mathcal B_g(A,b) + \sum_{m\ge1}\mathbb E_m \left[\begin{smallmatrix}e^{2\pi i h_A}\\\lambda_A\end{smallmatrix}\right] \mathscr Z_g\bigl(A_{[-h_A+m]}b\bigr),
  \label{Zhurecursion1}
  \eea
where $\mathcal B_g(A,b)={\rm STr}_{V}(o(A)o(b)gq^{L_0-c_{2d}/24})$ denotes the possible zero-mode contribution. For $A$ with nontrivial $\lambda_A$, or half-integral-weight $A$ in the NS sector, this zero-mode term is absent. The appearance of the twined Eisenstein series can be seen by moving the insertion $A$ around the trace which produces the eigenvalue $\lambda_A^{\pm1}$ and the first characteristic $e^{2\pi i h_A}=-1$ for fermionic states. To obtain the descendant recursion, we set $A=L_{[-1]}^n a$ with $n\ge1$, so that $h_A=h_a+n$ and $\lambda_A=\lambda_a$. The square-bracket translation property $Y[L_{[-1]}a,z]=\partial_zY[a,z]$ implies $A_{[-h_A]}= n!\,a_{[-h_a-n]}$ and
  \bea
  A_{[-h_A+m]}= (-1)^n n!\binom{m-1}{n} a_{[-h_a-n+m]}\qquad(m\ge n+1),
  \eea
while $A_{[-h_A+m]}=0$ for $1\le m\le n$. Moreover, $o(A)=0$, since the ordinary zero mode of a square-bracket derivative vanishes, which leads to $\mathcal B_g(A,b)=0$. By dividing by $n!$, we obtain the descendant recursion
  \bea
  \mathscr Z_g\bigl(a_{[-h_a-n]}b\bigr)
  &=&(-1)^n\sum_{m\ge n+1}\binom{m-1}{n}\mathbb E_m
  \left[\begin{smallmatrix}e^{2\pi i h_a}\\\lambda_a\end{smallmatrix}\right]
  \mathscr Z_g\bigl(a_{[-h_a-n+m]}b\bigr),~~~ n\ge1.
  \label{Zhurecursion2}
  \eea
The sum includes odd weights $m$. The odd-weight terms can contribute when the eigenvalues of $g$ are non-real, as for the triality defect.

\subsection{MLDEs for $\mathcal{N}=4$ $SU(2)$ SYM}
\label{app:SYMduality}
The singular OPEs of the small $\mathcal N=4$ algebra generators are
  \bea
  T(z)T(w)
  &\sim& \frac{\frac{c_{2d}}{2}}{(z-w)^4}+\frac{2T(w)}{(z-w)^2} +\frac{\partial T(w)}{z-w}, \nonumber\\
  J^A(z)J^B(w)
  &\sim& \frac{\frac{c_{2d}}{12} \kappa^{AB}}{(z-w)^2} +\frac{f^{AB}{}_{C}J^C(w)}{z-w}, \nonumber\\
  J^A(z)G^\alpha(w)
  &\sim& \frac{(\sigma^A)^\alpha{}_\beta G^\beta(w)}{z-w}, \nonumber\\
  J^A(z)\widetilde G^\alpha(w)
  &\sim& \frac{(\sigma^A)^\alpha{}_\beta \widetilde G^\beta(w)}{z-w}, \nonumber\\
  G^\alpha(z)\widetilde G^\beta(w)
  &\sim& \frac{\frac{c_{2d}}{3} \varepsilon^{\alpha\beta}}{(z-w)^3} -\frac{4(\sigma_A)^{\alpha\beta}J^A(w)}{(z-w)^2} +\frac{\varepsilon^{\alpha\beta}T(w) -2(\sigma_A)^{\alpha\beta}\partial J^A(w)}{z-w}.
  \label{eq:N4-small-algebra-OPE}
  \eea
The weight-$4$ null relation which we will use is\footnote{For the coefficients, see footnote 3 in the main text.}
  \bea
  \mathcal N_T 
  &=& \biggl[ L_{[-2]}^2 +\frac12\varepsilon_{\alpha\beta} \bigl( \widetilde G^\alpha_{[-5/2]}G^\beta_{[-3/2]} -G^\alpha_{[-5/2]}\widetilde G^\beta_{[-3/2]} \bigr) -\kappa_{AB}J^A_{[-2]}J^B_{[-2]} -L_{[-4]} \biggr]|0\rangle=0. \nonumber \\ & &
  \label{eq:app-duality-null}
  \eea

\paragraph{Duality defects.}
Let us first note that the actions of $g^d_1=i^{2r+j}$ and $g^d_0=i^{2r}$ for $\zeta=1$ and $\zeta=0$ on the generators are
  \bea
  g_1^d:\quad
  &(J^3,J^\pm)& \mapsto ~~~(J^3,-J^\pm), \nonumber\\
  &(G^+,G^-,\widetilde G^+,\widetilde G^-)& \mapsto ~~~(-G^+,G^-,\widetilde G^+,-\widetilde G^-), \nonumber\\
  g_0^d:\quad
  &(J^3,J^\pm)& \mapsto ~~~(J^3,J^\pm), \nonumber\\
  &(G^\pm,\widetilde G^\pm)& \mapsto ~~~ (iG^\pm,-i\widetilde G^\pm).
  \label{eq:app-duality-eigenvalues}
  \eea
We insert the null state into the character and use the condition $\mathscr{Z}_{g_\zeta}(\mathcal N_T)=0$. Each term in the left hand side is calculated as follows. 
\begin{itemize}
\item 
  For the first term we use the recursion \eqref{Zhurecursion1} with $A=b=L_{[-2]}|0\rangle$. This produces 
  \bea
  \mathscr Z_{g_\zeta}(L_{[-2]}^2|0\rangle)
  &=& \left( D_q^{(2)}+\frac{c_{2d}}2\mathbb E_4\right) \hat\chi_{2,{\rm d}}^{(\zeta)}(\tau,1) 
  =\left(D_q^{(2)} - \frac92\mathbb E_4 \right) \hat\chi_{2,{\rm d}}^{(\zeta)}(\tau,1).
  \label{eq:app-duality-T-contribution}
  \eea
  Since the Virasoro generators have a trivial $g$-eigenvalue, we get the untwisted Eisenstein series. The last term gives $L_{[-4]}|0\rangle =\frac12 L_{[-1]}^2L_{[-2]}|0\rangle$, but for any state $a$, $o(L_{[-1]} a)=0$. Thus, we have $\mathscr Z_{g_\zeta}(L_{[-4]}|0\rangle)=0$. 
  
\item 
  The supercurrents have weight $h_G=3/2$. For the supercurrent bilinear terms we apply \eqref{Zhurecursion2} with $n=1$ and $(a,b)=(\tilde{G}^\alpha_{[-\frac{3}{2}]}|0\rangle, G^\beta_{[-\frac{3}{2}]}|0\rangle)$ and $(G^\alpha_{[-\frac{3}{2}]}|0\rangle, \tilde{G}^\beta_{[-\frac{3}{2}]}|0\rangle)$, and get terms with the twisted Eisenstein series of weight $2$, $3$ and $4$. The weight-$2$ terms are calculated as
  $- \left( \mathbb{E}_2 \left[ \begin{smallmatrix} -1 \\ \mu \end{smallmatrix}\right] +\mathbb{E}_2 \left[\begin{smallmatrix}-1 \\ -\mu \end{smallmatrix} \right] \right) D_q \hat\chi_{2,{\rm d}}^{(\zeta)}(\tau,1)$, where $\mu=1$ for $\zeta=1$ and $\mu=i$ for $\zeta=0$. The weight-$3$ terms vanish simply because for $\zeta=1$, the twisted Eisenstein series $\mathbb{E}_3 \left[ \begin{smallmatrix} -1 \\ \pm1 \end{smallmatrix}\right]$ vanishes, and for $\zeta=0$, $\varepsilon_{\alpha \beta} \sigma_A^{\alpha \beta}=0$. The weight-$4$ terms are calculated as
  $9 \left( \mathbb{E}_4 \left[ \begin{smallmatrix} -1 \\ \mu \end{smallmatrix}\right] +\mathbb{E}_4 \left[\begin{smallmatrix}-1 \\ -\mu \end{smallmatrix} \right] \right) \hat\chi_{2,{\rm d}}^{(\zeta)}(\tau,1)$.

\item 
  The $\mathfrak{sl}(2)$ currents have weight $h_J=1$. For the current bilinear term we apply \eqref{Zhurecursion2} with $n=1$ and $a=J^A_{[-1]}|0\rangle$ and $b=J^B_{[-2]}|0\rangle$. Again this gives terms with the twisted Eisenstein series of weight $2$, $3$ and $4$. The weight-$2$ and -$3$ terms vanish because $o(L_{[-1]} a)=0$ for any $a$ and $\mathbb{E}_3 \left[ \begin{smallmatrix} 1 \\ \pm1 \end{smallmatrix}\right]$ vanishes respectively. The remaining term is of weight-$4$, 
  $- \frac{9}{2} \left( \mathbb{E}_4 + 2 \mathbb{E}_4 \left[ \begin{smallmatrix} 1 \\ -1 \end{smallmatrix}\right] \right) \hat\chi_{2,{\rm d}}^{(\zeta)}(\tau,1)$ for $\zeta=1$, and 
  $- \frac{27}{2}  \mathbb{E}_4 \hat\chi_{2,{\rm d}}^{(\zeta)}(\tau,1)$ for $\zeta=0$, where we used $\kappa_{AB}\kappa^{AB}=3$.
\end{itemize}
By collecting these terms, we obtain from $\mathscr Z_{g_\zeta}(\mathcal N_T)=0$ the following modular linear differential equations
  \bea
  \left[ D_q^{(2)}+ A_\zeta D_q + B_\zeta \right] \hat\chi_{2,{\rm d}}^{(\zeta)}(\tau,1)=0,
  \label{eq:app-duality-null-operator}
  \eea
where
  \bea
  A_1
  &=& - \mathbb E_2\left[ \begin{smallmatrix} -1 \\ 1 \end{smallmatrix}\right]-\mathbb E_2\left[ \begin{smallmatrix} -1 \\ -1 \end{smallmatrix}\right],~~~
  B_1
   = 9 \left( \mathbb E_4\left[ \begin{smallmatrix} -1 \\ 1 \end{smallmatrix}\right]+\mathbb E_4\left[ \begin{smallmatrix} -1 \\ -1 \end{smallmatrix}\right] -\mathbb E_4-\mathbb E_4\left[ \begin{smallmatrix} 1 \\ -1 \end{smallmatrix}\right]\right). \\
  A_0
  &=&- \mathbb E_2\left[ \begin{smallmatrix} -1 \\ i \end{smallmatrix}\right]-\mathbb E_2\left[ \begin{smallmatrix} -1 \\ -i \end{smallmatrix}\right],~~~
  B_0
   = 9\left( \mathbb E_4\left[ \begin{smallmatrix} -1 \\ i \end{smallmatrix}\right]+\mathbb E_4\left[ \begin{smallmatrix} -1 \\ -i \end{smallmatrix}\right] -2 \mathbb E_4 \right).
  \label{MLDEdualitycoef}
  \eea
The theta-function identities give
  \bea
  A_1 = - \frac1{24}(\theta_3^4+\theta_4^4) = \frac1{24}\widetilde\Theta_{(0,1)}, ~~~
  B_1 = - \frac3{64}\theta_3^4\theta_4^4 = -\frac3{128}\widetilde\Theta_{(1,1)}.
  \label{eq:app-duality-E-theta}
  \eea
By using \eqref{eq:app-twisted-Eisenstein}, $A_0$ and $B_0$ become
  \bea
  A_0
  =\frac{-E_2(\tau)+4E_2(2\tau)-4E_2(4\tau)}{12},~~~
  B_0
  =\frac{-9E_4(\tau)+10E_4(2\tau)-16E_4(4\tau)}{320}.
  \label{eq:app-duality-zeta0-E-standard}
  \eea
This reproduces \eqref{eq:N4-duality-zeta0-second-order-MLDE}.

\paragraph{Triality defect.}
\label{app:SYMtriality}
We consider the same weight-$4$ null relation \eqref{eq:app-duality-null} as in the duality case, with the insertions $g^{\rm tr}_\zeta=\omega^{2r+\zeta j}$, $\omega=e^{\pi i/3}$ in the character. By writing $\xi=\omega^2=e^{2\pi i/3}$, the actions on the generators are 
  \bea
  g^{\rm tr}_1:\quad
  &(J^3,J^+,J^-)&\mapsto ~~~(J^3,\xi J^+,\xi^{-1}J^-), \nonumber\\
  &(G^+,G^-,\widetilde G^+,\widetilde G^-)& 
  \mapsto ~~~(\xi G^+,G^-,\widetilde G^+,\xi^{-1}\widetilde G^-). \nonumber \\
  g^{\rm tr}_0:\quad
  &(J^3,J^\pm)& \mapsto ~~~(J^3,J^\pm), \nonumber\\
  &(G^\pm,\widetilde G^\pm)& \mapsto ~~~(\omega G^\pm,\omega^{-1}\widetilde G^\pm).
  \label{eq:app-triality-zeta0-eigenvalues}
  \eea
As in the duality case, we insert the null state into the twined trace and impose $\mathscr Z_{g^{\rm tr}_\zeta}(\mathcal N_T)=0$. We evaluate its contributions: the Virasoro contributions are evaluated in the same way as in the duality case, thus we will not repeat the computation. Then,
  \begin{itemize}
  \item
  For the supercurrent terms we apply \eqref{Zhurecursion2} in the same way as in the duality case. For $\zeta=1$ we get 
  \bea
  &&-\left(\mathbb E_2\left[\begin{smallmatrix}-1\\+1\end{smallmatrix}\right]+ \mathbb E_2\left[\begin{smallmatrix}-1\\\xi\end{smallmatrix}\right]\right)D_q \hat\chi_{2,{\rm tr}}^{(1)}(\tau,1) \nonumber \\
  && ~~~~~~~~~~ + 9 \left(\mathbb E_4\left[\begin{smallmatrix}-1\\+1\end{smallmatrix}\right] + \mathbb E_4\left[\begin{smallmatrix}-1\\\xi\end{smallmatrix}\right] \right) \hat\chi_{2,{\rm tr}}^{(1)}(\tau,1) - 4\mathbb E_3\left[\begin{smallmatrix}-1\\\xi\end{smallmatrix}\right] M_1,~~~~~
  \label{eq:app-triality-supercurrent-contribution}
  \eea
  where we used the inversion property \eqref{twistedEinversion}. In contrast with the duality defect, the odd-weight series $\mathbb E_3\left[\begin{smallmatrix}-1\\\xi\end{smallmatrix}\right]$ is nonzero, and its contraction leaves the neutral-current trace. Related odd-weight terms occur in the flavored modular differential equations in \cite{ZhengPanWang:2022}. 

  For $\zeta=0$, the weight-$3$ term then vanishes by $\varepsilon_{\alpha\beta}\sigma_A^{\alpha\beta}=0$. The remaining terms give
  \bea
  -\left( \mathbb E_2\left[\begin{smallmatrix}-1\\\omega\end{smallmatrix}\right]+\mathbb E_2\left[\begin{smallmatrix}-1\\\omega^{-1}\end{smallmatrix}\right]\right)D_q \hat\chi_{2,{\rm tr}}^{(0)}(\tau,1) +9\left(\mathbb E_4\left[\begin{smallmatrix}-1\\\omega\end{smallmatrix}\right] + \mathbb E_4\left[\begin{smallmatrix}-1 \\ \omega^{-1}\end{smallmatrix}\right] \right)\hat\chi_{2,{\rm tr}}^{(0)}(\tau,1).
  \label{eq:app-triality-zeta0-supercurrent}
  \eea
  \item
  For the $\mathfrak{sl}(2)$ current term, we again apply \eqref{Zhurecursion2} with $n=1$. The weight-$2$ term vanishes as in the same reason as the duality case. For $\zeta=1$ the weight-$3$ and $4$ terms give
  \bea
  - \left(\frac92 \mathbb E_4 + 9 \mathbb E_4\left[\begin{smallmatrix}1\\\xi\end{smallmatrix}\right] \right) \hat\chi_{2,{\rm tr}}^{(1)}(\tau,1) + 4 \mathbb E_3\left[\begin{smallmatrix}1\\\xi\end{smallmatrix}\right] M_1.
  \label{eq:app-triality-current-contribution}
  \eea
  Unlike in the duality case, the weight-$3$ term does not vanish and is proportional to the current one-point function
  \bea
  M_1(\tau)
  &=&\operatorname{STr}_{\mathcal V(A_1)} \bigl(J^3_0g^{\rm tr}_1q^{L_0+3/8}\bigr).
  \label{eq:app-triality-current-one-point}
  \eea
  For $\zeta=0$, the weight-$3$ term vanishes because the currents have trivial $g$-eigenvalue. This also sets the weight-$4$ term as
  \bea
  - \frac{27}{2}\mathbb E_4 \hat\chi_{2,{\rm tr}}^{(0)}(\tau,1).
  \eea
\end{itemize}
By collecting these terms, for $\zeta=1$, we obtain a coupled relation rather than an MLDE for the vacuum character alone:
  \bea
  0 &=&
  \left[D_q^{(2)}+A^{\rm tr}_1D_q +B^{\rm tr}_{1,\mathrm{even}}\right] \hat\chi_{2,{\rm tr}}^{(1)}(\tau,1) + 4\left(\mathbb E_3\left[\begin{smallmatrix}1\\\xi\end{smallmatrix}\right] - \mathbb E_3\left[\begin{smallmatrix} - 1\\\xi\end{smallmatrix}\right] \right) M_1,
  \label{eq:app-triality-zeta1-coupled}
  \eea
where
  \bea
  A^{\rm tr}_1
  &=& -\mathbb E_2\left[\begin{smallmatrix}-1\\+1\end{smallmatrix}\right]-\mathbb E_2\left[\begin{smallmatrix}-1\\\xi\end{smallmatrix}\right], ~~
  B^{\rm tr}_{1,\mathrm{even}}
  = 9\left(\mathbb E_4\left[\begin{smallmatrix}-1\\+1\end{smallmatrix}\right] + \mathbb E_4\left[\begin{smallmatrix}-1\\\xi\end{smallmatrix}\right] - \mathbb E_4 - \mathbb E_4\left[\begin{smallmatrix}1\\\xi\end{smallmatrix}\right]\right).
  \label{eq:app-triality-zeta1-even}
  \eea
To evaluate $M_1$ in \eqref{eq:app-triality-zeta1-coupled}, we introduce the ratio $R_1(\tau)=M_1(\tau)/\hat\chi_{2,{\rm tr}}^{(1)}(\tau,1)$ and notice that $R_1(\tau)$ is given in terms of the character with the flavor fugacity:
  \bea
  R_1(\tau)
  &=& \left.\frac12a\partial_a \log\chi_{2,{\rm tr}}^{(1)}(q,a) \right|_{a=1}.
  \label{eq:app-triality-R1-refined}
  \eea
The closed form of the latter was given in \eqref{eq:N4-triality-unrefined-closed}. Write $\chi_{-3}(n)=0,1,-1$ according as $n=0,1,2\pmod3$, and introduce 
  \bea
  H(q)= \sum_{n\ge1} \left(\sum_{d\mid n}\chi_{-3}(d)\right)q^n,~~~~
  K(q)= \sum_{n\ge1} \left(\sum_{d\mid n}d^2\chi_{-3}(n/d)\right)q^n.
  \label{eq:app-triality-HK}
  \eea
Taking the logarithmic derivative of the product formula \eqref{eq:N4-triality-unrefined-closed} yields
  \bea
  R_1(\tau)
  &=& \frac{i\sqrt3}{2} \left[2H(q)-H(q^{3/2})-H(q^3)\right].
  \label{eq:app-triality-R1-lambert}
  \eea
Also, the weight-$3$ twisted Eisenstein series are given as
  \bea
  \mathbb E_3\left[\begin{smallmatrix}1\\\xi\end{smallmatrix}\right] = - \frac{i\sqrt3}{2}K(q),~~~~
  \mathbb E_3\left[\begin{smallmatrix}-1\\\xi\end{smallmatrix}\right]
  = - \frac{i\sqrt3}{8} \left[K(q^{1/2})-4K(q)\right],
  \label{eq:app-triality-E3-Lambert}
  \eea
Thus, the last term in \eqref{eq:app-triality-zeta1-coupled}, divided by the normalized character, is 
  \bea
  - \frac34 \left[K(q^{1/2})-8K(q)\right] \left[2H(q)-H(q^{3/2})-H(q^3)\right].
  \label{eq:app-triality-zeta1-closed-B}
  \eea

For $\zeta=0$ the equation closes directly on $\hat\chi_{2,{\rm tr}}^{(0)}(\tau,1)$:
  \bea
  \left[D_q^{(2)}+A^{\rm tr}_0 D_q +B^{\rm tr}_0\right] \hat\chi_{2,{\rm tr}}^{(0)}(\tau,1)=0,
  \label{eq:app-triality-zeta0-null}
  \eea
where
  \bea
  A^{\rm tr}_0 = - \mathbb E_2\left[\begin{smallmatrix}-1\\\omega\end{smallmatrix}\right] - \mathbb E_2\left[\begin{smallmatrix}-1\\\omega^{-1}\end{smallmatrix}\right],~~~~
  B^{\rm tr}_0 = 9\left(\mathbb E_4\left[\begin{smallmatrix}-1\\\omega\end{smallmatrix}\right] + \mathbb E_4\left[\begin{smallmatrix}-1\\\omega^{-1}\end{smallmatrix}\right] -2 \mathbb E_4 \right).
  \label{eq:app-triality-zeta0-coefficients}
  \eea
Their normalized Eisenstein series expressions are listed in \eqref{eq:N4-triality-zeta0-second-order-standard}.

\subsection{MLDEs for rank-one $D_4$ theory}
\label{app:Nf4-twined-zhu}
We derive \eqref{eq:Nf4-common-second-order} by applying the twined Zhu recursion to the weight-$4$ null state \eqref{eq:Nf4-null-weight4} in $L_{-2}(D_4)$, with $k=-2$ and $c_{2d}=-14$.
In terms of the square-bracket modes, the null relation is
  \bea
  \biggl[L_{[-2]}^2-\frac35L_{[-4]}+\frac25\kappa_{ab}J^a_{[-3]}J^b_{[-1]}-\frac3{10}\kappa_{ab}J^a_{[-2]}J^b_{[-2]}
  \biggr]|0\rangle=0.
  \label{eq:app-Nf4-square-bracket-null}
  \eea
Since $o(L_{[-1]}a)=0$ for any state $a$, the term $L_{[-4]}|0\rangle=\frac12L_{[-1]}^2L_{[-2]}|0\rangle$ does not contribute. Also, the commutation relations give $L_{[-1]}J^a_{[-2]}J^b_{[-1]}|0\rangle = (2J^a_{[-3]}J^b_{[-1]}+J^a_{[-2]}J^b_{[-2]})|0\rangle$. Thus, the one-point function of the null state reduces to
  \bea
  \mathscr Z_g(L_{[-2]}^2|0\rangle) + \kappa_{ab}\mathscr Z_g(J^a_{[-3]}J^b_{[-1]}|0\rangle)
  &=& 0.
  \label{eq:app-Nf4-reduced-null}
  \eea

The Virasoro bilinear is evaluated as in \eqref{eq:app-duality-T-contribution}: $\mathscr Z_g(L_{[-2]}^2|0\rangle) = (D_q^{(2)}-7\mathbb E_4 ) \hat\chi_{1,g}(\tau)$. For the current bilinear, we choose an eigenbasis in which $gJ^ag^{-1}=\lambda_aJ^a$. By applying \eqref{Zhurecursion2} with $h_a=1$ and $n=2$, we obtain
  \bea
  \mathscr Z_g(J^a_{[-3]}J^b_{[-1]}|0\rangle)
  &=&\mathbb E_3\left[\begin{smallmatrix}1\\\lambda_a\end{smallmatrix}\right]
  f^{ab}{}_{c}\mathscr Z_g(J^c_{[-1]}|0\rangle)
  +3k\kappa^{ab}\mathbb E_4\left[\begin{smallmatrix}1\\\lambda_a\end{smallmatrix}\right]\hat\chi_{1,g}(\tau).
  \label{eq:app-Nf4-current-contract}
  \eea
The current one-point functions vanish for both $g=\sigma$ and $g=\theta$: for $g$-non-invariant currents this follows from the cyclicity of the trace, while for $g$-invariant currents it follows from the fact that the fixed Lie algebra is semisimple ($B_3$ for $\sigma$ and $G_2$ for $\theta$) and hence is generated by its commutators. By contracting with $\kappa_{ab}$, we are left with
  \bea
  \kappa_{ab}\mathscr Z_g(J^a_{[-3]}J^b_{[-1]}|0\rangle)
  &=&-6\sum_{a=1}^{28}\mathbb E_4\left[\begin{smallmatrix}1\\\lambda_a\end{smallmatrix}\right]\hat\chi_{1,g}(\tau).
  \eea

By substituting these results into \eqref{eq:app-Nf4-reduced-null} we obtain
  \bea
  \left[D_q^{(2)}-7\mathbb E_4
  -6\sum_{a=1}^{28}\mathbb E_4\left[\begin{smallmatrix}1\\\lambda_a\end{smallmatrix}\right]\right]\hat\chi_{1,g}(\tau)=0,
  \label{eq:app-Nf4-final-general}
  \eea
which is \eqref{eq:Nf4-common-second-order}. By using the definition \eqref{eq:app-twisted-Eisenstein}, we have
  \bea
  \mathbb E_4\left[\begin{smallmatrix}1\\1\end{smallmatrix}\right]
  &=& \mathbb E_4=\frac{E_4(\tau)}{720},~~~~
  \mathbb E_4\left[\begin{smallmatrix}1\\-1\end{smallmatrix}\right]
   = \frac{2E_4(2\tau)-E_4(\tau)}{720},\nonumber\\
  \mathbb E_4\left[\begin{smallmatrix}1\\\xi\end{smallmatrix}\right]
  +\mathbb E_4\left[\begin{smallmatrix}1\\\xi^2\end{smallmatrix}\right]
  &=& \frac{3E_4(3\tau)-E_4(\tau)}{720},
  \label{eq:app-Nf4-twisted-E4-identities}
  \eea
where $\xi=e^{2\pi i/3}$. The multiplicities $(21,7)$ for the eigenvalues $(1,-1)$ and $(14,7,7)$ for $(1,\xi,\xi^2)$ then give \eqref{eq:Nf4-sigma-second-order} and \eqref{eq:Nf4-theta-second-order}, respectively.

\section{Class $\mathcal S$ construction of VOAs and $3d$ computations}
\label{app:D4}
In this appendix, we provide further details on the $D_4$ SCFTs and the corresponding VOAs. We first discuss the assumptions underlying the representation sum formula \eqref{eq:Nf4-FF-common-sums}. Then in appendix~\ref{app:D4chi}, we evaluate the twined characters of the rank-one and rank-two theories. In appendix~\ref{app:D4-reduction-continuum}, we compute $S^3$ partition functions and compare with the high-temperature limit of the twined characters.

Before evaluating the character, we briefly explain the assumptions behind \eqref{eq:Nf4-FF-common-sums}. In Arakawa's construction of VOAs of class $\mathcal S$, the VOA of four maximal punctures $\mathbf V_{G,4}$, with $G=SL(2n)$, is obtained by gluing four equivariant affine $W$-algebras $\mathbf W_G$ over the Feigin--Frenkel center \cite{FeiginFrenkel:1992,Arakawa:2018classS,BeemNair:2022FF}. With compatible orientations of the punctures, the center constraints are differences between the center generators of the four factors. Permuting the first three factors together with their BRST ghosts preserves these constraints and the BRST differential. The partial DS reduction at the punctures is compatible with this permutation.

The ordinary character formula of \cite{Arakawa:2018classS} does not by itself determine the action of a puncture permutation $g$ on the multiplicity space $\mathcal M_\Lambda$ in \eqref{statespace}. To justify the choice of a lift acting trivially on $\mathcal M_\Lambda$, we close the first three punctures of $\mathbf V_{G,4}$ by principal DS reduction. Since the same reduction is performed at all three punctures, their permutation together with that of the corresponding DS ghosts preserves the total BRST differential and thus induces an action on the reduced VOA $\mathbf W_G$. By the exactness of the principal DS reduction, we can perform the reduction on each graded subquotient in \eqref{statespace}. For each representation channel $\Lambda$, only a single state remains at each of the three closed punctures \cite{Arakawa:2018classS}. The permutation acts trivially on the tensor product of these states, while the fourth puncture is left fixed. Therefore, provided that the graded subquotients in \eqref{statespace} are compatible with the permutation, it suffices to show that the induced action on $\mathbf W_G$ is trivial for an appropriately normalized lift of $g$.

The associated variety of $\mathbf W_G$ is $G\times\mathcal S_{\rm prin}$, where $\mathcal S_{\rm prin}$ is the principal Slodowy slice. Since the fourth puncture is left untouched by the permutation, the induced action preserves its flavor symmetry $G$ and the moment map. On the associated variety $G\times\mathcal S_{\rm prin}$, this restricts the permutation action to right multiplication by an element commuting with the corresponding point of the Slodowy slice. At the principal nilpotent point, the finite order of the permutation implies that this element belongs to the center of $G$. Since its eigenvalues cannot vary continuously over the slice, the only remaining action is that of the center of the flavor group. We choose the lift of the permutation to remove this central action. The resulting action is thus trivial at the classical level. We assume that no nontrivial action emerges upon quantization, so that the permutation acts trivially on $\mathbf W_G$. Under these compatibility and normalization conditions, the action on the multiplicity space $\mathcal M_\Lambda$ is therefore trivial, giving $\operatorname{Tr}_{\mathcal M_\Lambda}(gq^{L_0})=B_\Lambda(q)$.

\subsection{Class $\mathcal S$ construction and twined characters}
\label{app:D4chi} 

\paragraph{Rank-one flavored characters.}
Let us first evaluate \eqref{eq:Nf4-FF-common-sums} for $n=1$, namely rank-one $D_4$ theory, with the flavor fugacity kept intact. For $n=1$, $\mathbf V_{SL(2),4}\simeq L_{-2}(D_4)$, $f=f'=[1,1]$ and $\Lambda=k\omega_1$. We parametrize the maximal puncture fugacities as ${\bf a}=(a,a^{-1})$, and similarly for ${\bf b}$ and ${\bf c}$. In this case we have $K(q,a) \equiv K_{[1,1]}(q,{\bf a})$ and $C_k(q)\equiv C_{k\omega_1}(q)$ with
  \bea
  K(q,a)= \frac{1}{(q;q)_\infty(qa^2;q)_\infty(qa^{-2};q)_\infty},~~~
  C_k(q)=\frac{1-q^{k+1}}{(q;q)_\infty}.
  \eea
Also we write $\chi_k(a) \equiv \chi_{k \omega_1}({\bf a})$. By using these, \eqref{twin2D4sum} and \eqref{eq:Nf4-FF-common-sums} are
  \bea
  \widetilde{\chi}_{1,\sigma}(q;a,b,c)
  &=&(q^2;q^2)_\infty K(q^2,a^2)K(q,b)K(q,c) \sum_{k\geq0}\frac{q^k \chi_k(a^2) \chi_k(b) \chi_k(c)}{1-q^{2(k+1)}},
  \label{eq:Nf4-FF-sigma-sum}\\
  \widetilde{\chi}_{1,\theta}(q;a,b)
  &=&\frac{(q^3;q^3)_\infty}{(q;q)_\infty}K(q^3,a^3)K(q,b)\sum_{k\geq0}\frac{q^k(1-q^{k+1}) \chi_k(a^3) \chi_k(b)}{1-q^{3(k+1)}}.
  \label{eq:Nf4-FF-theta-sum}
  \eea

These sums admit exact product evaluations by using the theta function $\theta(u;Q)$. With $D_u=u\partial_u$, we introduce
  \bea
  H(u)&=&-D_u\log\theta(qu;q^2)
  =\sum_{k=0}^{\infty}\frac{q^{k+1}(u^{k+1}-u^{-k-1})}{1-q^{2(k+1)}},\nonumber\\
  J(u)&=&-D_u\log\frac{\theta(qu;q^3)}{\theta(q^2u;q^3)}
  =\sum_{k=0}^{\infty}\frac{q^{k+1}(1-q^{k+1})(u^{k+1}+u^{-k-1})}{1-q^{3(k+1)}}.
  \label{eq:Nf4-FF-kernels}
  \eea
The series representations converge in the annulus $|q|<|u|<|q|^{-1}$. The logarithmic derivatives provide their meromorphic continuations. We can express the two sums in \eqref{eq:Nf4-FF-sigma-sum} and \eqref{eq:Nf4-FF-theta-sum} in terms of $H$ and $J$, respectively. For $\sigma$ and $\theta$, set $(x,y,z)=(a^2,b,c)$ and $(u,v)=(a^3b,a^3/b)$ respectively. The sum in \eqref{eq:Nf4-FF-sigma-sum} and \eqref{eq:Nf4-FF-theta-sum} give
  \bea
  \frac{H(xyz)-H(xy/z)-H(xz/y)+H(x/(yz))}{q(x-x^{-1})(y-y^{-1})(z-z^{-1})}, ~~~
  \frac{J(u)-J(v)}{q(a^3-a^{-3})(b-b^{-1})}.
  \label{eq:Nf4-FF-sigma-H}
  \eea
By using \eqref{eq:Nf4-FF-kernels} and comparing the simple poles and residues as elliptic functions of $x$ and as elliptic functions of $u$, we find that the numerators of \eqref{eq:Nf4-FF-sigma-H} are given by
  \bea
  -\frac{q(q^2;q^2)_\infty^2}{xyz}
  \frac{\theta(x^2;q^2)\theta(y^2;q^2)\theta(z^2;q^2)}{\prod_{\epsilon,\delta=\pm1}\theta(qxy^\epsilon z^\delta;q^2)}, ~~~
  \frac{q(q^3;q^3)_\infty(q;q)_\infty \theta(uv;q^3)\theta(u/v;q^3)}{u \theta(qu;q^3)\theta(q^2u;q^3)\theta(qv;q^3)\theta(q^2v;q^3)}.
  \label{eq:Nf4-FF-sigma-identity}
  \eea
In both cases, ellipticity follows from the quasi-periodicity $\theta(Qu;Q)=-u^{-1}\theta(u;Q)$, and the additive constants are fixed at $x=1$ and $u=v$, respectively.

By using the multiplication identity $\theta(u;q)=\prod_{j=0}^{\ell-1}\theta(q^ju;q^{\ell})$ and the fact that there is no decoupled free hypermultiplet for $n=1$, we obtain
  \bea
  \chi_{1,\sigma}= \widetilde{\chi}_{1,\sigma} =\frac{(q^2;q^2)_\infty^2}{(q;q)_\infty^2} \prod_{u\in\mathcal L_\sigma}\frac{\theta(u;q^2)}{\theta(u;q)}, ~~~~
  \chi_{1,\theta}= \widetilde{\chi}_{1,\theta} =\frac{(q^3;q^3)_\infty}{(q;q)_\infty}\prod_{u\in\mathcal L_\theta}\frac{\theta(u;q^3)}{\theta(u;q)},
  \label{eq:Nf4-FF-products}
  \eea
with
  \bea
  \mathcal L_\sigma =\left\{ b^2,c^2,a^2bc,\frac{a^2b}{c},\frac{a^2c}{b},\frac{a^2}{bc} \right\},~~~
  \mathcal L_\theta =\left\{ b^2, a^3b,\frac{a^3}{b} \right\}.
  \eea
The monomials in $\mathcal L_\sigma$ and $\mathcal L_\theta$ are the flavor fugacities associated with the positive long roots of $B_3$ and $G_2$, respectively. To see this for $B_3$, note that under $SU(2)_a^{({\rm diag})} \times SU(2)_b \times SU(2)_c$, the vector representation of $SO(7)$ decomposes as $\mathbf 7=(\mathbf 3,\mathbf 1,\mathbf 1)\oplus(\mathbf 1,\mathbf 2,\mathbf 2)$. The identification of the former fugacities and those of $SO(7)$ associated with the weight $e_i$ in an orthonormal basis is $(a^2,bc,b/c)=(x_1,x_2,x_3)$. The positive long roots $e_i\pm e_j$ with $i<j$ then give the six monomials $x_i x_j^{\pm1}$ in $\mathcal L_\sigma$. We use these products in section~\ref{subsec:reduction-D4} to derive \eqref{eq:reduction-D4-factorized}.

\paragraph{Rank-two characters.}
Let us consider the $n=2$ case. We set all the flavor fugacities to one, and $\Lambda=n_1\omega_1+n_2\omega_2+n_3\omega_3$. For the two puncture types the factors in \eqref{eq:Nf4-FF-common-L} are
  \bea
  K_{[2,2]}(q^\ell)
  &=& \operatorname{PE}\left[\frac{3q^{\ell}+4q^{2\ell}}{1-q^\ell}\right]=\frac{(1-t^{2\ell})^4}{P(t^{2\ell})^7}, \\
  K_{[2,1,1]}(q)
  &=& \operatorname{PE}\left[\frac{4q+4q^{3/2}+q^2}{1-q}\right] = \frac{(1-t)^4(1-t^2)}{P(t^2)^5 H^4}.
  \eea
where $t=q^{1/2}$, $H=(t;t^2)_\infty$, $P(q)=(q;q)_\infty$. We use $l_i$ as defined in \eqref{eq:rank2-D4-FF-weights} parametrizing the representation sum. To compute $\chi_{\Lambda}(q^{-x_f} {\bf a})$ we use the Weyl character formula \eqref{Weylcharacter}, but here the flavor fugacities are set to one, namely the arguments of the characters are $(t^\ell,t^\ell,t^{-\ell},t^{-\ell})$ for $[2,2]$ and $(t, 1, 1, t^{-1})$ for $[2,1,1]$. The numerators are given by 
  \bea
  D_{\ell}&=&\det\begin{pmatrix}
  t^{\ell l_1}&\cdots&t^{\ell l_4}\\
  l_1t^{\ell l_1}&\cdots&l_4t^{\ell l_4}\\
  t^{-\ell l_1}&\cdots&t^{-\ell l_4}\\
  l_1t^{-\ell l_1}&\cdots&l_4t^{-\ell l_4}
  \end{pmatrix},~~~
  B=\det\begin{pmatrix}
  t^{l_1}&\cdots&t^{l_4}\\
  1&\cdots&1\\
  l_1&\cdots&l_4\\
  t^{-l_1}&\cdots&t^{-l_4}
  \end{pmatrix},
  \label{eq:rank2-D4-FF-dets}
  \eea
When two rows of the Weyl determinant coincide, we subtract one from the other and take the limit after dividing by the difference of the corresponding logarithmic fugacities. This gives the second and fourth rows of $D_\ell$ and the third row of $B$. The denominators are obtained by setting $(l_1,l_2,l_3,l_4)=(3,2,1,0)$ in these determinants. By multiplying the resulting characters by the corresponding $K$-factors, we obtain
  \bea
  K_{[2,2]}(q^\ell,{\bf 1})\chi_{\Lambda}(q^{-\ell x_f} {\bf 1}) = \frac{t^{4\ell} D_\ell}{P(t^{2\ell})^7}, ~~~
  K_{[2,1,1]}(q,{\bf 1})\chi_{\Lambda}(q^{- x_f'} {\bf 1}) = \frac{t^{3} B}{P(t^{2})^5 H^4},
  \eea
We also have $C_\Lambda(q^\ell) = t^{2\ell \langle \Lambda + \rho, \rho^{\vee} \rangle}\Delta_\ell/P(t^{2\ell})^3$ where $\Delta_{\ell} = \prod_{i<j}s_{\ell}(l_i-l_j)$ and $s_{\ell}(d)=(t^{\ell d}-t^{-\ell d})$. By collecting these contributions and removing the free hypermultiplet contribution, we obtain
  \bea
  \chi_{2,\sigma}
  &=& \frac{t^{-5}\mathcal R_2}{P(t^4)^4P(t^2)^{12}H^2},~~~~
  \mathcal R_2=\sum_{l_1>l_2>l_3>l_4=0}\frac{D_2D_1B}{\Delta_2}, \label{eq:rank2-D4-FF-S} \\
  \chi_{2,\theta}
  &=& \frac{t^{-5}\mathcal R_3}{P(t^6)^4P(t^2)^8H^2},~~~~
  \mathcal R_3=\sum_{l_1>l_2>l_3>l_4=0}\frac{D_3B\Delta_1}{\Delta_3}.
  \label{eq:rank2-D4-FF-T}
  \eea 

By writing $F_{\ell}(d)=d/s_{\ell}(d)$ and expanding the four-by-four determinant, we obtain
  \bea
  \frac{D_{\ell}}{\Delta_{\ell}}
  &=&\frac{F_{\ell}(l_1-l_3)F_{\ell}(l_2-l_4)-F_{\ell}(l_1-l_4)F_{\ell}(l_2-l_3)}{s_{\ell}(l_1-l_2)s_{\ell}(l_3-l_4)}.
  \label{eq:rank2-D4-FF-Cauchy}
  \eea
Our strategy is to rewrite the multiple sums $\mathcal R_2$ and $\mathcal R_3$ as contour integrals of products of one-variable generating functions. These generating functions are logarithmic derivatives of theta functions, and their quasi-periodicity allows us to evaluate the integrals by a finite residue calculation.

First, the summands in \eqref{eq:rank2-D4-FF-S} are Weyl-invariant and translation-invariant. Every tuple of distinct integers, modulo a common translation, can be ordered uniquely as $l_1>l_2>l_3>l_4=0$. Thus extending the sum to $l_1,l_2,l_3\in\mathbb Z$ with $l_4=0$ introduces a factor $1/24$. After this extension the two terms on the right-hand side of \eqref{eq:rank2-D4-FF-Cauchy}, including their relative minus sign, give equal contributions by interchanging $l_3$ and $l_4$ (and translating back to $l_4=0$). We can therefore retain only the first term and multiply it by two. The four differences appearing in this term are conveniently oriented as $(d_1,d_2,d_3,d_4)=(l_1-l_2,l_2-l_4,l_4-l_3,l_3-l_1)$, with $\sum_{i=1}^4d_i=0$. The first term of \eqref{eq:rank2-D4-FF-Cauchy} is therefore
$-\frac{d_2d_4}{\prod_{i=1}^4s_{\ell}(d_i)}$. By using this expression in \eqref{eq:rank2-D4-FF-S} and \eqref{eq:rank2-D4-FF-T}, we obtain
  \bea
  \mathcal R_2
  &=&-\frac1{12}\sum_{\substack{\sum_i d_i=0\\d_i\ne0}} D_1B\,\frac{d_2d_4}{\prod_{i=1}^4s_2(d_i)},\\
  \mathcal R_3
  &=&\frac1{12}\sum_{\substack{\sum_i d_i=0\\d_i\ne0}}B\prod_{(i,j)\in I}s_1(l_i-l_j)\,\frac{s_1(d_1)s_1(d_3)d_2d_4}{\prod_{i=1}^4s_3(d_i)},
  \eea
where $I=\{(1,3),(1,4),(2,3),(2,4)\}$. (The condition $d_i\ne 0$ does not exclude $l_1=l_4$ or $l_2=l_3$, but these terms vanish because $B=0$ in either case.)

The advantage of these expressions is that the denominators are products of factors depending on only one $d_i$ each. Expanding the remaining determinant factors into monomials also separates the dependence on the four $d_i$, leaving only the constraint $\sum_i d_i=0$. To implement the latter constraint, we use the contour integral
  \bea
  \sum_{d_1+d_2+d_3+d_4=0}\prod_{i=1}^4 f_i(d_i) =\frac{1}{2\pi i}\oint_{|z|=R}\frac{dz}{z} \prod_{i=1}^4\left(\sum_{d_i\in\mathbb Z}f_i(d_i)z^{d_i}\right),
  \eea
where $R$ is chosen in the common annulus of convergence of the generating functions. 

For the denominators appearing above, we define the basic generating function, with $Q=t^{2\ell}$, and its shifted derivatives
  \bea
  U_{\ell}(z)
  &=& \sum_{d\ne0}\frac{z^d}{s_{\ell}(d)} 
  = D_z\log\theta(t^{\ell}z;Q), ~~~~~
  D_z^k U_{\ell}(t^pz)=\sum_{d\ne0}\frac{d^k t^{pd}z^d}{s_{\ell}(d)},
  \label{eq:rank2-D4-FF-U}
  \eea
where $D_z=z\partial_z$.
The Laurent series converges for $|t|^{\ell}<|z|<|t|^{-\ell}$. Similarly, a factor like $s_1(d)$ in the numerator is expressed by a difference of two shifted generating functions,
  \bea
  U_3(tz)-U_3(z/t)=\sum_{d\ne0}\frac{s_1(d)}{s_3(d)}z^d.
  \eea

We now apply these identities to $\mathcal R_{2,3}$. By expanding $D_1B$ for $\ell=2$ or $B\prod_{(i,j)\in I}s_1(l_i-l_j)$ for $\ell=3$, each term has the form $A\prod_{i=1}^4 d_i^{k_i}t^{p_i d_i}$. Thus the $\mathcal R_{2,3}$ are in the following form:
  \bea
  \frac{A}{2\pi i}\oint_{|z|=R}\frac{dz}{z} \mathcal F(z)
  \eea
where $\mathcal F(z)=\prod_i\mathcal F_i(z)$ and
  \bea
  \mathcal F_i(z)
  &=& \begin{cases}
      D_z^{k_i}U_2(t^{p_i}z),&\ell=2,\ i=1,3,\\
      D_z^{k_i}\left[U_3(t^{p_i+1}z)-U_3(t^{p_i-1}z)\right],&\ell=3,\ i=1,3,\\
      D_z^{k_i+1}U_{\ell}(t^{p_i}z),& \ell=2,3, ~i=2,4,
      \end{cases}
  \eea
with the overall factor $-1/12$ for $\ell=2$ and $1/12$ for $\ell=3$. 

To evaluate these contour integrals, we construct a function $\mathcal G(z)$ satisfying $\mathcal G(z)-\mathcal G(Qz)=\mathcal F(z)$. For $\ell=2$, we write $\mathcal F(z)=\sum_{j=0}^2 E_j(z)U_2(z)^j$ with $E_j(Qz)=E_j(z)$, while for $\ell=3$, $\mathcal F(Qz)=\mathcal F(z)$. Using the quasi-periodicity $U_\ell(Qz)=U_\ell(z)-1$, we can take
  \bea
  \mathcal G(z)
  &=& \begin{cases} E_0(z)U_2(z)+\frac{E_1(z)}{2}U_2(z)(U_2(z)+1)\\
  \qquad+\frac{E_2(z)}{6}U_2(z)(U_2(z)+1)(2U_2(z)+1),&\ell=2,\\
  \mathcal F(z)U_3(z),&\ell=3.
  \end{cases}
  \eea
By choosing $R$ in the common convergence annulus and avoiding poles on the contours, we have
  \bea
  & &
  \frac{1}{2\pi i}\oint_{|z|=R}\frac{dz}{z}\mathcal F(z) 
  =\frac1{2\pi i}\left(\oint_{|z|=R}-\oint_{|z|=|Q|R}\right)\frac{dz}{z}\mathcal G(z)
  =\sum_{|Q|R<|z_*|<R}
\operatorname{Res}_{z=z_*}\frac{\mathcal G(z)}{z}. \nonumber \\ &&
\label{eq:rank2-D4-FF-residue}
  \eea
All possible poles of $\mathcal G$ in this calculation occur at integer powers of $t$. Only finitely many lie in the annulus, so no infinite sums remain to be evaluated. We apply this residue prescription to $\mathcal R_2$ and $\mathcal R_3$ below. 

Let us set $T=\log t$, $Q=t^{2\ell}$ and $u(w)=\partial_w\log\theta(e^w;Q)$. With $z=t^m e^w$, the residue at $t^m$ in \eqref{eq:rank2-D4-FF-residue} is the coefficient of $w^{-1}$ in $\mathcal G(t^m e^w)$. Since $u(w+2\ell T)=u(w)-1$ and $u(-w)=1-u(w)$, we need only the expansions at
$0,T,\ldots,\ell T$. We use
  \bea
  u(w)=\frac1w+\frac12+O(w),\qquad
  u'(w)=\frac{E_2(\ell\tau)}{12}-\wp(w),
  \eea
where $\wp$ has periods $2\pi i$ and $2\ell T$. To obtain the expansion coefficients we use the differential equation for $\wp$ and the half-period formula
  \bea
  u(T)+u((\ell-1)T)=\frac12-\frac{\wp'(T)}{2(\wp(T)-\wp(\ell T))}.
  \eea

For $\ell=2$, we use the standard theta identities
  \bea
  u(T)=\frac{1-\theta_3(\tau)^2}{4},\qquad
  \wp(2T)=\frac{(2-\lambda)\theta_3(\tau)^4}{24},\qquad
  \wp(T)-\wp(2T)=\frac{\theta_2(\tau)^4}{16}.
  \eea
By substituting these values and $2E_2(2\tau)=E_2(\tau)+12\wp(2T)$ before summing the residues we obtain
  \bea
  \mathcal R_2=\frac{\theta_2(\tau)^8\theta_3(\tau)^8}{256}\,\mathcal B(\tau),
  \eea
where $\mathcal B$ is given in \eqref{eq:rank2-D4-sigma-elliptic}. This yields the stated expression for $\hat\chi_{2,\sigma}$ via \eqref{eq:rank2-D4-FF-S}.

For $\ell=3$, we also use the duplication formula $u(2T)=2u(T)-\tfrac12+\wp''(T)/(2\wp'(T))$. The residue sum factorizes as
  \bea
  \mathcal R_3 = \bigl(\wp(T)-\wp(3T)\bigr)\bigl(\wp(2T)-\wp(3T)\bigr)^2 = \frac{t^5 P(t^6)^{28} H^2}{P(t^2)^2 P(t^3)^{14}} .
  \eea
The second equality follows by applying the half-period identity
  \bea
  \wp(w)-\wp(3T) = e^w P(Q)^4 \left(\frac{\theta(t^3 e^w;Q)}{\theta(e^w;Q)\theta(t^3;Q)}\right)^2
  \eea
at $w=T,2T$ and collecting the products by their exponents modulo six. Substitution into \eqref{eq:rank2-D4-FF-T} gives \eqref{eq:rank2-D4-theta-conjecture}.

\subsection{Details of the three-dimensional computation}
\label{app:D4-reduction-continuum}
We prove the first equality in \eqref{eq:reduction-D4-ADHM-identity} for arbitrary real $A,B,C$ by evaluating the $Sp(1)$ partition function in \eqref{eq:reduction-D4-ADHM}. With $\boldsymbol M=(2A,B+C,B-C)$, set $x={\rm sh}(s)$ in the positive Weyl chamber $s>0$ and $a_i={\rm ch}(M_i)$. Partial fraction decomposition gives
  \bea
  \frac{1}{\pi}\int_0^\infty\frac{x^2\,dx}{\prod_{i=1}^3(x^2+a_i^2)}
  =\frac{1}{2(a_1+a_2)(a_1+a_3)(a_2+a_3)}.
  \label{rankone}
  \eea
Since $a_i+a_j={\rm ch}(\frac{M_i+M_j}{2}){\rm ch}(\frac{M_i-M_j}{2})$, each pair $i<j$ gives the factors associated with $e_i\pm e_j$ in \eqref{eq:reduction-D4-mass}.

Next, we consider the second equality in \eqref{eq:reduction-D4-ADHM-identity}. We first prove it for $B=C=D=0$ and arbitrary real $A$ by reducing both sides to the same one-dimensional integral. We then test the proposed equality numerically for 100 sets of nonzero masses.

By writing $Z$ for either partition function at $B=C=D=0$, we will show that it is written as the one-dimensional integral:
  \bea
  {\rm sh}(2A)^2 Z
  &=& \int_0^\infty dh\,\frac{\sin^2(2\pi Ah)}{\operatorname{sh}(h)\operatorname{sh}(2h)}F(h),\label{eq:D2-integral}\\
  F(h)
  &=& (1+h^2)\left(\frac{h^2}{3}+\frac{\cosh(\pi h)-1}{4}\right) -\frac{h}{2}\sinh(\pi h).
  \label{eq:D2-common}
  \eea
At $A=0$ we take the limit $\frac{\sin^2(2\pi Ah)}{{\rm sh}(2A)^2}\to h^2/4$, which gives $Z=\frac1{128}(\frac{28}{15\pi}-\frac{19}{32})$.

For the $Sp(2)$ integral \eqref{eq:reduction-D4-ADHM}, let us set $x=\operatorname{sh}(s_1)$, $y=\operatorname{sh}(s_2)$ with $s_1,s_2>0$. With $a_1=\operatorname{ch}(2A)$, write one factor of $(y^2-x^2)^2$ as $(y^2+a_1^2)-(x^2+a_1^2)$. The two terms contribute equally by symmetry. By setting $s=s_1$ and $c=\operatorname{ch}(s)$, we use $y^2-x^2=(y^2+4)-c^2$ to write the $y$ integral as
  \bea
  \frac1\pi\int_0^\infty\frac{y^2(y^2-x^2)\,dy}{(y^2+4)^2(y^2+c^2)^2}=\left.\left(1+c^2\frac{\partial}{\partial a^2}\right)\frac{1}{4c(a+c)^2}\right|_{a=2},
  \eea
by \eqref{rankone} with parameters $(a,c,c)$. Thus
  \bea
  Z=\frac14\int_0^\infty \frac{\tanh(\pi s)R(s)}{\operatorname{ch}(2s)+\operatorname{ch}(4A)}\,ds,\qquad 
  R(s)=\frac{\operatorname{sh}(s)(4+2c-c^2)}{4c^3(c+2)^3}.
  \eea
By multiplying by ${\rm sh(2A)^2}$, using the Fourier transformation
  \bea
  \frac{\tanh(\pi s)\operatorname{sh}(2A)^2}{\operatorname{ch}(2s)+\operatorname{ch}(4A)} = 8\int_0^\infty dh\,\frac{\sin^2(2\pi Ah)\sin(2\pi hs)}{\operatorname{sh}(h)},
  \eea
and interchanging the integrals and using the oddness of $R(s)$, we obtain \eqref{eq:D2-common} with $F(h)=\operatorname{sh}(2h)\int_{\mathbb R}ds\,\sin(2\pi hs)R(s)$. Shifting the contour for $e^{2\pi ihs}R(s)$ by $2i$ and summing the residues at $i/2,i,3i/2$ yields
  \bea
  F(h)=\frac{(h-1)^2 e^{\pi h}}8+\frac{(1+h^2)(4h^2-3)}{12}+\frac{(h+1)^2 e^{-\pi h}}8 .
  \eea
This is equal to \eqref{eq:D2-common}.

For the VOA integral \eqref{eq:reduction-D4-folded}, extend the Weyl chamber to $\mathbb R^3$ with a factor of $1/24$ and set $2(s_1,s_2,s_3)=(r_1+r_2,r_1-r_3,r_2-r_3)$. The Jacobian is $1/4$. Using $A_3\simeq D_3$, we reduce the Weyl numerators to $3\times3$ determinants. By taking $B,C,D\to0$ in the Weyl determinants and retaining the part even under $r\mapsto-r$ we obtain
\[
\begin{aligned}
 \operatorname{sh}(2A)^2 Z
 &=\frac1{48}\int_{\mathbb R^3}
 \frac{d^3r}{\prod_{j<k}(\operatorname{ch}(2r_j)-\operatorname{ch}(2r_k))}\\
 &\quad\times\det_k\!\begin{pmatrix}\cosh(2\pi r_k)\\\cos(4\pi Ar_k)\\1\end{pmatrix}
 \det_k\!\begin{pmatrix}\cosh(\pi r_k)\\r_k^2\\1\end{pmatrix}
 \det_k\!\begin{pmatrix}\cosh(\pi r_k/2)\\r_k\sinh(\pi r_k/2)\\1\end{pmatrix}.
\end{aligned}
\]
In the first determinant, subtract the last row from the second row and expand along the second row. The three terms give equal contributions by permutation symmetry. For $r_1=h$ the cofactor cancels the $(2,3)$ factor in the denominator, leaving $\sin^2(2\pi Ah)$. Subtract the first column of the second determinant from each of the other two. The $r_2$ and $r_3$ integrals follow from
  \bea
  \operatorname{PV}\!\int_{\mathbb R} \frac{\cosh(\pi z r)\,dr}{\operatorname{ch}(2h)-\operatorname{ch}(2r)}
  =\frac{\sinh(\pi z h)}{\operatorname{sh}(2h)}\cot\frac{\pi z}{2},\qquad h>0,\quad |\operatorname{Re}z|<2.
  \eea
The column subtraction cancels the poles at $r=\pm h$ in each integral. Using the addition formula for $\cosh$ and differentiating with respect to $z$ to generate powers of $r$, we reduce the integral to \eqref{eq:D2-integral}. Writing $u=\pi h/2$, we obtain
  \bea
  4F(h)=\det\begin{pmatrix} -\sinh u &-h\cosh u &-h\\
  \sinh u-2h\cosh u & 3h\cosh u-2(1+h^2)\sinh u &-h(1+4h^2)/3\\
  \cosh u &h\sinh u &1
  \end{pmatrix}.
  \eea
Expanding the determinant reproduces \eqref{eq:D2-common}.

We evaluated the two integrals in \eqref{eq:reduction-D4-folded} and \eqref{eq:reduction-D4-ADHM} independently using Gauss--Legendre quadrature at 100 points in $(0,1)^4$ generated by the Halton sequence. The relative difference was below $10^{-12}$ at every point.

\bibliographystyle{JHEP}
\bibliography{refbib}
\end{document}